\documentclass[twoside,10pt]{article}
\usepackage{indentfirst,needspace}
\usepackage{amsmath,amssymb,amsthm,mathrsfs}
\usepackage{graphicx,xcolor}
\usepackage{enumitem}
\usepackage{caption}
\usepackage[medium,compact]{titlesec}
\usepackage[numbers,sort&compress]{natbib}
\newcommand{\spectralp}{p_k}
\usepackage[hidelinks]{hyperref}

\numberwithin{equation}{section}
\newtheorem{theorem}{Theorem}[section]
\newtheorem{lemma}[theorem]{Lemma}
\newtheorem{corollary}[theorem]{Corollary}
\newtheorem{proposition}[theorem]{Proposition}
\newtheorem{remark}[theorem]{Remark}
\newtheorem{definition}[theorem]{Definition}
\newtheorem{example}[theorem]{Example}

\newcommand{\R}{\mathbb{R}}
\newcommand{\C}{\mathbb{C}}
\newcommand{\N}{\mathbb{N}}
\newcommand{\Sch}{\mathscr{S}}
\newcommand{\Kcl}{\mathcal{K}}
\newcommand{\Hyp}{\ensuremath{(\mathrm{H})}}
\newcommand{\dbar}{\bar{\partial}}
\newcommand{\rd}{\mathrm{d}}
\newcommand{\dm}{\,\rd m}
\newcommand{\cdotarg}{\mathord{\cdot}}
\newcommand{\abs}[1]{\left\lvert#1\right\rvert}
\newcommand{\norm}[1]{\left\lVert#1\right\rVert}
\newcommand{\jap}[1]{\left\langle#1\right\rangle}
\DeclareMathOperator{\Rea}{Re}
\DeclareMathOperator{\supp}{supp}
\DeclareMathOperator{\Ein}{Ein}

\newcommand{\bt}{\mathbf{t}}
\newcommand{\bs}{\mathbf{s}}
\newcommand{\Fmap}{\mathcal{F}}
\newcommand{\Tmap}{\mathcal{T}}
\newcommand{\Qmap}{\mathcal{Q}}
\newcommand{\Rmap}{\mathcal{R}}
\newcommand{\Mmap}{\mathcal{M}}

\begin{document}
	\begin{center}
	{\Large\bfseries
		Long-time asymptotics for the zero-energy Novikov--Veselov equation with critical and subcritical initial data\par}
	\end{center}
	\begin{center}
		Zhenbo Wang, Yufeng Zhang\textsuperscript{*}, Wenhao Liu\\
		\small School of Mathematics, China University of Mining and Technology, Xuzhou, Jiangsu, 221116, P. R. China.\\
		Corresponding author: Y. F. Zhang. E-mail: zyfusf@163.com
	\end{center}
	
	\vspace*{2mm}
	\begin{center}
		\begin{minipage}{15.5cm}
			\footnotesize\noindent\textbf{Abstract.}
	We determine the long-time asymptotics of the inverse scattering
	solution of the zero-energy Novikov--Veselov equation on $\R^2$
	for sufficiently regular and decaying real initial data $q_0$
	such that the Schr\"odinger operator
	$L_{q_0}=-\tfrac14\Delta+q_0$ is nonnegative.
	For nonzero critical data, the norm
	$\tau\norm{q(\cdotarg,\tau)}_\infty$ converges to a positive
	constant $C(q_0)$ as $\tau\to\infty$.
	Let $\psi_0$ be the positive solution of $L_{q_0}\psi_0=0$
	tending to one at infinity.
	If the dipole moment of $q_0\psi_0$ is nonzero, $C(q_0)$ is
	the maximum of the $L^\infty$ norm of the dipole profile and
	the supremum of the stationary-phase amplitudes on nonzero rays.
	When this moment vanishes, $q=O(\tau^{-4/3})$ uniformly for
	$\abs{x}=O(\tau^{1/3})$, and the leading contribution to the
	norm comes from $\abs{x}\asymp\tau$.
	For subcritical data, we obtain a spatially uniform two-term
	expansion of $\tau^{2/3}q(x,\tau)$ in inverse powers of
	$\log\tau$ and establish the universal asymptotic law
	$\norm{q(\cdotarg,\tau)}_\infty\sim c_*\,\tau^{-2/3}/\log\tau$,
	where $c_*=\pi/(\sqrt{3}\,\Gamma(2/3)^2)$.
	The modulus of the leading Airy profile has a unique
	nondegenerate maximum at the origin.
	A Miura-type identity isolates a quadratic contribution
	to the second profile.
	Threefold rotational symmetry forces this contribution
	to vanish at the origin.
	We compute the first two coefficients in the expansion of
	the spatial $L^\infty$ norm and show that they coincide with
	those of $q(0,\tau)$.
	Estimates for the inverse $\dbar$-problem yield uniform
	asymptotics in the transition  region
	$\tau^{1/3}\ll\abs{x}\ll\tau$ and along nonzero rays.
		\end{minipage}
	\end{center}
	\begin{center}
		\begin{minipage}{15.5cm}
			\noindent\begin{minipage}[t]{2.3cm}
				\textbf{Key words:}
			\end{minipage}\hfill
			\begin{minipage}[t]{13.1cm}
				Novikov--Veselov equation, long-time asymptotics,
				zero-energy inverse scattering,
				critical and subcritical potentials,
			$\dbar$-problem, Airy profiles.
			\end{minipage}\par\vspace{8pt}
			\par
			\vspace{1cm}
		\end{minipage}
	\end{center}
	
	\tableofcontents
	
	\section{Introduction}
	\label{sec:1}
	
	We study the long-time behaviour of solutions of the zero-energy
	Novikov--Veselov (NV) equation
	\begin{equation}
		\label{eq:1.1}
		\partial_\tau q=\partial_x^3q+\dbar_x^{\,3}q-3\,\partial_x(vq)-3\,\dbar_x(\bar vq),
		\qquad
		\dbar_xv=\partial_xq ,
	\end{equation}
	with real initial data $q_0$ and $v$ vanishing at spatial infinity.
	Here $x\in\C\simeq\R^2$, and $\dbar_x,\partial_x$ are the Wirtinger
	derivatives defined in Section~\ref{subsec:1.3}. The NV equation is a
	two-dimensional integrable generalization of KdV. The Schr\"odinger
	operator $L_q=-\dbar_x\partial_x+q$ enters its Manakov triad
	representation \cite{Manakov1976,VN1984}.
	
	We consider solutions obtained by the inverse scattering transform (IST)
	when $L_{q_0}\ge0$ in the sense of quadratic forms. In this setting the
	initial potential is either critical or subcritical in the sense of
	Murata \cite{Murata1986}. The positive solution $\psi_0$ of
	$L_{q_0}\psi_0=0$ in Theorem~\ref{thm:2.4} is bounded in the critical
	case and grows logarithmically at infinity in the subcritical case.
	The two cases lead to different rates of vanishing of the scattering
	transform at $k=0$, where the two stationary points of the oscillatory
	phase coalesce as $x/\tau\to0$. For the data considered below, we show
	that the long-time decay rate of the spatial $L^\infty$ norm distinguishes
	these two spectral classes. We determine the leading coefficient for
	each nonzero datum and identify the spatial scales that contribute to it.
	
	Boiti, Leon, Manna and Pempinelli \cite{BLMP1986,BLMP1987} studied
	zero-energy scattering for the NV equation, and Nachman
	\cite{Nachman1996} used it in the inverse conductivity problem.
	See also \cite{LMSS2012,LMSS2012II,Music2014,CMMPSS2015}.
	The $\dbar$-method for $(2+1)$-dimensional integrable systems goes back
	to \cite{ABF1983,FA1984,BC1985}. For the planar Schr\"odinger operator,
	see \cite{GM1986,VN1986} at fixed nonzero energy, \cite{Nachman1996}
	at zero energy and \cite{Novikov1992,Grinevich2000,Tsai1993} for
	further developments. Using the zero-energy scattering transform,
	Music and Perry \cite[Theorem~1.2]{MP2018} construct a global classical
	solution of the NV equation from the scattering data $\bt_0=\Tmap q_0$
	for critical or subcritical $q_0\in W^{5,p}_\rho(\R^2)$ with
	$1<p<2$ and $\rho>1$. We use $\tau$ for the time variable in their
	scattering evolution (Remark~\ref{rem:2.1}).
	A second construction uses the Miura map. In the normalization
	$-\Delta+Q$, the map $\Mmap(u)=2\partial u+\abs{u}^2$ takes solutions
	of the modified NV (mNV) equation with $\partial u$ real to NV solutions
	\cite{Perry2014,Perry2025}. Using the nonlinear Plancherel theorem for
	defocusing Davey--Stewartson~II (DS~II) scattering \cite{NRT2020},
	Nachman, Perry and Tataru \cite[Theorems~1.4 and~1.5]{NPT2025} proved
	global well-posedness and spacetime bounds for mNV in $L^2$ and for NV
	on the constrained Miura image $\Mmap(L^2)\subset\dot H^{-1}+L^1$.
	
	We relate the Music--Perry solution $q$ with initial datum $q_0$ to the
	Nachman--Perry--Tataru solution $Q$ with initial datum $4q_0$ by
	$Q(x,t)=4q(x,-t)$. Proposition~\ref{prop:2.16} proves this identity
	pointwise for the compactly supported conductivity-type potentials
	in $\Kcl$ (Definition~\ref{def:2.9}). For subcritical data the Miura
	preimage $u_0=2\dbar\log\psi_0$ has a nonintegrable tail,
	$\abs{u_0(x)}\sim(\abs{x}\log\abs{x})^{-1}$ as $\abs{x}\to\infty$
	(Remark~\ref{rem:2.17}). By approximation, Corollary~\ref{cor:2.18}
	establishes the identity in $\mathcal D'(\R^2)$ for each fixed $t$
	under the hypotheses of either of our main theorems. 
	Local well-posedness without the assumption $L_{q_0}\ge0$ has been
	studied at zero energy in \cite{Angelopoulos2016,AG2023} and at
	arbitrary fixed energy in \cite{CCR2026}. In this broader setting,
	exceptional points \cite{MPS2013} and finite-time blow-up \cite{TT2008}
	can occur. For the NV equation at nonzero energy, see \cite{KM2016,KM2018}
	for dispersive estimates and \cite{KK2011,KaNegative2012}
	for long-time asymptotics.
	
	The nonlinear steepest descent method and its $\dbar$ variants
	\cite{DZ1993,MM2008,DMM2019} have been used to analyse oscillatory
	Riemann--Hilbert problems for one-dimensional integrable equations
	\cite{Fan1,Liu2026,WDS}. Kiselev \cite{Kiselev2006} surveys asymptotic
	methods for higher-dimensional integrable equations.
	Wang and Zhang \cite{WZ2026} developed a direct and inverse scattering
	theory for a $3\times3$ elliptic system associated with equations of
	Davey--Stewartson type. Wang, Zhang, Liu and Qiao \cite{WangLiu} studied
	global well-posedness and long-time decay for the coupled mNV system.
	For zero-energy NV the oscillation enters the coefficient of a planar
	$\dbar$-problem, and the reconstruction of the potential involves a
	spatial derivative.
	
	Music and Perry \cite{MP2018} suggested that the spectral properties
	of the Schr\"odinger operator at zero energy should govern the long-time
	dynamics of the NV equation. To quantify this dependence, we compare
	the contributions of two spatial scales to the $L^\infty$ norm.
	On the self-similar scale $x=\tau^{1/3}w$ with $w$ bounded, the leading
	profile depends on the behaviour of $\bt_0$ near $k=0$. Along a fixed
	nonzero ray $x=\tau\xi$, the stationary points sample $\bt_0$ away
	from zero. Since the points at which the supremum is approached may
	move with $\tau$, we also need uniform estimates in the transition
	region $\tau^{1/3}\ll\abs{x}\ll\tau$.
	
	Both scales arise from the phase in the IST formula
	\begin{equation}
		\label{eq:1.2}
		q(x,\tau)=\Qmap\left[\mathrm{e}^{\mathrm{i}\tau((\cdotarg)^3+\overline{(\cdotarg)}^{\,3})}\,\bt_0\right](x),
		\qquad \bt_0=\Tmap q_0 .
	\end{equation}
	Here $\Tmap$ and $\Qmap$ are the zero-energy direct and inverse
	scattering maps in \eqref{eq:2.4} and \eqref{eq:2.6}--\eqref{eq:2.7}.
	Replacing the normalized complex geometrical optics (CGO) solution
	$\mu$ by one in the reconstruction gives the approximation
	$q_{\mathrm{lin}}$, which is linear in the exact scattering datum
	$\bt_0=\Tmap q_0$. For subcritical data the second logarithmic term
	also involves the quadratic correction $\abs{U_1}^2$, where $U_1$ is
	the part of $U$ in \eqref{eq:5.14} that is linear in
	$\bs_0(k)=\bt_0(k)/(\pi\bar k)$. With
	$\Phi_{x,\tau}(k)=2\Rea(\tau k^3-kx)$, we have
	\begin{subequations}
		\label{eq:1.3}
		\begin{align}
			q_{\mathrm{lin}}(x,\tau)&=\frac1{\pi^2}\int_{\C}\mathrm{e}^{\mathrm{i}\Phi_{x,\tau}(k)}\,\bt_0(k)\dm(k),\\
			U_1(x,\tau)&=\frac1\pi\int_{\C}\mathrm{e}^{\mathrm{i}\Phi_{x,\tau}(k)}\,\bs_0(k)\dm(k).
		\end{align}
	\end{subequations}
	In particular, $q_{\mathrm{lin}}=\mathrm{i}\dbar_x U_1$.
	For $\tau>0$ the stationary points satisfy
	$\partial_k\Phi_{x,\tau}=3\tau k^2-x=0$, so $k_\pm=\pm\sqrt{x/(3\tau)}$.
	On a ray $x=\tau\xi$ with $\xi\ne0$ they remain fixed and distinct.
	As $x/\tau\to0$ they approach the origin. For $x\ne0$ the ratio of
	$\abs{k_+}$ to the stationary-phase width $(\tau\abs{k_+})^{-1/2}$
	is $(\abs{w}/3)^{3/4}$. These lengths are comparable when
	$\abs{x}\asymp\tau^{1/3}$. The rescaling $k=\tau^{-1/3}\kappa$ gives
	$\Phi_{x,\tau}(\tau^{-1/3}\kappa)=2\Rea(\kappa^3-\kappa w)$
	and leads to the Airy profile
	\begin{equation}
		\label{eq:1.4}
		\mathcal A(w)=2\pi^2\,3^{-2/3}\Rea\left[\mathrm{Ai}(\zeta)\,\mathrm{Bi}(\bar\zeta)\right],
		\qquad \zeta=-3^{-1/3}w .
	\end{equation}
	Here $\mathrm{Ai}$ and $\mathrm{Bi}$ are the Airy functions \cite{DLMF}.
	In our normalization $\mathcal A$ is the focal-plane elliptic umbilic
	integral \cite{BNW1979}. Invariance of the phase under conjugation
	and under $(k,x)\mapsto(\bar\alpha k,\alpha x)$, $\alpha=\mathrm{e}^{2\pi\mathrm{i}/3}$,
	gives $\mathcal A(\bar w)=\mathcal A(\alpha w)=\mathcal A(w)$
	(Lemma~\ref{lem:3.5}). This rotation also determines the contribution
	of the quadratic correction at the origin.
	
	The spectral type enters through the amplitude at $k=0$. We use
	the estimates of Nachman \cite{Nachman1996} and Music \cite{Music2014}
	in the form of \cite[Lemma~2.6]{MP2018}, recalled in Theorem~\ref{thm:2.4}(ii).
	Write $\psi_0(x)=a\log\abs{x}+c_\infty+o(1)$ at infinity
	(Lemma~\ref{lem:2.5}).
	
	For critical data, $a=0$ and we normalize $c_\infty=1$. Then
	$\bt_0(k)=O(\abs{k}^{\varepsilon})$ as $k\to0$ for some $\varepsilon>0$.
	Under the hypotheses of Theorem~\ref{thm:1.1}, Proposition~\ref{prop:B.11}
	expresses the linear term through the dipole moment of $q_0\psi_0$.
	If that moment vanishes, the quadratic term is determined by the
	quadrupole moment and a radial coefficient $b$. Both may vanish.
	For $q_0\in\Kcl$, $\bt_0$ extends to a Schwartz function with
	$\bt_0(k)=2\pi b\abs{k}^2+O(\abs{k}^3)$ for some $b\in\R$
	(Lemma~\ref{lem:2.10}).
	
	For subcritical data, $a>0$ and $\bt_0$ extends continuously by $\bt_0(0)=0$.
	For some $\varepsilon>0$, as $k\to0$,
	\begin{equation}
		\label{eq:1.5}
		\bt_0(k)=\frac{\pi}{2}\,\frac{1}{\log(1/\abs{k})+\lambda}+O(\abs{k}^{\varepsilon}),
		\qquad
		\lambda=\frac{c_\infty}{a}-\gamma ,
	\end{equation}
	where $\gamma$ is Euler's constant and $c_\infty/a$ is independent of the normalization of $\psi_0$.
	Proposition~\ref{prop:B.9} gives derivative estimates for the remainder
	in \eqref{eq:1.5}.
	
	To pass from $q_{\mathrm{lin}}$ to $q$ we must control the inverse
	$\dbar$-problem where the stationary points coalesce. The factor
	$1/\bar k$ in $\bs_0$ distinguishes three regimes.
	Under the hypotheses of Theorem~\ref{thm:1.1}, a nonzero dipole produces
	an angular discontinuity in $\bs_0$ with $\nabla\bs_0\notin L^2_{\mathrm{loc}}$
	by \eqref{eq:5.21}, whereas a vanishing dipole gives
	$\bs_0(k)=O(\abs{k})$. For subcritical data,
	$\abs{\bs_0(k)}\sim(2\abs{k}\log(1/\abs{k}))^{-1}$ by \eqref{eq:1.5}.
	Hence $\bs_0\in L^2_{\mathrm{loc}}$ but
	$\bs_0\notin L^{2+\varepsilon}_{\mathrm{loc}}$ for any $\varepsilon>0$.
	
	\subsection{Main results}
	\label{subsec:1.1}
	
For nonzero critical data, Theorem~\ref{thm:1.1} yields $
\lim_{\tau\to\infty}
\tau\norm{q(\cdotarg,\tau)}_\infty=C(q_0)>0.$ For a nonzero dipole,
	$C(q_0)$ is the larger of the $L^\infty$ norm of the self-similar profile
	and the supremum of the stationary-phase amplitudes on nonzero rays.
	If the dipole vanishes, $q=O(\tau^{-4/3})$ for bounded $w$ and the
	leading contribution to the norm comes from $\abs{x}\asymp\tau$.
	
	For subcritical data, Theorem~\ref{thm:1.2} gives a slower decay of
	order $\tau^{-2/3}/\log\tau$. The self-similar region now determines
	the global norm. Its first two logarithmic coefficients coincide with those
	of $q(0,\tau)$, even though the quadratic correction contributes to the
	second profile away from the origin. By Corollary~\ref{cor:1.3}, the
	coefficient of $\tau^{-2/3}/\log\tau$ in the norm is discontinuous at
	each critical datum. Adding $hV$ with $0\le V\in C_0^\infty(\R^2)$,
	$V\neq0$, changes it from zero to the same positive constant
	for every $h>0$.
	
	We use the weighted spaces of Section~\ref{subsec:1.3} and the spectral
	classification of Definition~\ref{def:2.3}. Our standing hypothesis is
	\begin{itemize}[leftmargin=3.2em]
		\item[\Hyp] $q\in L^p_\rho(\R^2)$ is real-valued for some $p\in(1,2)$ and
		$\rho>2/p$, and $L_q\ge0$ (that is, $q$ is critical or subcritical).
	\end{itemize}
	We write $\Hyp_n$ for \Hyp{} with $q\in W^{n,p}_\rho(\R^2)$, $n\in\N_0$.
	In particular $\Hyp_0=\Hyp$ and $L^p_\rho\subset L^1$ since $\rho p'>2$.
	The class $\Kcl$ provides compactly supported critical examples.
	Every nonzero nonnegative $q_0\in C_0^\infty(\R^2)$ is subcritical
	(Corollary~\ref{cor:2.6}(ii) and Example~\ref{ex:2.7}(b)).
	
	In Theorems~\ref{thm:1.1} and~\ref{thm:1.2}, we write $\bt_0=\Tmap q_0$ and,
	for $k\ne0$, $\bs_0(k)=\bt_0(k)/(\pi\bar k)$. For $\tau>0$, set
	$w=\tau^{-1/3}x$ and $\zeta=-3^{-1/3}w$. For $x\ne0$, write
	$\theta=\arg x\in(-\pi,\pi]$ and $k_+=\sqrt{x/(3\tau)}$,
	using the principal square root. Unless otherwise indicated, the implicit
	constants in the two theorems may depend on $q_0,p,\rho$ and, in
	Theorem~\ref{thm:1.1}, on $\varepsilon$.
	\par\Needspace{11\baselineskip}
	\begin{theorem}
		\label{thm:1.1}
		Suppose that $q_0$ is critical and satisfies $\Hyp_6$ with $\rho\ge13$.
		Let $q$ be the IST solution of \eqref{eq:1.1} with initial data $q_0$ and
		$\psi_0$ the positive zero-energy solution of Theorem~\ref{thm:2.4}(i), normalized
		by $c_\infty=1$. For $j=1,2$, write $M_{j,0}=\int_{\R^2}x^j q_0\psi_0\dm$ for the dipole and
		quadrupole moments in \eqref{eq:B.1}. For each $0<\varepsilon<1$,
		the following conclusions hold for all sufficiently large $\tau$.
		\begin{enumerate}[label=(\roman*),leftmargin=2em]
			\item  Let $M_{1,0}\neq0$. For all $x\in\C$, we have
			\[
			q(x,\tau)=\frac{2}{3\tau}\,\Rea\left(M_{1,0}\left[\mathrm{Ai}'(\zeta)\,\mathrm{Bi}(\bar\zeta)
			+\mathrm{Bi}'(\zeta)\,\mathrm{Ai}(\bar\zeta)\right]\right)
			+O\left(\tau^{-1-\varepsilon/3}\jap{w}^{\varepsilon/2}\right),
			\]
			and, with $p_1(k)=2\mathrm{i}\Rea(M_{1,0}k)$ and
			$\mathcal P_{p_1}$ as in \eqref{eq:3.10}, the global norm satisfies
			\[
			\lim_{\tau\to\infty}\tau\norm{q(\cdotarg,\tau)}_\infty
			=C_{\mathrm{dip}}
			:=\max\left\{\norm{\mathcal P_{p_1}}_\infty,\,
			\tfrac13\norm{\bs_0}_{L^\infty(\C)}\right\}\in(0,\infty).
			\]
			\item Let $M_{1,0}=0$. Then
			$\bt_0(k)=-\Rea(M_{2,0}k^2)+2\pi b\,\abs{k}^2+O(\abs{k}^{2+\varepsilon})$ as $k\to0$,
			where $b\in\R$ is given by \eqref{eq:B.26}. Uniformly in $x\in\C$,
			$q-q_{\mathrm{lin}}=O(\tau^{-2+\varepsilon})$ and
			\begin{equation}
				\begin{split}
					\label{eq:1.6}
					q(x,\tau)&=-\tau^{-4/3}\left(
					\frac{2\Rea(M_{2,0}w)}{3^{5/3}}\Rea\left[\mathrm{Ai}(\zeta)\,\mathrm{Bi}(\bar\zeta)\right]
					+\frac{4\pi b}{3^{4/3}}\Rea\left[\mathrm{Ai}'(\zeta)\,\mathrm{Bi}'(\bar\zeta)\right]\right)
					\\&+O\left(\tau^{-(4+\varepsilon)/3}\jap{w}^{(1+\varepsilon)/2}\right).
				\end{split}
			\end{equation}
			The profile in \eqref{eq:1.6} vanishes identically if and only if $M_{2,0}=b=0$.
			For $M_{2,0}=0$ the expansion reduces to
			\begin{equation}
				\label{eq:1.7}
				q(x,\tau)=-\frac{4\pi}{3^{4/3}}\,b\,\tau^{-4/3}\,\Rea\left[\mathrm{Ai}'(\zeta)\,\mathrm{Bi}'(\bar\zeta)\right]
				+O\left(\tau^{-(4+\varepsilon)/3}\jap{w}^{(1+\varepsilon)/2}\right).
			\end{equation}
			For every datum with $M_{1,0}=0$, we have
			\[
			\norm{q(\cdotarg,\tau)}_\infty
			=\frac{\norm{\bs_0}_\infty}{3\tau}+O(\tau^{-4/3}).
			\]
			If $q_0\in\Kcl$, the remainder in \eqref{eq:1.7} is $O(\tau^{-5/3}\jap{w})$, and
			$q(0,\tau)=4\pi\,3^{-3/2}\Gamma(\frac13)^{-2}b\,\tau^{-4/3}+O(\tau^{-5/3})$.
			\item For $\abs{x}\ge3\tau^{1/3}$, we obtain
			\begin{equation}
				\label{eq:1.8}
				q(x,\tau)=\frac{1}{3\tau}\,\Rea\left[\mathrm{e}^{\mathrm{i}\Phi_{x,\tau}(k_+)-\mathrm{i}\theta/2}\bs_0(k_+)\right]+E,
			\end{equation}
			where the remainder satisfies
			\[
			E=\begin{cases}
				O\!\left(\tau^{-1/2}\abs{x}^{-3/2}+\tau^{-4/3+\varepsilon}\right),
				& M_{1,0}\ne0,\\[2pt]
				O\!\left((\tau\abs{x})^{-1}+\tau^{-2+\varepsilon}\right),
				& M_{1,0}=0 .
			\end{cases}
			\]
		\end{enumerate}
	\end{theorem}
	
	For subcritical data the rescaling $k=\tau^{-1/3}\kappa$ replaces
	$\lambda$ in the logarithmic denominator of \eqref{eq:1.5} by
	$\lambda+\tfrac13\log\tau$ (Remark~\ref{rem:2.14}). The resulting
	self-similar term has size $\tau^{-2/3}/\log\tau$ at the origin and
	dominates the $O(\tau^{-1})$ contribution along each fixed nonzero ray.
	\par\Needspace{12\baselineskip}
	\begin{theorem}
		\label{thm:1.2}
		Suppose that $q_0$ is subcritical and satisfies $\Hyp_6$ with $\rho\ge13$.
		Let $q$ be the IST solution with initial data $q_0$, and let $\lambda$ be
		as in \eqref{eq:1.5}. The following estimates hold for all sufficiently large $\tau$.
		\begin{enumerate}[label=(\roman*),leftmargin=2em]
			\item \emph{Uniform Airy approximation and
				$L^\infty$-norm asymptotics.} For all $x\in\C$,
			\begin{equation}
				\label{eq:1.9}
				q(x,\tau)=\frac{3^{1/3}\pi\,\tau^{-2/3}}{\log\tau+3\lambda}\,
				\Rea\left[\mathrm{Ai}(\zeta)\,\mathrm{Bi}(\bar\zeta)\right]
				+O\left(\tau^{-2/3}(\log\tau)^{-2}\right).
			\end{equation}
			The maximum of $\abs{\mathcal A}$ is attained only at $w=0$ and is nondegenerate.
			The spatial $L^\infty$ norm satisfies
			\begin{equation}
				\label{eq:1.10}
				\norm{q(\cdotarg,\tau)}_\infty
				=\frac{c_*\,\tau^{-2/3}}{\log\tau+3\lambda+\gamma+\frac32\log 3}
				+O\!\left(\tau^{-2/3}(\log\tau)^{-3}\right),
			\end{equation}
			where $c_*=\pi/(\sqrt3\,\Gamma(\frac23)^2)$. Moreover,
			\begin{equation}
				\label{eq:1.11}
				q(0,\tau)=\norm{q(\cdotarg,\tau)}_\infty
				+O\!\left(\tau^{-2/3}(\log\tau)^{-3}\right).
			\end{equation}
			\item \emph{Oscillatory region and nonzero rays.} For $\abs{x}\ge3\tau^{1/3}$,
			\begin{equation}
				\label{eq:1.12}
				\begin{split}
					q(x,\tau)=\frac{1}{3\tau}\Rea\!\left[
					\mathrm{e}^{\mathrm{i}\Phi_{x,\tau}(k_+)-\mathrm{i}\theta/2}\bs_0(k_+)\right]
					+O\!\left(
					\frac{\abs{x}^{-2}}{\log(\mathrm{e}+\abs{k_+}^{-1})}
					+\frac{(\tau\abs{x})^{-1/2}}{(\log\tau)^2}\right).
				\end{split}
			\end{equation}
			For $x=\tau\xi$ with $\xi$ in a compact set $K\subset\C\setminus\{0\}$,
			\begin{equation}
				\label{eq:1.13}
				q(\tau\xi,\tau)=\frac1{3\tau}\Rea\!\left[
				\mathrm{e}^{\mathrm{i}\Phi_{\tau\xi,\tau}(k_+)-\mathrm{i}\theta/2}\bs_0(k_+)\right]
				+O_K\!\left(\tau^{-1}(\log\tau)^{-2}\right)
			\end{equation}
			uniformly on $K$, where $k_+=\sqrt{\xi/3}$ and $\theta=\arg\xi$. Moreover,
			\begin{equation}
				\label{eq:1.14}
				\sup_{\xi\in K}\abs{q(\tau\xi,\tau)-q_{\mathrm{lin}}(\tau\xi,\tau)}
				\le C_K\,\tau^{-1}(\log\tau)^{-2}.
			\end{equation}
			In both ray estimates, the time threshold may also depend on $K$.
			\item Quadratic nonlinear correction. With $q_{\mathrm{lin}}$ and $U_1$ as in
			\eqref{eq:1.3}, uniformly in $x\in\C$,
			\begin{subequations}
				\label{eq:1.15}
				\begin{align}
					q(x,\tau)&=q_{\mathrm{lin}}(x,\tau)+\abs{U_1(x,\tau)}^2
					+O\!\left(\tau^{-2/3}(\log\tau)^{-3}\right),\\
					\abs{U_1(x,\tau)}&=O\!\left(\tau^{-1/3}(\log\tau)^{-1}\right).
				\end{align}
			\end{subequations}
			See Proposition~\ref{prop:6.12} for the two profiles in \eqref{eq:6.17}.
		\end{enumerate}
	\end{theorem}
	
	\begin{corollary}
		\label{cor:1.3}
		Fix $1<p<2$ and $\rho\ge13$. For every $q_0$ satisfying $\Hyp_6$
		with these exponents, the corresponding IST solution satisfies
		\[
		\mathfrak A(q_0)
		:=\lim_{\tau\to\infty}\tau^{2/3}\log\tau\,\norm{q(\cdotarg,\tau)}_\infty
		=\begin{cases}
			0, & \text{if $q_0$ is critical},\\
			c_*, & \text{if $q_0$ is subcritical},
		\end{cases}
		\]
		where $c_*=\pi/(\sqrt3\,\Gamma(\tfrac23)^2)$.
		If $q_0$ is critical and $0\le V\in C_0^\infty(\R^2)$ is nonzero,
		then $q_0+hV$ is subcritical and $\mathfrak A(q_0+hV)=c_*$ for every $h>0$.
		In particular, $\mathfrak A$ is discontinuous at every critical datum in the
		relative $W^{6,p}_\rho(\R^2)$ topology of this class.
	\end{corollary}
	
	\begin{proof}
		The limit follows from Theorem~\ref{thm:1.1}(i)--(ii) and \eqref{eq:1.10}.
		For critical $q_0$, set $q_h=q_0+hV$. Since $L_{q_h}\ge L_{q_0}\ge0$,
		$q_h$ satisfies $\Hyp_6$. We verify subcriticality directly
		(cf.\ \cite[\S3]{MP2018}).
		For $s\in\{0,h\}$ let $\psi_s$ be the positive solution of
		$L_{q_s}\psi_s=0$ from Theorem~\ref{thm:2.4}(i), with constants
		$a_s,c_s$ as in \eqref{eq:2.20}. We have $a_0=0$ and normalize
		$\psi_0$ by $c_0=1$. With $F_s=q_s\psi_s$, the proof of
		Lemma~\ref{lem:2.5} gives
		\[
		\psi_s(x)=c_s+\frac2\pi\int_{\R^2}\log\abs{x-y}\,F_s(y)\dm(y),
		\qquad \int_{\R^2}F_s\dm=\frac\pi2 a_s .
		\]
		By \eqref{eq:2.21}, $F_s\in L^1\cap L^p$ with a finite logarithmic moment.
		These bounds and $\log\abs{\cdotarg}\in L^{p'}(B_1)$ justify Fubini's
		theorem for the logarithmic kernel. Symmetry cancels the double integrals, giving
		\[
		\frac\pi2 a_h
		=\int_{\R^2}(F_h\psi_0-F_0\psi_h)\dm
		=h\int_{\R^2}V\psi_0\psi_h\dm>0 .
		\]
		Thus $q_h$ is subcritical by Theorem~\ref{thm:2.4}(i).
		As $h\downarrow0$, $q_h\to q_0$ in $W^{6,p}_\rho(\R^2)$,
		while $\mathfrak A(q_h)=c_*>0=\mathfrak A(q_0)$.
	\end{proof}
	
	The six integrations by parts near zero in Lemma~\ref{lem:3.3} require six
	symbol derivatives. For $N=6$, $\rho\ge13$ supplies moments through order
	$12$ (Lemma~\ref{lem:A.1}). With $n=N=6$, \eqref{eq:A.5} allows $\sigma=3$
	for $j=0,1$ and $\sigma_{\mathrm{lin}}=0$ for $2\le j\le6$.
	Higher regularity improves the high-frequency errors in \eqref{eq:3.17}
	and \eqref{eq:4.10}.
	
\begin{figure}[t]
		\centering
		\includegraphics[width=0.95\textwidth]{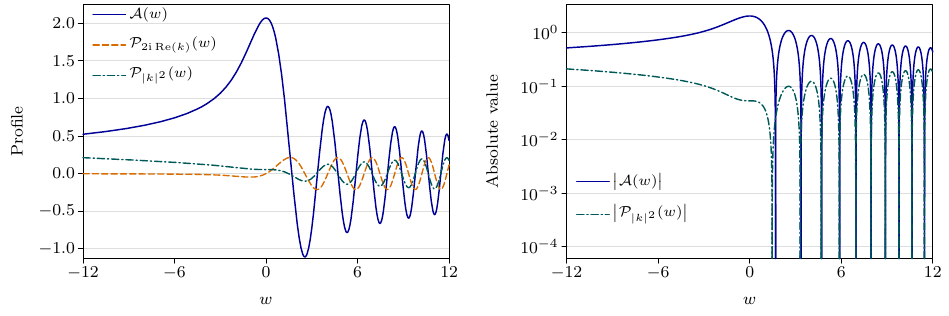}
		\caption{Airy profiles on the real $w$-axis. Left, $\mathcal A$ (solid),
			$\mathcal P_{2\mathrm{i}\Rea(k)}$ (dashed) and $\mathcal P_{\abs{k}^2}$
			(dash-dotted). Right, the moduli of the first and third profiles on a
			logarithmic scale. Their envelopes have orders $w^{-1/2}$ and $w^{1/2}$
			as $w\to+\infty$ by \eqref{eq:3.11} and \eqref{eq:3.15}.}
		\label{fig:profiles}
	\end{figure}

	Table~\ref{tab:results} compares the self-similar and global
	$L^\infty$ scales in the two theorems and records the size of the
	nonlinear correction relative to the self-similar scale.
	Fig.~\ref{fig:profiles} in Section~\ref{subsec:3.2} illustrates the
	Airy profiles along the real $w$-axis.
	\suppressfloats[t]
	\begin{table}[t]
		\centering
		\small
		\begin{tabular}{@{}llll@{}}
			\hline
			data & self-similar profile ($\abs{x}\lesssim\tau^{1/3}$)
			& global $\norm{q(\cdotarg,\tau)}_\infty$
			& \begin{tabular}[b]{@{}l@{}}$(q-q_{\mathrm{lin}})/$\\ profile scale\end{tabular} \\
			\hline
			critical, $M_{1,0}\neq0$
			& dipole Airy, $\tau^{-1}$ (Theorem~\ref{thm:1.1}(i))
			& $\sim C_{\mathrm{dip}}/\tau$
			& $O(\tau^{-1/3+\varepsilon})$ \\[0.6ex]
			critical, $M_{1,0}=0$, $M_{2,0}\neq0$
			& quadrupole + radial Airy, $\tau^{-4/3}$, \eqref{eq:1.6}
			& $\sim\norm{\bs_0}_\infty/(3\tau)$
			& $O(\tau^{-2/3+\varepsilon})$ \\[0.6ex]
			critical, $M_{1,0}=M_{2,0}=0$, $b\neq0$
			& radial Airy, $\tau^{-4/3}$, \eqref{eq:1.7}
			& $\sim\norm{\bs_0}_\infty/(3\tau)$
			& $O(\tau^{-2/3+\varepsilon})$ \\[0.6ex]
			subcritical
			& universal Airy, $\tau^{-2/3}(\log\tau)^{-1}$, \eqref{eq:1.9}
			& $\sim c_*\tau^{-2/3}(\log\tau)^{-1}$
			& $O((\log\tau)^{-1})$ \\
			\hline
		\end{tabular}
		\caption{Self-similar profiles and global
			$L^\infty$ decay for critical and subcritical data.
			The last column divides $q-q_{\mathrm{lin}}$ by the scale in column two,
			even at profile zeros. For nonzero critical data with $M_{1,0}=M_{2,0}=b=0$,
			the profile in \eqref{eq:1.6} vanishes but the norm still has order $\tau^{-1}$.}
		\label{tab:results}
	\end{table}
	
	When $M_{1,0}\ne0$, the dipole profile and the ray amplitude have
	the same upper limit in modulus in the transition region.
	Indeed, at the end of Section~\ref{subsec:5.3} we prove
	\[
	\limsup_{\abs{w}\to\infty}\abs{\mathcal P_{p_1}(w)}
	=\frac{2\abs{M_{1,0}}}{3\pi}
	=\tfrac13\limsup_{k\to0}\abs{\bs_0(k)} .
	\]
	For $\tau^{1/3}\ll\abs{x}\ll\tau$ the error in \eqref{eq:1.8}
	is $o(\tau^{-1})$ if $\varepsilon<1/3$, so this region cannot increase
	the leading constant in Theorem~\ref{thm:1.1}(i).
	
	For subcritical data, the first two coefficients of the global norm
	can be computed at the origin. The leading profile $\mathcal A$ decays
	at infinity and its modulus has a unique nondegenerate maximum at zero.
	The second profile $D$ in \eqref{eq:6.17} is bounded and satisfies
	$D(w)-D(0)=O(\abs{w}^2)$ near zero (Proposition~\ref{prop:6.12}).
	Together with the uniform remainder, these facts give \eqref{eq:1.11}.
	The profile $\mathcal B_0$ in the leading term of $U_1$ satisfies
	$\mathcal B_0(\alpha w)=\bar\alpha\mathcal B_0(w)$ for
	$\alpha=\mathrm{e}^{2\pi\mathrm{i}/3}$. Hence $\mathcal B_0(0)=0$,
	and the quadratic term in $D$ vanishes at the origin. The linear
	expansion in Proposition~\ref{prop:4.5} therefore determines both
	coefficients in \eqref{eq:1.10}.
	
	For the same data, the error in \eqref{eq:1.12} is little-$o$ of the
	stationary-phase envelope $\abs{\bs_0(k_+)}/(3\tau)$ throughout
	$\tau^{1/3}\ll\abs{x}\ll\tau$ (Remark~\ref{rem:6.13}(b)).
	This comparison remains meaningful at zeros of the oscillation.
	On compact sets of nonzero velocities, \eqref{eq:1.13} gives an
	absolute error $o(\tau^{-1})$.
	
	For each fixed $\tau$, the multiplier in \eqref{eq:2.9} is
	$1+O_\tau(\abs{k}^3)$ as $k\to0$. Hence the coefficients in the
	small-$k$ expansion of $\bt(\cdotarg,\tau)$ that determine the
	self-similar profiles are independent of $\tau$. In the critical case
	these are $M_{1,0}$ in \eqref{eq:B.25} and, when $M_{1,0}=0$,
	$M_{2,0}$ and $b$ in \eqref{eq:B.27}. In the subcritical case the
	parameter $\lambda$ in \eqref{eq:1.5} is likewise unchanged.
	For $\tau\to-\infty$, Lemma~\ref{lem:2.13} allows us to apply the two
	theorems to $q_0(-x)$ and reflect the spatial variable. This replaces
	$M_{1,0}$ by $-M_{1,0}$ and preserves $M_{2,0}$, $b$ and $\lambda$
	whenever defined. This limit corresponds to $t\to+\infty$ in the
	convention $Q(x,t)=4q(x,-t)$ of \cite{NPT2025}.
	
	\subsection{Outline of the proofs}
	\label{subsec:1.2}
	
	We prove Theorems~\ref{thm:1.1} and~\ref{thm:1.2} in
	Sections~\ref{subsec:5.3} and~\ref{subsec:6.3}, respectively.
	In both cases we first analyse $q_{\mathrm{lin}}$ and then estimate
	the nonlinear correction uniformly in $x$. By Section~\ref{sec:2},
	the normalized CGO solution satisfies
	\[
	\mu=1+T\mu,\qquad
	Tf=P_k\left[\mathrm{e}^{\mathrm{i}\Phi_{x,\tau}}\bs_0\,\bar f\right],
	\]
	where $T$ is antilinear and $P_k$ is the solid Cauchy transform in $k$.
	The amplitude in the reconstruction integral \eqref{eq:2.35} is $\bs_0\bar\mu$.
	
	Sections~\ref{sec:3} and~\ref{sec:4} treat the oscillatory integral for
	$q_{\mathrm{lin}}$. Localization near the two stationary points,
	integration by parts away from them and a separate estimate at zero
	give bounds uniform as the points coalesce. For subcritical data,
	\eqref{eq:4.2} represents the logarithmic amplitude near zero as a
	Laplace integral of homogeneous amplitudes $\abs{k}^s$. After the
	cubic rescaling, the weight $\mathrm{e}^{-s(\lambda+\frac13\log\tau)}$
	localizes this integral near $s=0$. The first two terms of
	$q_{\mathrm{lin}}$ are thus determined by the value and right
	derivative of $\mathcal A_s$ in \eqref{eq:4.4} at $s=0$.
	
	To estimate the nonlinear correction in Sections~\ref{sec:5}
	and~\ref{sec:6}, we adapt Perry's analysis of the defocusing DS~II
	inverse $\dbar$-problem \cite{Perry2016} to the cubic phase.
	We show that $T^2$ tends to zero in operator norm on $L^4(\C)$,
	uniformly in $x$. Splitting the Neumann series into even and odd terms gives
	two functions satisfying the spatial part \eqref{eq:5.15} of the DS~II
	Lax pair. The resulting Miura-type identity \eqref{eq:5.16} expresses
	$q$ as $\mathrm{i}\dbar_x U+\abs{U}^2$.
	
	For critical data with vanishing dipole moment, $\bs_0$ vanishes at
	zero and $\nabla\bs_0\in L^2$. When the dipole moment is nonzero,
	Lemma~\ref{lem:5.8} treats the angular singularity in \eqref{eq:5.21}
	by estimating the contribution near zero separately. In each case
	the nonlinear error is small enough to compare the self-similar and
	ray contributions to the norm.
	
	For subcritical data we use the Stein--Weiss inequality near zero
	and the norm \eqref{eq:6.6}, which controls a spectral derivative only
	outside the disc $\abs{k}\le\tfrac12\tau^{-1/3}$. This gives
	$\norm{T^2}_{L^4\to L^4}=O((\log\tau)^{-1})$
	(Lemma~\ref{lem:6.6}(iii)). The cancellation in Lemma~\ref{lem:6.8}
	and the estimates in Theorem~\ref{thm:6.9} isolate $\abs{U_1}^2$
	to the accuracy of \eqref{eq:1.15}. In the oscillatory region,
	separating the scales $\abs{x}^{-1}$ and $\abs{k_+}$ gives the sharper
	estimate in Proposition~\ref{prop:6.11}.
	
	Appendix~\ref{app:A} derives pointwise derivative bounds away from
	zero under the additional regularity and decay assumptions of the
	main theorems. Appendix~\ref{app:B} gives the expansions at zero with
	derivative bounds on the remainders (Propositions~\ref{prop:B.9}
	and~\ref{prop:B.11}). The identification of the IST and Miura
	solutions in Appendix~\ref{app:C} is independent of the asymptotic
	analysis.
	
	\subsection{Notation}
	\label{subsec:1.3}
	
	We write $\N_0=\{0,1,2,\ldots\}$. We identify $\R^2$ with $\C$, writing $x=x_1+\mathrm{i}x_2$
	for the spatial variable and $k=k_1+\mathrm{i}k_2$ for the spectral variable. We use $\rd m$ for
	Lebesgue measure on $\R^2\simeq\C$ and the Wirtinger derivatives
	\[
	\partial_x=\tfrac12\left(\partial_{x_1}-\mathrm{i}\partial_{x_2}\right),
	\qquad
	\dbar_x=\tfrac12\left(\partial_{x_1}+\mathrm{i}\partial_{x_2}\right),
	\]
	and likewise $\partial_k,\dbar_k$ in the spectral variable. Unless a subscript indicates
	otherwise, $\partial$ and $\dbar$ act on the spatial variable. In these conventions
	$\partial_x\mathrm{e}^{\mathrm{i}kx}=\mathrm{i}k\,\mathrm{e}^{\mathrm{i}kx}$ and
	\begin{equation}
		\label{eq:1.16}
		\dbar_x\partial_x=\tfrac14\Delta .
	\end{equation}
	We denote the array of real partial derivatives of order $j\in\N_0$ by $\nabla^j f$ (with
	$\nabla^0 f=f$), equipped with its Euclidean norm $\abs{\nabla^j f}$, and write $\nabla\cdot$
	for the divergence in the real coordinates.
	We use the Fourier convention of Music and Perry \cite{MP2018}. Set
	\begin{equation}
		\label{eq:1.17}
		e_k(x)=\exp\!\left(\mathrm{i}\left(kx+\overline{kx}\right)\right)
		=\exp\left(2\mathrm{i}\Rea(kx)\right),
		\qquad k,x\in\C .
	\end{equation}
	Then $e_k(x)=e_x(k)$, $\overline{e_k(x)}=e_{-k}(x)$ and
	\begin{equation}
		\label{eq:1.18}
		\partial_x e_k(x)=\mathrm{i}k\,e_k(x),\qquad
		\dbar_x e_k(x)=\mathrm{i}\bar k\,e_k(x).
	\end{equation}
	The Fourier transform and its inverse are then given by
	\begin{subequations}
		\label{eq:1.19}
		\begin{align}
			(\Fmap f)(k)&=\frac1\pi\int_{\R^2}e_k(x)f(x)\dm(x),
			\\
			(\Fmap^{-1}g)(x)&=\frac1\pi\int_{\R^2}e_{-x}(k)g(k)\dm(k).
		\end{align}
	\end{subequations}
	This normalization makes $\Fmap$ unitary on $L^2(\R^2)$.
	The solid Cauchy transform in the spectral variable is
	\[
	[P_kf](k)=\frac1\pi\int_{\C}\frac{f(\zeta)}{k-\zeta}\dm(\zeta),
	\]
	so that $\dbar_kP_kf=f$ for $f\in C_0^\infty(\C)$. We denote the same solid Cauchy transform
	in the spatial variable by $P_x$ and use $\dbar_x^{-1}f=P_xf$ and
	$\partial_x^{-1}f=\overline{P_x\bar f}$, with the inverses decaying at infinity for
	$f\in C_0^\infty(\C)$. For their mapping properties see \cite{MP2018}.
	
	\begin{table}[tbp]
		\centering\small
		\caption{Scales, spectral weights and operators.}
		\label{tab:notation}
		\begin{tabular}{@{}p{.23\linewidth}p{.70\linewidth}@{}}
			\hline
			Notation & Meaning and defining formula \\ \hline
			$\Lambda,\mathcal L_\tau,\mathcal A$ & $\Lambda=\tau r_+^3$ with $r_+=\abs{k_+}$. See \eqref{eq:3.5} and \eqref{eq:3.9} for the integral and the Airy profile.\\
			$\sigma,\sigma_{\mathrm{lin}}$ & Decay exponents in \eqref{eq:A.5}
			for orders $j=0,1$ and $2\le j\le N$, respectively.\\
			$\varrho,\beta,\delta,\ell_\tau,\lambda_\tau$ &
			Stationary width $\varrho$ and $\beta=r_++\varrho$ in \eqref{eq:5.3},
			cubic scale $\delta=\tau^{-1/3}$ and $\ell_\tau=\log(1/\delta)$ in \eqref{eq:6.1},
			and $\lambda_\tau=\lambda+\ell_\tau$ in \eqref{eq:4.3}. The exponent
			$\rho$ in $\Hyp_n$ weights the spatial variable.\\
			$\omega_{m,\sigma},\omega_{\log,\sigma}$ & Polynomial and logarithmic spectral weights in \eqref{eq:3.4} and \eqref{eq:4.8}.\\
			$\chi_0,\chi_\varrho,\eta_\varrho,\mathcal G$ & Radial cutoff, cutoffs of the stationary neighbourhoods with $\chi_\varrho=1-\eta_\varrho$, and the integration-by-parts kernel $\mathcal G=\eta_\varrho/(\mathrm{i}\dbar_k\Phi)$, all in \eqref{eq:5.4}.\\
			$T,\mathcal C_\pm$ & Inverse $\dbar$-integral operator $T=T_{x,\tau}$ of \eqref{eq:5.1} (built from the solid Cauchy transform $P_k=\dbar_k^{-1}$) and the oscillatory Cauchy transforms \eqref{eq:5.7}.\\
			$\nu_1,\nu_2,X,Y,U,V,U_1$ &
			Even and odd terms of $\mu$ in \eqref{eq:5.12} and their derivatives
			$X=\partial_x\nu_1$, $Y=\dbar_x\nu_2$ in \eqref{eq:5.13}.
			See \eqref{eq:5.14} for $U,V$ and \eqref{eq:1.3} for the linear term $U_1$.\\
			$\Sigma_N(\Omega),\mathcal S_N^\alpha$ & Weighted symbols on $\C\setminus\{0\}$ and symbols of order $\alpha$ near zero. See Definitions~\ref{def:3.1} and~\ref{def:3.2}.\\
			$\mathcal N(a),\mathfrak N(h)$ & The amplitude bound \eqref{eq:5.8} for $a(0)=0$, and the localized derivative norm \eqref{eq:6.6} for the unknown $h$.\\
			\hline
		\end{tabular}
	\end{table}
	
	Write $\jap{x}=(1+\abs{x}^2)^{1/2}$, $\norm{\cdotarg}_p=\norm{\cdotarg}_{L^p(\C)}$
	and let $1/p+1/p'=1$. For $1<p<2$ put $1/\tilde p=1/p-1/2$.
	For $\rho\in\R$, $1\le p\le\infty$ and $n\in\N_0$, our weighted spaces
	\cite{MP2018} are defined by finiteness of the norms
	\[
	\norm{f}_{L^p_\rho}=\norm{\jap{\cdotarg}^{\rho}f}_p,\qquad
	\norm{f}_{W^{n,p}_\rho}=\sum_{j=0}^n\norm{\nabla^j f}_{L^p_\rho},
	\]
	with weak derivatives. We write $W^{n,p}=W^{n,p}_0$ and set
	$\norm{f}_{C^N(K)}=\max_{0\le j\le N}\sup_K
	\abs{\nabla^jf}$.
	For Banach spaces $X$ and $Y$, let $\mathcal B(X,Y)$
	denote the space of bounded linear operators from
	$X$ to $Y$, with $\mathcal B(X)=\mathcal B(X,X)$.
	In expressions involving antilinear operators,
	$\mathcal B(X,Y)$ is understood with respect to
	the underlying real Banach spaces.
	
	We denote the indicator of $E$ by $\mathbf 1_E$ and the disc about $x_0$
	of radius $r$ by $B_r(x_0)$, with $B_r=B_r(0)$. We write $A\lesssim B$ if $A\le CB$, where $C$
	is independent of the asymptotic variables. Subscripts indicate permitted
	parameter dependence. We use $A\asymp B$ for $A\lesssim B\lesssim A$,
	$A\sim B$ for $A/B\to1$, and $A\ll B$ for $A/B\to0$.
	Table~\ref{tab:notation} collects the notation used across sections.
	
	\section{Zero-energy scattering for the Novikov--Veselov equation}
	\label{sec:2}
	
	\subsection{Direct and inverse scattering for the NV equation}
	\label{subsec:2.1}
	
	\begin{remark}
		\label{rem:2.1}
		\begin{enumerate}[label=(\alph*),leftmargin=2em]
			\item We choose the sign in \eqref{eq:1.1} to agree with the scattering
			evolution \eqref{eq:2.9} and \cite[Corollary~6.2]{MP2018}. The linearized
			equation is $\partial_\tau q_{\mathrm{lin}}=(\partial^3+\dbar^{\,3})q_{\mathrm{lin}}$.
			The zero-energy equation displayed in the introduction of \cite{MP2018}
			has the opposite time orientation.
			\item By \eqref{eq:1.16}, the Schr\"odinger operator of \cite{MP2018}
			is $-\dbar\partial+q=\frac14(-\Delta+4q)$. In the normalization
			$-\Delta+Q$ used in \cite{Nachman1996,LMSS2012,Perry2014}, the
			potential is $Q=4q$, and \eqref{eq:1.1} becomes, for $Q(x,t)=4q(x,-t)$,
			the equation of Nachman, Perry and Tataru \cite{NPT2025},
			\begin{equation}
				\label{eq:2.1}
				Q_t+(\partial^3+\dbar^{\,3})Q=\tfrac34\left[\partial\left(Q\,\dbar^{-1}\partial Q\right)
				+\dbar\left(Q\,\partial^{-1}\dbar Q\right)\right].
			\end{equation}
			\item Equation \eqref{eq:1.1} is invariant under translations
			$q\mapsto q(x+h,\tau)$, under the dilations
			$q\mapsto r^2q(r x,r^3\tau)$, $r>0$, and under the
			reflection $q\mapsto q(-x,-\tau)$. In particular it suffices to study
			the limit $\tau\to+\infty$.
		\end{enumerate}
	\end{remark}
	
	We use the normalization of \cite{MP2018} for zero-energy scattering
	\cite{BLMP1987,Nachman1996,LMS2007}.
	For real $q\in L^p(\R^2)$, $1<p<2$, and $k\in\C\setminus\{0\}$,
	a CGO solution $\psi(\cdotarg,k)$ satisfies
	\begin{equation}
		\label{eq:2.2}
		-\partial_x\dbar_x\psi+q\psi=0,
		\qquad
		\mathrm{e}^{-\mathrm{i}kx}\psi(\cdotarg,k)-1\in W^{1,\tilde p}(\R^2).
	\end{equation}
	The normalized CGO solution $\mu(x,k)=\mathrm{e}^{-\mathrm{i}kx}\psi(x,k)$ satisfies
	\begin{equation}
		\label{eq:2.3}
		\dbar_x(\partial_x+\mathrm{i}k)\mu(x,k)=q(x)\mu(x,k),
		\qquad
		\mu(\cdotarg,k)-1\in W^{1,\tilde p}(\R^2).
	\end{equation}
	A point $k\in\C\setminus\{0\}$ is called exceptional if the
	homogeneous equation $\dbar_x(\partial_x+\mathrm{i}k)h=qh$ has a nontrivial
	solution $h\in W^{1,\tilde p}(\R^2)$. At non-exceptional $k$ the solution
	of \eqref{eq:2.3} is unique and bounded by Sobolev embedding.
	For $q\in L^1$, as under \Hyp, the scattering transform is the absolutely convergent integral
	\begin{equation}
		\label{eq:2.4}
		\bt(k)=\int_{\R^2}e_k(x)\,q(x)\,\mu(x,k)\dm(x).
	\end{equation}
	The direct scattering map $\Tmap$ sends $q$ to its zero-energy scattering transform $\bt$. We set
	\begin{equation}
		\label{eq:2.5}
		\bs(k)=\frac{\bt(k)}{\pi\bar k}.
	\end{equation}
	We call $\bs$ the $\dbar$-scattering datum, as it serves as the coefficient in the inverse $\dbar_k$-equation below.
	
	Conversely, fix $2<\tilde r<\infty$ and $1/d=1/2+1/\tilde r$.
	For $\bs\in L^2(\C)\cap L^d(\C)$ consider the inverse problem
	\begin{equation}
		\label{eq:2.6}
		\dbar_k\mu(x,k)=e_{-x}(k)\,\bs(k)\,\overline{\mu(x,k)},
		\qquad
		\mu(x,\cdotarg)-1\in L^{\tilde r}(\C),
	\end{equation}
	and, whenever the reconstruction is defined, set
	\begin{equation}
		\label{eq:2.7}
		q(x)=\frac{\mathrm{i}}{\pi}\,\dbar_x\left(\int_{\C}e_{-x}(k)\,\bs(k)\,
		\overline{\mu(x,k)}\dm(k)\right).
	\end{equation}
	We denote the resulting inverse scattering map by $\Qmap\colon\bt\mapsto q$.
	Since $\bs\,\overline{(\mu-1)}\in L^d$ by H\"older's inequality, the right-hand
	side of \eqref{eq:2.6} belongs to $L^d$. Thus \cite[Lemma~2.2]{MP2018},
	applied to $\mu-1$, gives the equivalent integral equation in $1+L^{\tilde r}$
	\begin{equation}
		\label{eq:2.8}
		\mu(x,\cdotarg)=1+T_x\mu(x,\cdotarg),
		\qquad
		(T_xf)(k)=P_k\left[e_{-x}(\cdotarg)\,\bs(\cdotarg)\,\overline{f(\cdotarg)}\right](k),
	\end{equation}
	where $T_x$ is the antilinear inverse $\dbar$-integral operator.
	
	Starting with $\bt_0=\Tmap q_0$ and $\bs_0=\bt_0/(\pi\bar k)$, the IST
	construction of Music and Perry \cite{MP2018} evolves the scattering data by
	\begin{equation}
		\label{eq:2.9}
		\bt(k,\tau)=\exp\left(\mathrm{i}\tau(k^3+\bar k^3)\right)\bt_0(k),
		\qquad
		\bs(k,\tau)=\exp\left(\mathrm{i}\tau(k^3+\bar k^3)\right)\bs_0(k),
	\end{equation}
	and then applies $\Qmap$ as in \eqref{eq:1.2}. Under $\Hyp_5$ this gives
	the global classical solution of Proposition~\ref{prop:2.15}.
	Explicitly, $q(x,\tau)$ is obtained from \eqref{eq:2.7} with $\bs$
	replaced by $\bs(\cdotarg,\tau)$, where $\mu=\mu(x,k,\tau)$ solves
	\begin{equation}
		\label{eq:2.10}
		\dbar_k\mu(x,k,\tau)=e_{-x}(k)\,\bs(k,\tau)\,\overline{\mu(x,k,\tau)},
		\qquad
		\mu(x,\cdotarg,\tau)-1\in L^{\tilde r}(\C).
	\end{equation}
	We write $T_{x,\tau}$ for the corresponding operator in \eqref{eq:2.8}. The spatial and temporal factors combine to give
	\begin{equation}
		\label{eq:2.11}
		e_{-x}(k)\,\mathrm{e}^{\mathrm{i}\tau(k^3+\bar k^3)}
		=\mathrm{e}^{\mathrm{i}\Phi_{x,\tau}(k)},\qquad \tau\in\R,
	\end{equation}
	with $\Phi_{x,\tau}$ as in \eqref{eq:1.3}.
	For $\tau\ne0$, $\Phi_{x,\tau}$ is $\tau$ times the phase used in \cite{MP2018}.
	
	\begin{remark}
		\label{rem:2.2}
		For fixed $k\ne0$ and real $g\in C_0^\infty(\R^2)$, write $S_k(g)f=g_k*(gf)$, where
		$g_k$ is the Faddeev Green's function in \eqref{eq:B.4}. For $h\in\R$ small, the
		Neumann series for $I-hS_k(g)$ gives $\mu=1+O_{k,g}(\abs{h})$ in $L^\infty$ by
		Lemma~\ref{lem:A.3}(i). Hence
		\begin{equation}
			\label{eq:2.12}
			\Tmap(hg)(k)=h\pi\,\Fmap g(k)+O_{k,g}(h^2).
		\end{equation}
		This expansion is not uniform near zero. For $h>0$ and nonzero $g\ge0$,
		$\lim\limits_{k\to0}\Tmap(hg)(k)=0$ by Corollary~\ref{cor:2.6}(ii) and
		Theorem~\ref{thm:2.4}(ii), whereas $h\pi\,\Fmap g(0)=h\int g\dm$.
		Setting $\mu=1$ in \eqref{eq:2.7} gives $\pi^{-1}\Fmap^{-1}\bt$, hence
		$q_{\mathrm{lin}}$ for the evolved data \eqref{eq:2.9}.
	\end{remark}

	\subsection{Spectral classification and scattering data near $k=0$}
	\label{subsec:2.2}
	
	For a real-valued potential $q\in L^p_{\mathrm{loc}}(\R^2)$, $p>1$, we say
	that the operator $L_q=-\dbar_x\partial_x+q$ is nonnegative if
	\begin{equation}
		\label{eq:2.13}
		\int_{\R^2}\left(\abs{\partial_x\varphi}^2+q\abs{\varphi}^2\right)\dm\ \ge\ 0
		\qquad\text{for all }\varphi\in C_0^\infty(\R^2).
	\end{equation}
	
	\begin{definition}[{Murata \cite{Murata1986}, cf.\ \cite[Definition~1.1]{MP2018}}]
		\label{def:2.3}
		Let $q\in L^p_{\mathrm{loc}}(\R^2)$ be real-valued, with $p>1$.
		We call $q$ \emph{subcritical} if $L_q$ has a positive Green's function,
		\emph{critical} if $L_q\ge0$ and no such function exists, and
		\emph{supercritical} if $L_q\not\ge0$.
	\end{definition}
	
	For part (i) of the next theorem see Murata \cite[Theorem~5.6]{Murata1986} and Lemma~\ref{lem:2.5}.
	For (ii) we use \cite[Lemma~2.6]{MP2018}, based on Nachman
	\cite{Nachman1996} in the critical case and on Music \cite[Theorems~1.3 and~1.4, Lemma~5.2]{Music2014} in the subcritical case.
	Under \Hyp{} we have $\rho>2/p>1$.
	
	\begin{theorem}
		\label{thm:2.4}
		Let $q$ satisfy \Hyp.
		\begin{enumerate}[label=(\roman*),leftmargin=2em]
			\item There is a positive continuous solution $\psi_0$ of $L_q\psi_0=0$,
			unique up to a positive constant multiple, and a number $a\ge0$ such
			that
			\begin{equation}
				\label{eq:2.14}
				\psi_0(x)=a\log\abs{x}+O(1),\qquad \abs{x}\to\infty .
			\end{equation}
			Moreover, $a=0$ if and only if $q$ is critical. In either case
			Lemma~\ref{lem:2.5} establishes the existence of the limit
			\begin{equation}
				\label{eq:2.15}
				c_\infty=\lim_{R\to\infty}\frac{1}{\pi R^2}\int_{\abs{x}<R}
				\left(\psi_0(x)-a\log\abs{x}\right)\dm(x).
			\end{equation}
			If $q$ is critical, then $4q$ is of conductivity type in the
			normalization $-\Delta+4q$ \cite[Theorem~5.6]{Murata1986}.
			Thus $L_q u=0$ has a positive solution bounded above and bounded away from zero.
			By uniqueness, $\psi_0$ has the same property. In particular $c_\infty>0$,
			and we normalize $\psi_0$ so that $c_\infty=1$ in the critical case.
			\item The potential $q$ has no exceptional points, $\bt=\Tmap q$ is
			continuous on $\C\setminus\{0\}$, and there is $\varepsilon>0$ such that
			\begin{equation}
				\label{eq:2.16}
				\bt(k)=\frac12\,\frac{\pi a}{c_\infty-a(\log\abs{k}+\gamma)}+O(\abs{k}^\varepsilon),
				\qquad k\to0,
			\end{equation}
			where $\gamma$ is Euler's constant.
		\end{enumerate}
	\end{theorem}
	
	The right-hand side of \eqref{eq:2.16} does not depend on the
	normalization of $\psi_0$, since $a$ and $c_\infty$ scale in the same
	way. In the critical case \eqref{eq:2.16} reduces to
	$\bt(k)=O(\abs{k}^\varepsilon)$. In the subcritical case $a>0$ and we set
	\begin{equation}
		\label{eq:2.17}
		\lambda=\frac{c_\infty}{a}-\gamma ,
	\end{equation}
	the constant in \eqref{eq:1.5} for the potential $q$. Dividing
	\eqref{eq:2.16} by $\pi\bar k$ gives
	\begin{equation}
		\label{eq:2.18}
		\bs(k)=\frac{1}{2\bar k}\,\frac{1}{\log(1/\abs{k})+\lambda}
		+O(\abs{k}^{\varepsilon-1}),
	\end{equation}
	in agreement with \cite{MP2018}. Thus $\bt$ extends continuously to the origin
	with $\bt(0)=0$, and its rate of vanishing is logarithmic. The $\dbar$-scattering datum $\bs$ belongs to
	$L^2(B_1)$ and fails to belong to $L^r(B_1)$ for every $r>2$.
	
	The coefficient $a$ in \eqref{eq:2.14} is determined by an integral of
	the potential.
	
	\begin{lemma}
		\label{lem:2.5}
		Let $q$ satisfy \Hyp{} and let $\psi_0$ and $a$ be as in
		\eqref{eq:2.14}, without imposing a normalization. Then the limit
		$c_\infty$ in \eqref{eq:2.15} exists, $q\psi_0\in L^1(\R^2)$,
		\begin{equation}
			\label{eq:2.19}
			a=\frac{2}{\pi}\int_{\R^2}q\,\psi_0\dm ,
		\end{equation}
		and
		\begin{equation}
			\label{eq:2.20}
			\psi_0(x)=a\log\abs{x}+c_\infty+o(1),\qquad\abs{x}\to\infty .
		\end{equation}
	\end{lemma}
	
	\begin{proof}
		Continuity and \eqref{eq:2.14} give $\psi_0(x)\lesssim\log(2+\abs{x})$.
		As $\rho p'>2$, the weight $\jap{x}^{-\rho}\log^2(2+\abs{x})$ lies in $L^{p'}$.
		H\"older's inequality therefore gives a finite logarithmic moment for $f=4q\psi_0$.
		Also $\jap{x}^{-\rho}\psi_0\in L^\infty$, so
		\begin{equation}
			\label{eq:2.21}
			\int_{\R^2}\abs{f}\log(2+\abs{y})\dm(y)<\infty,
			\qquad
			f\in L^p(\R^2),
		\end{equation}
		so $q\psi_0\in L^1$ and $\Delta\psi_0=f$ by \eqref{eq:1.16}.
		The potential $W=(2\pi)^{-1}\log\abs{\cdotarg}*f$ is continuous by local
		$L^{p'}$ translation continuity of the cut-off logarithm and dominated convergence
		on the tail. It satisfies $\Delta W=f$ in distributions. We claim that
		\begin{equation}
			\label{eq:2.22}
			W(x)-\frac{\log\abs{x}}{2\pi}\int_{\R^2} f\dm
			=\frac1{2\pi}\int_{\R^2}\log\frac{\abs{x-y}}{\abs{x}}\,f(y)\dm(y)
		\to 0,\qquad\abs{x}\to\infty .
		\end{equation}
		Write $R=\abs{x}\ge2$. On $\abs{x-y}\ge1$ the absolute logarithm in
		\eqref{eq:2.22} is bounded by $\log(1+\abs{y})$ and tends to zero pointwise.
		On $\abs{x-y}<1$ the integral is bounded in modulus by
		\[
		C\left(\norm{f}_{L^p(\abs{y}>R-1)}
		+\int_{\abs{y}>R-1}\log(2+\abs{y})\abs{f(y)}\dm(y)\right)=o(1)
		\]
		by H\"older's inequality and \eqref{eq:2.21}. This proves \eqref{eq:2.22}.
		The harmonic function $\psi_0-W$ has at most logarithmic growth, hence is
		constant by the interior gradient estimate. Comparison with \eqref{eq:2.14}
		gives \eqref{eq:2.19}, and averaging as in \eqref{eq:2.15} identifies
		the constant as $c_\infty$, proving \eqref{eq:2.20}.
	\end{proof}
	In the normalization $-\Delta+Q$ with $Q=4q$, \eqref{eq:2.19} reads
	$a=\frac{1}{2\pi}\int_{\R^2}Q\psi_0\dm$.
	
	\begin{corollary}
		\label{cor:2.6}
		\begin{enumerate}[label=(\roman*),leftmargin=2em]
			\item Let $q$ satisfy \Hyp{} and let $\psi_0$ be as in
			Theorem~\ref{thm:2.4}. Then $\int q\psi_0\dm\ge0$, with equality if
			and only if $q$ is critical.
			\item Let $q\in L^p_\rho(\R^2)$ be real-valued, with $p\in(1,2)$ and
			$\rho>2/p$. If $q\ge0$ almost everywhere and $q\neq0$, then $q$
			satisfies \Hyp{} and is subcritical.
			\item Let $q$ satisfy \Hyp. If $q$ is critical and $q\neq0$, then
			both sets $\{q>0\}$ and $\{q<0\}$ have positive measure.
		\end{enumerate}
	\end{corollary}
	
\begin{proof}
	By \eqref{eq:2.19} and Theorem~\ref{thm:2.4}(i),
	\[
	\int q\psi_0\,\dm=\frac{\pi a}{2}\ge0,
	\]
	with equality precisely in the critical case.
	Parts \textup{(ii)} and \textup{(iii)} follow from
	\textup{(i)}, the positivity of $\psi_0$, and the fact
	that $q\ge0$ implies $L_q\ge0$.
\end{proof}
	
	\begin{example}
		\label{ex:2.7}
		\begin{enumerate}[label=(\alph*),leftmargin=2em]
			\item  For
			$\varphi\in C_0^\infty(\R^2;\R)$ let
			\begin{equation}
				\label{eq:2.23}
				q_\varphi=\mathrm{e}^{-\varphi}\,\dbar\partial\,\mathrm{e}^{\varphi}
				=\dbar\partial\varphi+\abs{\dbar\varphi}^2 ,
			\end{equation}
			so $q_\varphi$ is critical with $\psi_0=\mathrm{e}^{\varphi}$
			(Lemma~\ref{lem:2.10}). The corresponding conductivity
			$\mathrm{e}^{2\varphi}$ equals one outside a compact set
			\cite{Nachman1996,LMSS2012}. In particular,
			$\int q_\varphi\dm=\int\abs{\dbar\varphi}^2\dm$ and
			$\int q_\varphi\psi_0\dm=0$.
			\item Let $a>0$ and choose
			a smooth nondecreasing $\vartheta:[0,\infty)\to[0,1]$ with $\vartheta=0$ on $[0,1]$ and $\vartheta=1$ on $[2,\infty)$.
			For $r=\abs{x}>0$, put
			\[
			\psi_0(r)=1+a\left(\log2+\int_2^r\frac{\vartheta(s)}{s}\,\rd s\right).
			\]
			Extend $\psi_0$ by its constant value near zero. Since $\int_1^2\vartheta(s)\,\rd s/s\le\log2$,
			we have $\psi_0\ge1$, and $\Delta\psi_0=a\vartheta'(r)/r$. Hence
			\begin{equation}
				\label{eq:2.24}
				q=\frac{\dbar\partial\psi_0}{\psi_0}
				=\frac{a\vartheta'(r)}{4r\psi_0(r)}\quad(r>0),\qquad q(0)=0 .
			\end{equation}
			This nonzero nonnegative smooth potential is supported in $1\le r\le2$
			and is subcritical by Corollary~\ref{cor:2.6}(ii). Since
			$\psi_0(r)=1+a\log r$ for $r\ge2$, we have $c_\infty=1$ and
			$\lambda=1/a-\gamma$.
		\end{enumerate}
	\end{example}
	
	\begin{lemma}[{Music--Perry \cite[Lemma~5.1]{MP2018}}]
		\label{lem:2.8}
		Let $q$ satisfy \Hyp. Then
		\begin{equation}
			\label{eq:2.25}
			\bt(k)=\overline{\bt(-k)},\qquad k\in\C\setminus\{0\},
		\end{equation}
		or, equivalently,
		\begin{equation}
			\label{eq:2.26}
			\bar k\,\bs(k)=-k\,\overline{\bs(-k)},\qquad k\in\C\setminus\{0\}.
		\end{equation}
		The symmetry is preserved by the evolution \eqref{eq:2.9}.
	\end{lemma}
	
	\begin{proof}
		Theorem~\ref{thm:2.4}(ii) excludes exceptional points at $\pm k$,
		so \cite[Lemma~5.1]{MP2018} gives \eqref{eq:2.25}. Use \eqref{eq:2.5}
		for \eqref{eq:2.26} and $\overline{m_\tau(-k)}=m_\tau(k)$ for preservation,
		where $m_\tau(k)=\exp(\mathrm{i}\tau(k^3+\bar k^3))$.
	\end{proof}
	
	We now describe the scattering data of the critical potentials
	\eqref{eq:2.23}. We use Perry's normalization of the scattering map
	for the defocusing DS~II hierarchy \cite{Perry2014,Perry2016}.
	For $u\in\Sch(\C)$ and $k\in\C$, let $(\mu_1,\mu_2)$ be the solution of
	\begin{equation}
		\label{eq:2.27}
		\dbar_z\mu_1=\tfrac12E_k\,u\,\overline{\mu_2},\qquad
		\dbar_z\mu_2=\tfrac12E_k\,u\,\overline{\mu_1},\qquad
		\lim_{\abs{z}\to\infty}(\mu_1,\mu_2)=(1,0),
	\end{equation}
	where $E_k(z)=\mathrm{e}^{\bar k\bar z-kz}$, and define the DS~II scattering transform $\mathbf{r}=\Rmap u$ by
	\begin{equation}
		\label{eq:2.28}
		(\Rmap u)(k)=\frac1\pi\int_{\C}E_k(z)\,u(z)\,\overline{\mu_1(z,k)}\dm(z).
	\end{equation}
	Here $E_{\mathrm{i}k}=e_{-k}$, which accounts for the rotation in \eqref{eq:2.29}.
	
	\begin{definition}
		\label{def:2.9}
		We denote by $\Kcl$ the class of potentials $q_\varphi$ given by
		\eqref{eq:2.23} with $\varphi\in C_0^\infty(\R^2;\R)$.
	\end{definition}
	
	\Needspace{7\baselineskip}
	\begin{lemma}
		\label{lem:2.10}
		Let $\varphi\in C_0^\infty(\R^2;\R)$, let $q=q_\varphi$,
		$\bt=\Tmap q$, $\bs=\bt/(\pi\bar k)$, and let
		\[
		u=2\dbar\varphi\in C_0^\infty(\R^2),\qquad \mathbf{r}=\Rmap u .
		\]
		\begin{enumerate}[label=(\roman*),leftmargin=2em]
			\item $q$ satisfies $\Hyp_n$ for every $n\in\N_0$, $p\in(1,2)$, and $\rho>2/p$. It is critical with
			$\psi_0=\mathrm{e}^{\varphi}$, $c_\infty=1$.
			\item $\mathbf{r}\in\Sch(\C)$ and $\mathbf{r}(0)=0$.
			\item For every $k\in\C\setminus\{0\}$,
			\begin{equation}
				\label{eq:2.29}
				\bs(k)=-\frac{\mathrm{i}}{2}\,\overline{\mathbf{r}(\mathrm{i}k)} .
			\end{equation}
			Consequently $\bs$ extends to a function in $\Sch(\C)$ with $\bs(0)=0$.
			\item $\partial_k\bs(0)$ is real, $\dbar_k\bs(0)=0$, and
			\begin{equation}
				\label{eq:2.30}
				\bt(k)=2\pi b\,\abs{k}^2+O(\abs{k}^3),\qquad k\to0,
			\end{equation}
			where $b=\tfrac12\,\partial_k\bs(0)=\tfrac14\,\dbar_k\mathbf{r}(0)\in\R$.
			In particular $\partial_k\mathbf{r}(0)=0$ and $\dbar_k\mathbf{r}(0)\in\R$.
		\end{enumerate}
	\end{lemma}
	
	\begin{proof}
		(i) By \eqref{eq:2.23}, $q\in C_0^\infty(\R^2)$ and $L_q\mathrm{e}^{\varphi}=0$.
		For any smooth positive solution $\psi_0$ of $L_q\psi_0=0$ and
		$\chi\in C_0^\infty(\R^2)$, testing $\Delta\psi_0=4q\psi_0$ against
		$\abs{\chi}^2/\psi_0$ and integrating by parts gives
		\[
		\int\left(\abs{\partial\chi}^2+q\abs{\chi}^2\right)\dm
		=\frac14\int\psi_0^2\abs{\nabla(\chi/\psi_0)}^2\dm\ge0 .
		\]
		For complex-valued $\chi$, the equality
		$\int\abs{\partial\chi}^2\dm=\tfrac14\int\abs{\nabla\chi}^2\dm$
		follows from \eqref{eq:1.16} by integration by parts.
		Taking $\psi_0=\mathrm{e}^{\varphi}$ gives $L_q\ge0$. Since $\psi_0=1$
		outside a compact set, $a=0$ and $c_\infty=1$. Thus $q$ is critical
		by Theorem~\ref{thm:2.4}(i).
		
		(ii) The Schwartz mapping property follows from
		\cite{BC1985,Sung1994,Perry2016}. At $k=0$ the pair
		$(\cosh\varphi,\sinh\varphi)$ solves \eqref{eq:2.27} with the prescribed
		normalization and is unique by \cite[Lemma~3.4]{Perry2016}. Thus
		\[
		\mathbf{r}(0)=\frac1\pi\int_{\C}2\,\dbar\varphi\,\cosh\varphi\dm
		=\frac2\pi\int_{\C}\dbar\left(\sinh\varphi\right)\dm=0 .
		\]
		
		(iii) The function $u$ belongs to $C_0^\infty(\R^2)$, satisfies
		$\partial u=\frac12\Delta\varphi=\overline{\partial u}$ and
		$\int u\dm=2\int\dbar\varphi\dm=0$. Moreover
		$2\partial u+\abs{u}^2=\Delta\varphi+\abs{\nabla\varphi}^2=4q$.
		Let $\Tmap_{\mathrm P}$ denote Perry's direct NV scattering map
		for $-\Delta+Q$. With $\Rmap$ normalized as in \eqref{eq:2.28},
		\cite[Lemma~7.2]{Perry2014} gives
		$(\Tmap_{\mathrm P}(4q))(k)=-2\pi\mathrm{i}\,\bar k\,\overline{\mathbf{r}(\mathrm{i}k)}$.
		Since $-\Delta+4q=4L_q$, the CGO solutions agree, whence
		$\Tmap_{\mathrm P}(4q)=4\,\Tmap q$ by \eqref{eq:2.4}.
		Dividing by $4\pi\bar k$ gives \eqref{eq:2.29}. The extension follows from (ii).
		
		(iv) Taylor expand $\bs$ at zero in $k$ and $\bar k$.
		In $\bar k\bs(k)=-k\overline{\bs(-k)}$, comparison of the coefficients of
		$\bar k^2$ and $\abs{k}^2$ gives $\dbar_k\bs(0)=0$ and $\partial_k\bs(0)\in\R$.
		Thus $\bt(k)=\pi\,\partial_k\bs(0)\abs{k}^2+O(\abs{k}^3)$, which is
		\eqref{eq:2.30} with $b=\tfrac12\partial_k\bs(0)$. The chain rule in \eqref{eq:2.29} gives
		$\partial_k\bs(0)=\frac12\overline{\dbar_k\mathbf{r}(0)}$ and
		$\dbar_k\bs(0)=-\frac12\overline{\partial_k\mathbf{r}(0)}$, which yields the
		remaining assertions.
	\end{proof}
	
	\begin{remark}
		\label{rem:2.11}
		The argument for Lemma~\ref{lem:2.10}(iv) requires only \eqref{eq:2.26}
		and $\bs\in C^2$ near zero with $\bs(0)=0$.
		For critical data under \Hyp{} alone, Theorem~\ref{thm:2.4}(ii) gives
		$\bt(k)=O(\abs{k}^\varepsilon)$ for some $\varepsilon>0$.
		Proposition~\ref{prop:B.11} identifies the first two orders under
		stronger decay assumptions.
	\end{remark}
	 
	\subsection{Translations, dilations and reflections}
	\label{subsec:2.3}
	
	\begin{lemma}
		\label{lem:2.12}
		Let $q$ satisfy \Hyp, let $\bt=\Tmap q$, and let $h\in\C$ and $r>0$.
		Define
		\[
		q_h(x)=q(x+h),\qquad q^{r}(x)=r^2q(r x),\qquad q^-(x)=q(-x).
		\]
		Then $q_h$, $q^{r}$ and $q^-$ satisfy \Hyp{} (with the same $p$ and
		$\rho$), each of them is critical if and only if $q$ is, and
		\begin{enumerate}[label=(\roman*),leftmargin=2em]
			\item $\Tmap(q_h)(k)=e_{-h}(k)\,\bt(k)$, with normalized CGO solutions
			$\mu_h(x,k)=\mu(x+h,k)$.
			\item $\Tmap(q^{r})(k)=\bt(k/r)$, with normalized CGO solutions
			$\mu^{r}(x,k)=\mu(r x,k/r)$.
			\item $\Tmap(q^-)(k)=\bt(-k)=\overline{\bt(k)}$, with normalized CGO
			solutions $\mu^-(x,k)=\mu(-x,-k)$.
		\end{enumerate}
		Choose the corresponding positive solutions as
		$\psi_0(\cdotarg+h)$, $\psi_0(r\,\cdotarg)$ and $\psi_0(-\cdotarg)$.
		All three transformations preserve $a$. Translation and reflection
		preserve $c_\infty$, while dilation gives
		\begin{equation}
			\label{eq:2.31}
			c_\infty(q^{r})=c_\infty(q)+a\log r,
			\qquad
			\lambda(q^{r})=\lambda(q)+\log r\quad\text{(subcritical case).}
		\end{equation}
	\end{lemma}
	
	\begin{proof}
		The changes of variables preserve the weighted space, nonnegativity
		of the form \eqref{eq:2.13} and existence of a positive Green's function.
		Equations \eqref{eq:2.20} and \eqref{eq:2.17} give \eqref{eq:2.31}.
		The three normalized CGO solutions solve \eqref{eq:2.3} by substitution
		and are unique by Theorem~\ref{thm:2.4}(ii). The scattering identities
		follow by changing variables in \eqref{eq:2.4} and using Lemma~\ref{lem:2.8}.
	\end{proof}
	
	\begin{lemma}
		\label{lem:2.13}
		Let $q_0$ satisfy $\Hyp_5$ and let $q$ be the solution \eqref{eq:1.2} with
		initial data $q_0$ (see Proposition~\ref{prop:2.15}). Let $h\in\C$ and
		$r>0$. Then the solutions \eqref{eq:1.2} with initial data
		$q_0(\cdotarg+h)$, $r^2q_0(r\,\cdotarg)$ and $q_0(-\cdotarg)$ are
		\[
		q(x+h,\tau),\qquad r^2q(r x,r^3\tau),\qquad q(-x,-\tau),
		\]
		respectively.
	\end{lemma}
	
	\begin{proof}
		Fix $\tau$, put $g=\bt(\cdotarg,\tau)$ and suppress $\tau$ in $\bs$ and $\mu$.
		By \eqref{eq:2.5}, the data $e_{-h}g$, $g(\cdotarg/r)$ and $g(-\cdotarg)$
		correspond to $e_{-h}\bs$, $r^{-1}\bs(\cdotarg/r)$ and $-\bs(-\cdotarg)$.
		The normalized solutions of \eqref{eq:2.6} are therefore
		$\mu(x+h,k)$, $\mu(rx,k/r)$ and $\mu(-x,-k)$, respectively, by substitution
		and uniqueness in Proposition~\ref{prop:2.15}(i).
		Changing variables in \eqref{eq:2.7} gives
		\begin{equation}
			\label{eq:2.32}
			\Qmap[e_{-h}g]=\Qmap[g](\cdotarg+h),\qquad
			\Qmap[g(\cdotarg/r)]=r^2\,\Qmap[g](r\,\cdotarg),\qquad
			\Qmap[g(-\cdotarg)]=\Qmap[g](-\cdotarg).
		\end{equation}
		The claim follows from Lemma~\ref{lem:2.12} since
		$m_\tau(k)=\exp(\mathrm{i}\tau(k^3+\bar k^3))$ satisfies
		$m_\tau(k)=m_{r^3\tau}(k/r)=m_{-\tau}(-k)$.
	\end{proof}
	
	\begin{remark}
		\label{rem:2.14}
		Taking $r=\tau^{1/3}$ in Lemma~\ref{lem:2.13} gives, for
		$\tau>0$,
		\begin{equation}
			\label{eq:2.33}
			q(x,\tau)=\tau^{-2/3}\,q^{[\tau]}\left(\tau^{-1/3}x,1\right),
		\end{equation}
		where $q^{[\tau]}$ is the solution \eqref{eq:1.2} with initial data
		$\tau^{2/3}q_0(\tau^{1/3}\cdotarg)$, whose scattering transform is
		$\bt_0(\tau^{-1/3}k)$ by Lemma~\ref{lem:2.12}(ii).
		Locally uniformly for $k\ne0$, \eqref{eq:2.30} gives
		$\bt_0(\tau^{-1/3}k)=2\pi b\,\tau^{-2/3}\abs{k}^2+O(\tau^{-1}\abs{k}^3)$
		for $q_0\in\Kcl$. For subcritical $q_0$, \eqref{eq:1.5} gives, again
		locally uniformly for $k\ne0$,
		\[
		\bt_0(\tau^{-1/3}k)
		=\frac{\pi/2}{\log(1/\abs{k})+\lambda+\tfrac13\log\tau}
		+O\!\left(\tau^{-\varepsilon/3}\abs{k}^{\varepsilon}\right),
		\]
		in agreement with \eqref{eq:2.31}.
	\end{remark}

	\subsection{IST solutions and the Miura map}
	\label{subsec:2.4}
	
	\begin{proposition}[Music--Perry \cite{MP2018}]
		\label{prop:2.15}
		Let $q_0$ satisfy $\Hyp_5$ and let $\bs(\cdotarg,\tau)$ be the evolved datum
		in \eqref{eq:2.9} for $\bt_0=\Tmap q_0$.
		\begin{enumerate}[label=(\roman*),leftmargin=2em]
			\item For every $2<\tilde r<\infty$, the operator $I-T_{x,\tau}$ has a bounded inverse on
			$L^{\tilde r}(\C)$ as a real Banach space for every $(x,\tau)\in\R^2\times\R$, the uniform bound
			\begin{equation}
				\label{eq:2.34}
				\sup_{(x,\tau)\in\R^2\times\R}\norm{(I-T_{x,\tau})^{-1}}_{\mathcal B(L^{\tilde r})}<\infty
			\end{equation}
			holds, and for each $(x,\tau)\in\R^2\times\R$ problem \eqref{eq:2.10} has a unique
			solution $\mu(x,\cdotarg,\tau)$ with $\mu(x,\cdotarg,\tau)-1\in L^{\tilde r}(\C)$.
			\item The solution admits the expansion
			$\mu(x,k,\tau)=1+a_1(x,\tau)k^{-1}+o(\abs{k}^{-1})$ as $\abs{k}\to\infty$,
			and the function
			\begin{equation}
				\label{eq:2.35}
				q(x,\tau)=\frac{\mathrm{i}}{\pi}\,\dbar_x\left(\int_{\C}e_{-x}(k)\,\bs(k,\tau)\,
				\overline{\mu(x,k,\tau)}\dm(k)\right)=\mathrm{i}\,\dbar_xa_1(x,\tau)
			\end{equation}
			is real-valued, belongs to $C(\R^2\times\R)$, and satisfies
			$q(\cdotarg,0)=q_0$.
			\item $q$ is a classical solution of \eqref{eq:1.1} on $\R^2\times\R$, with
			$v=\mathrm{i}\,\partial_xa_1$.
		\end{enumerate}
	\end{proposition}
	
	\begin{proof}
	(i)	Fix $2<\tilde r<\infty$ and let $1/d=1/2+1/\tilde r$. By \eqref{eq:2.16}, $\bs_0$ belongs locally to
		$L^2\cap L^d$, including at $k=0$.
		By \cite[Lemma~2.6]{MP2018}, $\abs{k}^5\bs_0\in L^r$
		for $(\tilde p)'<r<\infty$. Taking $r=2$ and applying H\"older's inequality
		gives the same integrability at infinity. The time multiplier has modulus one.
		The Cauchy transform maps $L^d$ into $L^{\tilde r}$, so $T_{x,\tau}1\in L^{\tilde r}$.
		The uniform inverse bound is \cite[Lemma~4.3]{MP2018}.
		Thus
		\[
		\mu-1=(I-T_{x,\tau})^{-1}T_{x,\tau}1\in L^{\tilde r},
		\]
		and the equivalence of \eqref{eq:2.6} and \eqref{eq:2.8}
		applied to the evolved datum gives existence and uniqueness in \eqref{eq:2.10}.
		
		(ii) For the large-$k$ expansion, choose $(\tilde p)'<r_*<2$ with
		$2r_*/(2-r_*)>\tilde r$. The weighted bounds on $\bs_0$ and
		the symmetry \eqref{eq:2.26} place $\bs_0$ in the space
		$\mathcal X^\varepsilon_{5,r_*}$ of \cite[Definition~2.7 and Remark~2.8]{MP2018}
		for small $\varepsilon>0$. The multiplier in \eqref{eq:2.9} preserves the defining
		norms and symmetry. Thus \cite[Lemma~2.10]{MP2018} gives the expansion
		and \eqref{eq:2.35} for the solution in (i) with
		$\mu-1\in L^{2r_*/(2-r_*)}$. In particular,
		$\mu-1=O(\abs{k}^{-1})$ at infinity. H\"older's inequality on compact sets and
		this decay put $\mu-1$ in $L^{\tilde r}$. For any two exponents
		we can choose the same $r_*$ sufficiently close to $2$, so uniqueness
		in (i) identifies the solutions.
		
		The continuity and reality of $q$ follow from \cite[Lemma~4.5 and Corollary~5.3]{MP2018}.
		In the normalization of \cite[(1.1)--(1.4)]{Music2014}, the potential $4q_0$
		has scattering transform $4\bt_0$, so the inverse coefficient is
		$4\bt_0/(4\pi\bar k)=\bs_0$. Applying \cite[Theorem~1.5]{Music2014}
		to $4q_0$ thus gives $\Qmap[\Tmap q_0]=q_0$ at $\tau=0$.
		
	(iii)	The evolution equation follows from \cite[Theorem~1.2 and Corollary~6.2]{MP2018}
		with the convention of Remark~\ref{rem:2.1}(a).
		The formulas for $q$ and $v$ imply $\dbar_xv=\partial_xq$.
		
		To check decay of $v$, fix $\tau$ and write $\bs=\bs(\cdotarg,\tau)$,
		$T=T_{x,\tau}$ and $h=\mu-1$. Since $\bs,\abs{k}^5\bs\in L^2$,
		both $\bs$ and $\abs{k}\bs$ belong to $L^1\cap L^{4/3}\cap L^2$.
		For $a\in C_0^\infty(\C)$ and $x\ne0$,
		\[
		-\mathrm{i}\bar x\,P_k(e_{-x}a)
		=e_{-x}a-P_k(e_{-x}\dbar_k a).
		\]
		Thus $\norm{P_k(e_{-x}a)}_4=o(1)$ as $\abs{x}\to\infty$, also for
		$a\in L^{4/3}$ by density and Hardy--Littlewood--Sobolev.
		Applying \eqref{eq:2.34} to $(I-T)h=T1$ with $a=\bs$ gives $\norm{h}_4=o(1)$.
		Differentiation of $e_{-x}\bs$ in $L^{4/3}$ and $L^2$ gives, for $j=1,2$,
		\[
		(I-T)\partial_{x_j}h=(\partial_{x_j}T)1+(\partial_{x_j}T)h,\qquad
		\norm{\partial_{x_j}T}_{\mathcal{B}(L^4)}\lesssim\norm{\abs{k}\bs}_2.
		\]
		The first term tends to zero in $L^4$ by the same argument, so
		$\norm{\nabla_xh}_4=o(1)$ by \eqref{eq:2.34}.
		In $v=\mathrm{i}\partial_xa_1$ the contribution from $\mu=1$ tends to
		zero by the Riemann--Lebesgue lemma. The rest is bounded by
		$C(\norm{\abs{k}\bs}_{4/3}\norm{h}_4+
		\norm{\bs}_{4/3}\norm{\nabla_x h}_4)=o(1)$.
	\end{proof}
	
	We use \eqref{eq:2.35} throughout. To compare it with the solution of
	Nachman, Perry and Tataru \cite{NPT2025}, recall that the Miura map
	\begin{equation}
		\label{eq:2.36}
		\Mmap(u)=2\partial u+\abs{u}^2
	\end{equation}
	takes constrained mNV solutions ($\partial u$ real) to solutions of
	\eqref{eq:2.1} \cite{Perry2014,NPT2025,Perry2025}.
	We first identify the solutions for data in $\Kcl$, then pass to general
	data by approximation. Both proofs are given in Appendix~\ref{app:C}.
	
	\begin{proposition}
		\label{prop:2.16}
		Let $\varphi_0\in C_0^\infty(\R^2;\R)$, let
		$q_0=q_{\varphi_0}\in\Kcl$, and let $q$ be the solution \eqref{eq:2.35}
		with data $q_0$. Let $u_0=2\dbar\varphi_0$ and let $u$ be the solution of
		mNV given by Theorem~1.4 of Nachman, Perry and Tataru \cite{NPT2025} with initial data $u_0$. Then, for every
		$t\in\R$, $u(t)\in\Sch(\C)$, $\partial u(t)$ is real, $\int u(t)\dm=0$, and
		\begin{equation}
			\label{eq:2.37}
			q(x,\tau)=\tfrac14\,\Mmap\left(u(\cdotarg,-\tau)\right)(x)
			\qquad\text{for all }(x,\tau)\in\R^2\times\R .
		\end{equation}
		Thus $Q(x,t)=4q(x,-t)$ is the solution of \eqref{eq:2.1} constructed
		in \cite[Theorem~1.5]{NPT2025} with data $4q_0=\Mmap(u_0)$.
	\end{proposition}
	
	\begin{remark}
		\label{rem:2.17}
		For subcritical $q_0$ satisfying $\Hyp_5$, the conditions
		$4L_{q_0}\ge0$ and $q_0\in L^1$ give $4q_0\in\Mmap(L^2)$
		\cite[Theorem~6.3]{NPT2025}. The preimage $u_0=2\dbar\log\psi_0$
		has a nonintegrable tail. Indeed, writing $F=q_0\psi_0$ and $R=\abs{x}$,
		Lemma~\ref{lem:2.5} gives
		\[
		2\dbar\psi_0(x)=\frac{2}{\pi}\int_{\R^2}\frac{F(y)}{\bar x-\bar y}\dm(y).
		\]
		For $1<\rho'<\rho$, weighted Sobolev embedding for $q_0$ and $\psi_0=O(\log(2+R))$ give
		$\jap{y}^{\rho'}F\in L^p\cap L^\infty$. Splitting the integral at $\abs{y}=R/2$ (and separating
		$\abs{x-y}<1$ on the tail), dominated convergence on $\abs{y}\le R/2$ and the weighted
		$L^p\cap L^\infty$ bounds on $\abs{y}>R/2$ give
		$2\dbar\psi_0(x)=\frac{2}{\pi\bar x}\int_{\R^2}F\dm+o(R^{-1})=a/\bar x+o(R^{-1})$ by
		\eqref{eq:2.19}. Since $\psi_0(x)\sim a\log R$, we have $\abs{u_0(x)}\sim(R\log R)^{-1}$
		and $u_0\in L^2(\C)\setminus L^1(\C)$. This rules out a direct
		application of \cite[Lemmas~7.2 and~7.3]{Perry2014} and motivates
		the approximation in Corollary~\ref{cor:2.18}.
	\end{remark}
	
	\Needspace{8\baselineskip}
	\begin{corollary}
		\label{cor:2.18}
		Under the hypotheses of either Theorem~\ref{thm:1.1} or Theorem~\ref{thm:1.2}, let
		$u_0=2\dbar\log\psi_0$. Then $u_0\in H^2(\C)$, $\partial u_0$ is real and
		$\Mmap(u_0)=4q_0$. If $u$ is the mNV solution of \cite[Theorem~1.4]{NPT2025}
		with data $u_0$, then for each $t\in\R$,
		\[
		4q(\cdotarg,-t)=\Mmap(u(t))\quad\text{in }\mathcal D'(\R^2).
		\]
	\end{corollary}
	
	\section{Linear asymptotics for critical data}
	\label{sec:3}
	
	We first estimate the oscillatory integral in \eqref{eq:1.3} for symbol
	amplitudes. The estimates also apply to the logarithmic amplitudes of
	Section~\ref{sec:4}. For critical data the expansion of $\bt_0$ in
	Proposition~\ref{prop:B.11} reduces the leading profiles to derivatives
	of $\mathcal A$ (Fig.~\ref{fig:profiles}).
	
	We use the phase in \eqref{eq:1.3} and $w=\tau^{-1/3}x$ with $\tau>0$.
	For $x\ne0$ the stationary points solve $3\tau k^2=x$, giving
	\begin{equation}
		\label{eq:3.1}
		k_\pm=\pm\left(\frac{x}{3\tau}\right)^{1/2},
		\qquad
		r_+:=\abs{k_+}=\left(\frac{\abs{x}}{3\tau}\right)^{1/2},
		\qquad
		\Lambda:=\tau r_+^3=3^{-3/2}\abs{w}^{3/2},
	\end{equation}
	with the principal square root. At $x=0$ set $k_\pm=r_+=\Lambda=0$.
	For $x\ne0$, write $k_+=r_+\mathrm{e}^{\mathrm{i}\theta/2}$,
	$\theta=\arg x\in(-\pi,\pi]$, and $x^{3/2}=x\sqrt{x}$. Since
	$\tau k_\pm^3=k_\pm x/3$,
	\begin{equation}
		\label{eq:3.2}
		\Phi_{x,\tau}(k_\pm)=-\frac43\Rea(k_\pm x)
		=\mp\frac{4}{3\sqrt3}\,\tau^{-1/2}\Rea\left(x^{3/2}\right),
	\end{equation}
	and $\abs{\nabla\Phi_{x,\tau}(k)}=2\abs{3\tau k^2-x}$.
	The real Hessian has determinant $-144\tau^2\abs{k}^2$ and signature
	zero for $k\ne0$.

	\subsection{Oscillatory integrals with symbol amplitudes}
	\label{subsec:3.1}
	
	\begin{definition}
		\label{def:3.1}
		Let $a\in(-2,3]$. A radial function $\Omega\colon\C\setminus\{0\}\to(0,\infty)$
		is an \emph{admissible weight of order $a$} if there is $C_\Omega\ge1$ such that
		\begin{equation}
			\label{eq:3.3}
			\Omega(k)\le C_\Omega\abs{k}^a
			\qquad\text{and}\qquad
			\Omega(sk)\le C_\Omega\jap{s}^a\,\Omega(k)
			\quad\text{for all }k\neq0,\ s\ge\tfrac18 .
		\end{equation}
		For an integer $N\ge0$ we denote by $\Sigma_N(\Omega)$ the space of
		$G\in C^N(\C\setminus\{0\})$ with
		\[
		\norm{G}_{\Sigma_N(\Omega)}:=\max_{0\le j\le N}\ \sup_{k\neq0}\ \abs{k}^j\,\Omega(k)^{-1}\abs{\nabla^jG(k)}<\infty .
		\]
	\end{definition}
	The weights $\abs{k}^a$ are admissible of order $a$, uniformly for $a$ in compact
	subsets of $(-2,3]$. The weights
	\begin{equation}
		\label{eq:3.4}
		\omega_{m,\sigma}(k)=\abs{k}^m\jap{k}^{-m-\sigma},
		\qquad m\in(-2,3],\ \sigma\ge0,\ m+\sigma\ge0,
	\end{equation}
	are admissible of order $m$, with $C_\Omega$ depending only on $\abs{m}$ and $\sigma$.
	For $m=0,1,2,3$, homogeneous polynomials of degree $m$ belong to
	$\Sigma_N(\abs{k}^m)$ for all $N$.
	
	\begin{definition}
		\label{def:3.2}
		Let $Y$ be a Banach space, $\alpha\in\R$ and $N\ge0$ an integer. A function $f$
		belongs to $\mathcal S_N^\alpha(Y)$ if it is $C^N$ in the real variables $k_1,k_2$ on
		some punctured disc $0<\abs{k}<k_0\le1$ and
		\[
		\max_{0\le j\le N}\ \sup_{0<\abs{k}<k_0}
		\abs{k}^{j-\alpha}\norm{\nabla^j f(k)}_Y<\infty ,
		\]
		where $\norm{\nabla^j f(k)}_Y$ is the Euclidean norm of the list of $Y$-norms
		of the real partial derivatives of order $j$. Near zero we identify functions that agree on a smaller punctured disc.
		For scalar functions we write $\mathcal S_N^\alpha=\mathcal S_N^\alpha(\C)$.
	\end{definition}
	
	Fix $\chi\in C_0^\infty(\C)$ with $\chi=1$ near $0$. For $G\in\Sigma_N(\Omega)$,
	$x\in\C$ and $\tau>0$ we define
	\begin{equation}
		\label{eq:3.5}
		\mathcal L_\tau[G](x)=\frac1{\pi^2}\lim_{\eta\downarrow0}\int_{\C}
		\mathrm{e}^{\mathrm{i}\Phi_{x,\tau}(k)}\,G(k)\,\chi(\eta k)\dm(k).
	\end{equation}
	For $G\in L^1(\C)$ the limit agrees with the Lebesgue integral. We use
	$q_{\mathrm{lin}}=\mathcal L_\tau[\bt_0]$ and $U_1=\pi\mathcal L_\tau[\bs_0]$
	in \eqref{eq:1.3} whenever the corresponding cutoff-independent limits exist.
	
	\begin{lemma}
		\label{lem:3.3}
		Let $N\ge6$, let $\Omega$ be an admissible weight of order $a\in(-2,3]$, and let
		$G\in\Sigma_N(\Omega)$. The constants below depend only on $N$, $C_\Omega$,
		and a positive lower bound for $a+2$.
		\begin{enumerate}[label=(\roman*),leftmargin=2em]
			\item The limit \eqref{eq:3.5} exists locally uniformly in
			$(x,\tau)\in\C\times(0,\infty)$ and is independent of $\chi$.
			If $G(-k)=\overline{G(k)}$, then $\mathcal L_\tau[G]$ is real-valued.
			If $G(sk)=s^aG(k)$ for $s>0$, then
			\begin{equation}
				\label{eq:3.6}
				\mathcal L_\tau[G](x)=\tau^{-(2+a)/3}\,\mathcal L_1[G](\tau^{-1/3}x).
			\end{equation}
			If $a\le2$, then $\mathcal L_\tau[G]$ is continuously differentiable in $x$, and
			\begin{equation}
				\label{eq:3.7}
				\mathrm{i}\,\partial_x\mathcal L_\tau[G]=\mathcal L_\tau[kG],
				\qquad
				\mathrm{i}\,\dbar_x\mathcal L_\tau[G]=\mathcal L_\tau[\bar kG].
			\end{equation}
			\item If $\abs{x}\le3\tau^{1/3}$, then
			$\abs{\mathcal L_\tau[G](x)}\le C\norm{G}_{\Sigma_N(\Omega)}\,\tau^{-(2+a)/3}$.
			\item If $\abs{x}\ge3\tau^{1/3}$, then $\Lambda\ge1$ and
			\begin{equation}
				\label{eq:3.8}
				\mathcal L_\tau[G](x)=\frac{1}{6\pi\tau\abs{k_+}}\sum_\pm
				\mathrm{e}^{\mathrm{i}\Phi_{x,\tau}(k_\pm)}\,G(k_\pm)+E,
				\qquad
				\abs{E}\le C\norm{G}_{\Sigma_N(\Omega)}
				\left(\frac{\Omega(k_+)}{\tau\abs{k_+}\,\Lambda}+\abs{x}^{-2-a}\right).
			\end{equation}
		\end{enumerate}
	\end{lemma}
	
	\begin{proof}
		We write $\norm{G}=\norm{G}_{\Sigma_N(\Omega)}$. On sets where $\nabla\psi\neq0$ for a real
		phase $\psi$, we integrate by parts using
		$D_\psi=(\mathrm{i}\abs{\nabla\psi}^2)^{-1}\nabla\psi\cdot\nabla$, which satisfies
		$D_\psi\mathrm{e}^{\mathrm{i}\psi}=\mathrm{e}^{\mathrm{i}\psi}$.
		
		(i) Take $R=2(1+\abs{x}/\tau)^{1/2}$. Since $\abs{3\tau k^2-x}\ge2\tau\abs{k}^2$ on $\{\abs{k}\ge R\}$, we have
		\[
		\left|\nabla_k^l\left(\frac{\nabla_k\Phi_{x,\tau}}{\abs{\nabla_k\Phi_{x,\tau}}^2}\right)\right|
		\le C_l\tau^{-1}\abs{k}^{-2-l},\qquad l\ge0,\quad\abs{k}\ge R.
		\]
		Since cutoff derivatives of order $l$ are $O(\abs{k}^{-l})$
		uniformly in scale, two integrations by parts outside $R$ give the
		integrable majorant $C\norm{G}\tau^{-2}\abs{k}^{a-6}$. Near zero use
		$C\norm{G}\abs{k}^a$. For two cutoffs equal to one on $B_c$, the
		difference at scales $\eta,\eta'$ is supported on
		$\abs{k}\ge c/\max\{\eta,\eta'\}$. The exterior bound on this tail
		tends to zero locally uniformly in $(x,\tau)$, proving existence and
		cutoff independence.
		Reflection with a real even cutoff proves reality, and $k=\tau^{-1/3}\kappa$
		gives \eqref{eq:3.6}. Differentiation of the regularized integral gives
		\eqref{eq:3.7} in the limit, since $kG,\bar kG\in\Sigma_N(\abs{k}\Omega)$
		and the new weight is admissible of order $a+1\le3$ when $a\le2$.
		
		(ii) After $k=\tau^{-1/3}\kappa$, the phase is $\Phi_{w,1}$, the Jacobian is $\tau^{-2/3}$, and
		\eqref{eq:3.3} gives $\abs{\nabla_\kappa^j[G(\tau^{-1/3}\kappa)]}
		\lesssim\norm{G}\tau^{-a/3}\abs{\kappa}^{a-j}$.
		For $\abs{w}\le3$ and $\abs{\kappa}\ge2$, $\abs{3\kappa^2-w}\ge3\abs{\kappa}^2-3\gtrsim\abs{\kappa}^2$.
		Using a fixed cutoff, we integrate directly on $\abs{\kappa}\le4$ and
		integrate by parts twice with $D_{\Phi_{w,1}}$ on $\abs{\kappa}\ge2$.
		Including the Jacobian, this bounds $\abs{\mathcal L_\tau[G](x)}$ by
		$C\norm{G}\tau^{-(2+a)/3}$ times
		$\int_0^4 r^{a+1}\,\rd r+\int_2^\infty r^{a-5}\,\rd r$.
		These integrals are uniformly bounded for $a\le3$ with $a+2$ bounded away from zero.
		
		(iii) Write $x=\abs{x}\mathrm{e}^{\mathrm{i}\theta}$. By \eqref{eq:3.1},
		$\tau r_+^2=\abs{x}/3$ and $\Lambda=\tau r_+^3$. The substitution $k=r_+\kappa$
		gives
		\[
		\mathcal L_\tau[G](x)=\frac{r_+^2}{\pi^2}\lim_{\eta\downarrow0}\int_{\C}
		\mathrm{e}^{\mathrm{i}\Lambda\psi_\theta(\kappa)}\,g(\kappa)\,\chi(\eta r_+\kappa)\dm(\kappa),
		\qquad
		\psi_\theta(\kappa)=2\Rea\left(\kappa^3-3\mathrm{e}^{\mathrm{i}\theta}\kappa\right),
		\]
		where $g(\kappa)=G(r_+\kappa)$ satisfies
		$\abs{\nabla^jg(\kappa)}\le\norm{G}\abs{\kappa}^{-j}\Omega(r_+\kappa)$. The stationary
		points of $\psi_\theta$ are $\kappa_\pm=\pm\mathrm{e}^{\mathrm{i}\theta/2}$, with
		$r_+\kappa_\pm=k_\pm$, and $\abs{\nabla\psi_\theta(\kappa)}=6\abs{\kappa-\kappa_+}\abs{\kappa-\kappa_-}$.
		Choose $\chi_{\mathrm{in}}\in C_0^\infty(\C)$ equal to one on $\{\abs{\kappa}\le1/8\}$ and supported
		in $\{\abs{\kappa}\le1/4\}$. Let $\chi_\pm$ be translates to $\kappa_\pm$ of a fixed smooth radial cutoff equal
		to one near zero and supported in $\{\abs{\kappa}<1/4\}$. Set $\chi_\infty=1-\chi_{\mathrm{in}}-\chi_+-\chi_-$.
		
		\emph{The stationary points.} On $\supp\chi_\pm$, $\abs{\kappa}\asymp1$ and
		\eqref{eq:3.3} gives $\Omega(r_+\kappa)\lesssim\Omega(r_+)$. Hence
		$\norm{\nabla^j(g\chi_\pm)}_\infty\lesssim\norm{G}\,\Omega(r_+)$ for $j\le N$, uniformly in $\theta$. The
		phase $\psi_\theta$ has a single critical point in $\supp\chi_\pm$, which is
		nondegenerate, with Hessian determinant $-144$ and signature zero, and the
		family $\{\psi_\theta\}$ is compact in $C^\infty$. The stationary phase
		formula \cite[Theorem~7.7.5]{Hormander1990} gives
		\[
		\int_{\C}\mathrm{e}^{\mathrm{i}\Lambda\psi_\theta}\,g\chi_\pm\dm
		=\frac{\pi}{6\Lambda}\,\mathrm{e}^{\mathrm{i}\Lambda\psi_\theta(\kappa_\pm)}\,g(\kappa_\pm)
		+O\left(\norm{G}\,\Omega(r_+)\,\Lambda^{-2}\right),
		\]
		uniformly in $\theta$. Since $\Lambda\psi_\theta(\kappa_\pm)=\Phi_{x,\tau}(k_\pm)$,
		$g(\kappa_\pm)=G(k_\pm)$ and $r_+^2/(6\pi\Lambda)=1/(6\pi\tau r_+)$, these terms
		give the sum in \eqref{eq:3.8}, with an error bounded by
		$C\norm{G}r_+^2\Lambda^{-2}\Omega(r_+)=C\norm{G}\,\Omega(r_+)/(\tau r_+\Lambda)$.
		
		\emph{The non-stationary region.} On the support of $\chi_\infty$ we have
		$\abs{\kappa}\ge\frac18$ and $\abs{\nabla\psi_\theta(\kappa)}\ge c\jap{\kappa}^2$, and
		\eqref{eq:3.3} gives $\Omega(r_+\kappa)\le C_\Omega\jap{\kappa}^a\Omega(r_+)$. Two
		integrations by parts with $D_{\Lambda\psi_\theta}$ bound the contribution of
		$g\chi_\infty$ by
		$C\norm{G}\Lambda^{-2}\Omega(r_+)\int\jap{\kappa}^{a-6}\dm(\kappa)$. The cutoff
		$\chi(\eta r_+\kappa)$ is treated as in (i). After multiplication by
		$r_+^2/\pi^2$ this is again $O(\norm{G}\,\Omega(r_+)/(\tau r_+\Lambda))$.
		
		\emph{The neighbourhood of $k=0$.} On $\{\abs{\kappa}\le\frac14\}$ we have
		$\abs{\nabla\psi_\theta}\ge3$ and, by \eqref{eq:3.3},
		$\Omega(r_+\kappa)\le C_\Omega r_+^a\abs{\kappa}^a$. Let $1=\sum_{l\in\mathbb Z}\chi_{\mathrm{dyad}}(2^l\kappa)$
		be a dyadic partition of unity on $\C\setminus\{0\}$, with $\supp\chi_{\mathrm{dyad}}\subset\{\frac12\le\abs{\kappa}\le2\}$.
		The piece $g\chi_{\mathrm{in}}\chi_{\mathrm{dyad}}(2^l\cdotarg)$ ($l\ge2$) is supported in
		$\{2^{-1-l}\le\abs{\kappa}\le2^{1-l}\}$, with $j$-th derivatives bounded by
		$C\norm{G}r_+^a2^{-la}2^{lj}$. Six integrations by parts with $D_{\Lambda\psi_\theta}$ bound its
		contribution by $C\norm{G}r_+^a2^{-l(2+a)}\min\{1,(2^l/\Lambda)^6\}$. Since
		$0<2+a<6$ and $\Lambda\ge1$,
		\[
		\sum_{l\ge2}2^{-l(2+a)}\min\left\{1,\left(2^l/\Lambda\right)^6\right\}\le C\Lambda^{-2-a}.
		\]
		After multiplication by $r_+^2/\pi^2$, the contribution is $O(\norm{G}\,r_+^{2+a}\Lambda^{-2-a})
		=O(\norm{G}\,\abs{x}^{-2-a})$, since $\tau r_+^2=\abs{x}/3$. This proves \eqref{eq:3.8}.
	\end{proof}
	
	\begin{corollary}
		\label{cor:3.4}
		Let $N\ge6$, $a\in[0,3]$ and $G\in\Sigma_N(\abs{k}^a)$. Then, for all $x\in\C$
		and $\tau>0$,
		\[
		\abs{\mathcal L_\tau[G](x)}\le C\norm{G}_{\Sigma_N(\abs{k}^a)}\,
		\tau^{-(2+a)/3}\jap{\tau^{-1/3}x}^{(a-1)/2},
		\]
		where $C$ depends only on $N$.
	\end{corollary}
	
	\begin{proof}
		Use Lemma~\ref{lem:3.3}(ii) for $\abs{w}\le3$. For $\abs{w}\ge3$,
		\eqref{eq:3.8} with $\Lambda\ge1$ gives the required bound since
		\[
		\tau^{-1}r_+^{a-1}+\abs{x}^{-2-a}
		=\tau^{-(2+a)/3}\big((\abs{w}/3)^{(a-1)/2}+\abs{w}^{-2-a}\big).
		\]
	\end{proof}

	\subsection{Airy profiles}
	\label{subsec:3.2}
	
	The critical profiles are obtained from homogeneous polynomials of
	degrees one and two. We first set
	\begin{equation}
		\label{eq:3.9}
		\mathcal A(w)=\pi^2\,\mathcal L_1[1](w)
		=\lim_{\eta\downarrow0}\int_{\C}\mathrm{e}^{2\mathrm{i}\Rea(\kappa^3-\kappa w)}\,\chi(\eta\kappa)\dm(\kappa),
	\end{equation}
	and, for a homogeneous polynomial $p(k)=\sum_{\alpha+\beta=m}c_{\alpha\beta}k^\alpha\bar k^\beta$
	of degree $m\le2$,
	\begin{equation}
		\label{eq:3.10}
		\mathcal P_p(w)=\mathcal L_1[p](w)
		=\frac1{\pi^2}\sum_{\alpha+\beta=m}c_{\alpha\beta}
		\left(\mathrm{i}\partial_w\right)^\alpha\left(\mathrm{i}\dbar_w\right)^\beta\mathcal A(w),
	\end{equation}
	where the second identity follows from \eqref{eq:3.7}.
	
	\begin{lemma}
		\label{lem:3.5}
		The oscillatory integral \eqref{eq:3.9} has the Airy representation
		\eqref{eq:1.4} and is real-analytic on $\C$. It is real-valued,
		$\mathcal A(\bar w)=\mathcal A(\mathrm{e}^{2\pi\mathrm{i}/3}w)=\mathcal A(w)$,
		$\partial_w^2\mathcal A=-\frac w3\mathcal A$,
		$\mathcal A(0)=2\pi^2\,3^{-3/2}\,\Gamma(\frac23)^{-2}$, and
		\begin{equation}
			\label{eq:3.11}
			\mathcal A(w)=\frac{\pi}{\sqrt3}\,\abs{w}^{-1/2}\cos\left(4\Rea\!\left[\left(\frac w3\right)^{3/2}\right]\right)
			+O\left(\abs{w}^{-2}\right),
			\qquad\abs{w}\to\infty .
		\end{equation}
		Moreover, $\abs{\mathcal A(w)}<\mathcal A(0)$ for every $w\ne0$,
		and the real Hessian of $\mathcal A$ at zero is negative definite.
	\end{lemma}
	
	\begin{proof}
		In \eqref{eq:3.9} set $\xi_1+\mathrm{i}\xi_2=2^{1/3}\kappa$. Then
		\[
		2\Rea(\kappa^3-\kappa w)=\xi_1^3-3\xi_1\xi_2^2
		-2^{2/3}\xi_1\Rea w+2^{2/3}\xi_2\operatorname{Im}w .
		\]
		The Jacobian is $2^{-2/3}$. With the elliptic umbilic integral $\Psi^{(\mathrm E)}$
		defined in \cite[(36.2.2), (36.2.5)]{DLMF}, this gives
		\[
		\mathcal A(w)=2^{-2/3}\Psi^{(\mathrm E)}
		\bigl(-2^{2/3}\Rea w,\,2^{2/3}\operatorname{Im}w,\,0\bigr).
		\]
		The focal-plane formula \cite[Eq.~(3.4)]{BNW1979},
		\cite[(36.2.20)]{DLMF} gives \eqref{eq:1.4}, independently of the cutoff
		by Lemma~\ref{lem:3.3}(i). Conjugating and rotating $\kappa$ in
		\eqref{eq:3.9} gives the symmetries. Real analyticity, the differential
		equation and the value at zero follow from \eqref{eq:1.4} and the Airy
		data in \cite[\S9.2(ii)]{DLMF}. Taking $\tau=1$, $x=w$ and $G=1$ in
		\eqref{eq:3.8} gives \eqref{eq:3.11} with phases $-4\Rea(k_\pm^3)$.
		\par
		To locate the maximum, let $P,Q$ solve $y''=zy$ with initial data
		$(y(0),y'(0))=(1,0),(0,1)$, respectively. The Airy values at zero
		\cite[(9.2.3)--(9.2.6)]{DLMF} give
		\[
		F(z)=\frac{\Rea[\mathrm{Ai}(z)\mathrm{Bi}(\bar z)]}
		{\mathrm{Ai}(0)\mathrm{Bi}(0)}
		=\abs{P(z)}^2-d\abs{Q(z)}^2,\qquad
		d=3^{2/3}\frac{\Gamma(2/3)^2}{\Gamma(1/3)^2}.
		\]
		Here $0<d<1$ by log convexity of $\Gamma$, since
		$\Gamma(2/3)^2\le\Gamma(1/3)$ and
		$\Gamma(1/3)>\int_0^1(1-t)t^{-2/3}\rd t=9/4>3^{2/3}$.
		The differential equation and the Wronskian give
		\[
		F_{zz}=zF,\qquad FF_{z\bar z}-\abs{F_z}^2
		=-d\abs{PQ'-P'Q}^2=-d .
		\]
		By \eqref{eq:1.4} and \eqref{eq:3.11}, $F$ tends to zero at
		infinity. At any global maximum of $\abs{F}$ we have $\abs{F}\ge1$, $F_z=0$ and the real Hessian of $F$ is semidefinite. Its determinant
		$4(F_{z\bar z}^2-\abs{F_{zz}}^2)$ is nonnegative, whence
		$\abs{z}\abs{F}^2\le d$.
		
		It suffices to exclude $0<r=\abs{z}\le d$. In the power series of $P$ and
		$Q/z$ in $z^3$, the ratios of consecutive coefficients are
		$1/[(3j)(3j-1)]$ and $1/[(3j)(3j+1)]$, $j\ge1$. Consequently
		$\abs{P-1}\le\mathrm{e}^{r^3/6}-1$ and
		$\abs{Q/z-1}\le\mathrm{e}^{r^3/12}-1$.
		Using $r^3\le dr^2$ and convexity of the exponential on $[0,1/3]$, we find
		\begin{align*}
			F(z)&\le \mathrm{e}^{r^3/3}-dr^2(2-\mathrm{e}^{1/12})^2
			\le 1+dr^2\big[\mathrm{e}^{1/3}-1-(2-\mathrm{e}^{1/12})^2\big]<1,\\
			F(z)&\ge (2-\mathrm{e}^{1/6})^2-\mathrm{e}^{1/6}>-1 .
		\end{align*}
		Finally $F(z)=1-d\abs{z}^2+O(\abs{z}^3)$. Since
		$\mathcal A(w)=\mathcal A(0)F(-3^{-1/3}w)$, this also proves nondegeneracy.
	\end{proof}
	
	\begin{corollary}
		\label{cor:3.6}
		For $M\in\C$ and $\zeta=-3^{-1/3}w$,
		\begin{align}
			\mathcal P_{\abs{k}^2}(w)&=-2\cdot3^{-4/3}\,\Rea\left[\mathrm{Ai}'(\zeta)\,\mathrm{Bi}'(\bar\zeta)\right],
			\label{eq:3.12}\\
			\mathcal P_{-\Rea(Mk^2)}(w)&=-\frac{1}{3\pi^2}\Rea(Mw)\,\mathcal A(w)
			=-2\cdot3^{-5/3}\,\Rea(Mw)\,\Rea\left[\mathrm{Ai}(\zeta)\,\mathrm{Bi}(\bar\zeta)\right],
			\label{eq:3.13}\\
			\mathcal P_{2\mathrm{i}\Rea(Mk)}(w)&=\frac23\,\Rea\left(M\left[\mathrm{Ai}'(\zeta)\,\mathrm{Bi}(\bar\zeta)
			+\mathrm{Bi}'(\zeta)\,\mathrm{Ai}(\bar\zeta)\right]\right).
			\label{eq:3.14}
		\end{align}
		These functions are real-valued. Moreover
		$\mathcal P_{\abs{k}^2}(0)=2\cdot3^{-3/2}\,\Gamma(\frac13)^{-2}$ and
		\begin{equation}
			\label{eq:3.15}
			\mathcal P_{\abs{k}^2}(w)=\frac{1}{3\sqrt3\,\pi}\,\abs{w}^{1/2}\cos\left(4\Rea\!\left[\left(\frac w3\right)^{3/2}\right]\right)
			+O\left(\abs{w}^{-1}\right),
			\qquad\abs{w}\to\infty .
		\end{equation}
	\end{corollary}
	
	\begin{proof}
		Substitution of \eqref{eq:1.4} into \eqref{eq:3.10}, using
		$\partial_w\zeta=\dbar_w\bar\zeta=-3^{-1/3}$ and
		$\partial_w^2\mathcal A=-(w/3)\mathcal A$ from Lemma~\ref{lem:3.5},
		gives the real-valued profiles \eqref{eq:3.12}--\eqref{eq:3.14}. The value at $0$
		follows from $\mathrm{Ai}'(0)=-3^{-1/3}/\Gamma(\frac13)$ and
		$\mathrm{Bi}'(0)=3^{1/6}/\Gamma(\frac13)$. Finally, \eqref{eq:3.15} is
		Lemma~\ref{lem:3.3}(iii) with $G=\Omega=\abs{k}^2$, $\tau=1$ and $x=w$. The
		two stationary points contribute
		$\frac{\abs{k_+}}{3\pi}\cos\left(4\Rea(k_+^3)\right)$, and the error is
		$O(\abs{k_+}^{-2}+\abs{w}^{-4})$.
	\end{proof}
	
	\Needspace{5\baselineskip}
	\subsection{Amplitudes with polynomial expansions near
		\texorpdfstring{$k=0$}{k=0}}
	\label{subsec:3.3}
	
	\begin{definition}
		\label{def:3.7}
		Fix an integer $N\ge6$, $m\in\{1,2\}$, $\varepsilon\in(0,1]$ and $\sigma\ge0$.
		For an amplitude $f\in C^N(\C\setminus\{0\})$ and a polynomial $p$, consider the following conditions.
		\begin{enumerate}[label=(A\arabic*),leftmargin=2.6em]
			\item \label{A1}$f(-k)=\overline{f(k)}$ for $k\neq0$.
			\item  \label{A2} $p$ is a homogeneous polynomial of degree $m$ in $(k,\bar k)$, with $p=0$ allowed, and
			$f-p\in\mathcal S^{m+\varepsilon}_N$ in the sense of Definition~\ref{def:3.2}.
			\item \label{A3}$\abs{\nabla^jf(k)}\le C\abs{k}^{-j-\sigma}$ for $\abs{k}\ge1$ and
			$0\le j\le N$.
		\end{enumerate}
	\end{definition}
	
	By homogeneity, \ref{A1}--\ref{A2} imply $p(-k)=\overline{p(k)}$.
	
	\begin{theorem}
		\label{thm:3.8}
		Let $f$ satisfy \ref{A1}--\ref{A3} with parameters $m,\varepsilon,\sigma$ and polynomial $p$.
		Then
		$\mathcal L_\tau[f]$ is real-valued, and the following hold.
		\begin{enumerate}[label=(\roman*),leftmargin=2em]
			\item \emph{Uniform Airy expansion.} For all $x\in\C$ and $\tau>0$,
			\begin{equation}
				\label{eq:3.16}
				\mathcal L_\tau[f](x)=\tau^{-(2+m)/3}\,\mathcal P_p\left(\tau^{-1/3}x\right)
				+O\left(\tau^{-(2+m+\varepsilon)/3}\jap{\tau^{-1/3}x}^{(m+\varepsilon-1)/2}\right).
			\end{equation}
			\item \emph{Oscillatory region.} For $\abs{x}\ge3\tau^{1/3}$,
			\begin{equation}
				\label{eq:3.17}
				\mathcal L_\tau[f](x)=\frac{1}{\sqrt3\,\pi\,(\tau\abs{x})^{1/2}}\,
				\Rea\left[\mathrm{e}^{\mathrm{i}\Phi_{x,\tau}(k_+)}f(k_+)\right]
				+O\left(\frac{\omega_{m,\sigma}(k_+)}{(\tau\abs{x})^{1/2}\,\tau\abs{k_+}^3}+\abs{x}^{-2-m}\right),
			\end{equation}
			with the stationary point and phase given by \eqref{eq:3.1} and \eqref{eq:3.2}.
		\end{enumerate}
		The constants depend only on $N,m,\varepsilon,\sigma$, the radius $k_0$ in \ref{A2},
		the bounds in \ref{A2}--\ref{A3}, and $\norm{f}_{C^N(\{k_0\le\abs{k}\le1\})}$.
	\end{theorem}
	
	\begin{proof}
		By \ref{A2}, $\sup_{\abs{z}=1}\abs{p(z)}
		\le k_0^{-m}\sup_{\abs{k}=k_0}\abs{f(k)}+Ck_0^\varepsilon$.
		Finite dimensionality controls the derivatives on the unit circle.
		Homogeneity, \ref{A2}--\ref{A3} and the annular bound therefore give
		\[
		f\in\Sigma_N(\omega_{m,\sigma}),\qquad f-p\in\Sigma_N(\abs{k}^{m+\varepsilon}).
		\]
		By \eqref{eq:3.6} and \eqref{eq:3.10}, the contribution of $p$ is
		$\tau^{-(2+m)/3}\mathcal P_p(w)$. Corollary~\ref{cor:3.4} with $a=m+\varepsilon\le3$
		bounds the contribution of $f-p$ by the remainder in \eqref{eq:3.16}.
		
		By \ref{A1} and Lemma~\ref{lem:3.3}(i),(iii), the integral is real and the
		stationary contributions are conjugate. Their sum in \eqref{eq:3.8},
		with $\Omega=\omega_{m,\sigma}$ and $\tau r_+=(\tau\abs{x}/3)^{1/2}$,
		gives \eqref{eq:3.17}.
	\end{proof}
	
	\begin{remark}
		\label{rem:3.9}
		In $\tau^{1/3}\ll\abs{x}\ll\tau$ we have $r_+\to0$ and $\Lambda\to\infty$.
		Condition \ref{A2} and \eqref{eq:3.17} give
		\[
		\mathcal L_\tau[f](x)=
		\frac{\Rea\big(\mathrm{e}^{\mathrm{i}\Phi_{x,\tau}(k_+)}p(k_+)\big)}
		{3\pi\tau r_+}
		+O\!\left(\tau^{-1}r_+^{m-1}
		(r_+^\varepsilon+\Lambda^{-1})\right),
		\]
		since $\omega_{m,\sigma}(k_+)\le r_+^m$ and
		$\abs{x}^{-2-m}=3^{-2-m}\tau^{-1}r_+^{m-1}\Lambda^{-1-m}$.
		By homogeneity this is the stationary term for
		$\tau^{-(2+m)/3}\mathcal P_p(w)$ with an additive error, valid also
		at its zeros and for $p\equiv0$.
	\end{remark}
	
	\begin{corollary}
		\label{cor:3.10}
		Fix $\sigma\ge0$ and integers $N\ge6$, $n\ge N+\sigma$. Suppose $q_0$ is
		critical and satisfies $\Hyp_n$ with $\rho\ge2N+1$, and let
		$M_{1,0},M_{2,0}$ be given by \eqref{eq:B.1}. For every $\varepsilon\in(0,1)$,
		$\bt_0$ satisfies \ref{A1}--\ref{A3}, with the following $m$ and leading polynomial $p$.
		\begin{enumerate}[label=(\alph*),leftmargin=2em]
			\item If $M_{1,0}\ne0$, then $m=1$ and $p(k)=2\mathrm{i}\Rea(M_{1,0}k)$.
			\item If $M_{1,0}=0$, then $m=2$ and $p(k)=-\Rea(M_{2,0}k^2)+2\pi b\abs{k}^2$,
			where $b$ is defined in \eqref{eq:B.26}.
		\end{enumerate}
		Thus $q_{\mathrm{lin}}$ satisfies \eqref{eq:3.16}--\eqref{eq:3.17}
		with $f=\bt_0$ and the profiles in Corollary~\ref{cor:3.6}.
		In (a) the profile is not identically zero. In (b) it vanishes
		identically if and only if $M_{2,0}=b=0$.
		
		For $q_0\in\Kcl$ one may take $m=2$, $p(k)=2\pi b\abs{k}^2$,
		$\varepsilon=1$ and any $\sigma\ge0$. In particular, the respective
		remainders are $O(\tau^{-5/3}\jap{w})$ and
		$O((\tau\abs{x})^{-1}\jap{k_+}^{-L}+\abs{x}^{-4})$ for every $L\ge0$.
	\end{corollary}
	
	\begin{proof}
		Lemma~\ref{lem:2.8} gives \ref{A1}, Proposition~\ref{prop:B.11} gives \ref{A2},
		and Corollary~\ref{cor:A.7} gives \ref{A3}. Apply Theorem~\ref{thm:3.8} and
		Corollary~\ref{cor:3.6}. In (a), the Airy equation and
		$\mathrm{Ai}'(0)\mathrm{Bi}'(0)=-3^{-1/6}\Gamma(1/3)^{-2}$ in \eqref{eq:3.14} yield
		\[
		\mathcal P_p(w)=\frac{4}{3^{3/2}\Gamma(1/3)^2}\Rea(M_{1,0}\bar w)
		+O(\abs{w}^2),\qquad w\to0 .
		\]
		In (b), evaluation at zero isolates $b$ since
		$\mathrm{Ai}'(0)\mathrm{Bi}'(0)\ne0$. If $b=0$, positivity of
		$\Rea[\mathrm{Ai}(\zeta)\mathrm{Bi}(\bar\zeta)]$ near zero reduces
		identical vanishing to $\Rea(M_{2,0}w)=0$ there, hence to $M_{2,0}=0$.
		
		For $q_0\in\Kcl$, Lemma~\ref{lem:2.10} gives $\bt_0\in\Sch(\C)$
		with quadratic Taylor polynomial $2\pi b\abs{k}^2$. Taylor's theorem
		gives \ref{A2} with $\varepsilon=1$, and \ref{A3} holds for arbitrary $\sigma$.
		In \eqref{eq:3.17} use $\omega_{2,\sigma}(k_+)=r_+^2\jap{k_+}^{-2-\sigma}$.
	\end{proof}
	
	Remark~\ref{rem:B.12}(b) gives compactly supported critical examples
	with prescribed small dipole, whereas all holomorphic moments vanish
	in $\Kcl$ by Corollary~\ref{cor:B.13}.

	\section{Linear asymptotics for subcritical data}
	\label{sec:4}
	
	By Proposition~\ref{prop:B.9} the leading term of $\bt_0$ at zero is
	\begin{equation}
		\label{eq:4.1}
		f_\natural(k)=\frac{\pi}{2}\,\frac{1}{\log(1/\abs{k})+\lambda},
	\end{equation}
	with $\abs{\nabla^j f_\natural(k)}\lesssim_{j,\lambda}
	\abs{k}^{-j}(\log(1/\abs{k}))^{-2}$ for $j\ge1$ near zero.
	The identity
	\begin{equation}
		\label{eq:4.2}
		\frac{1}{\log(1/\abs{k})+\lambda}=\int_0^\infty\mathrm{e}^{-s\lambda}\abs{k}^s\,\rd s,
		\qquad \log(1/\abs{k})+\lambda>0
	\end{equation}
	reduces the low-frequency analysis to homogeneous amplitudes.
	Under $k=\tau^{-1/3}\kappa$ the exponential weight is $\mathrm{e}^{-s\lambda_\tau}$ with
	\begin{equation}
		\label{eq:4.3}
		\lambda_\tau=\lambda+\tfrac13\log\tau .
	\end{equation}
 
	\subsection{Self-similar profiles for homogeneous amplitudes}
	\label{subsec:4.1}
	
	For $0\le s\le3$ the function $\abs{k}^s$ is homogeneous of degree $s$ and
	belongs to $\Sigma_N(\abs{k}^s)$ for every $N$. We put
	\begin{equation}
		\label{eq:4.4}
		\mathcal A_s(w)=\pi^2\,\mathcal L_1\left[\abs{k}^s\right](w)
		=\lim_{\eta\downarrow0}\int_{\C}\mathrm{e}^{2\mathrm{i}\Rea(\kappa^3-\kappa w)}\,
		\abs{\kappa}^s\,\chi(\eta\kappa)\dm(\kappa),
		\qquad 0\le s\le3 ,
	\end{equation}
	so that $\mathcal A_0=\mathcal A$ and, by \eqref{eq:3.6},
	\begin{equation}
		\label{eq:4.5}
		\mathcal L_\tau\left[\abs{k}^s\right](x)=\pi^{-2}\,\tau^{-(2+s)/3}\,\mathcal A_s\left(\tau^{-1/3}x\right).
	\end{equation}
	
	\begin{lemma}
		\label{lem:4.1}
		There is an absolute constant $C$ such that the following hold.
		\begin{enumerate}[label=(\roman*),leftmargin=2em]
			\item For every $w\in\C$ the function $s\mapsto\mathcal A_s(w)$ is real-valued and
			continuous on $[0,3]$, and $\abs{\mathcal A_s(w)}\le C\jap{w}^{(s-1)/2}$ for
			$0\le s\le3$.
			\item For $0\le s\le1$ and $w\in\C$,
			\begin{equation}
				\label{eq:4.6}
				\abs{\mathcal A_s(w)-\mathcal A(w)}\le C\,s\,\jap{w}^{(s-1)/2}\log(2+\abs{w}).
			\end{equation}
			\item For $0\le s<\frac52$,
			\begin{equation}
				\label{eq:4.7}
				\mathcal A_s(0)=\frac{\pi}{3}\,\frac{\Gamma\left(\frac{2+s}{6}\right)}{\Gamma\left(\frac{4-s}{6}\right)} .
			\end{equation}
			In particular $\mathcal A(0)=\frac\pi3\Gamma(\frac13)/\Gamma(\frac23)$, in
			agreement with Lemma~\ref{lem:3.5}.
		\end{enumerate}
	\end{lemma}
	
	\begin{proof}
		(i) The norms $\norm{\abs{k}^s}_{\Sigma_6(\abs{k}^s)}$ are uniformly
		bounded on $[0,3]$. Corollary~\ref{cor:3.4} gives the estimate and
		Lemma~\ref{lem:3.3}(i) gives reality. Its cutoff argument is uniform
		in $s$, so continuity follows from that of the regularized integrals.
		
		(ii) For $0<s\le1$ split $\abs{\kappa}^s-1=g_{\mathrm{in}}+g_{\mathrm{out}}$
		using a smooth cutoff equal to one on $B_1$ and supported in $B_2$.
		For $r=\abs{\kappa}$ we have $\abs{r^s-1}\le s\abs{\log r}\max\{1,r^s\}$
		and $\abs{\nabla^j r^s}\lesssim_j sr^{s-j}$ for $j\ge1$. Set
		\[
		\Omega_{\mathrm{in}}(\kappa)=\abs{\kappa}^{-1/2},\qquad
		\Omega_{\mathrm{out}}(\kappa)=\abs{\kappa}^3\jap{\kappa}^{s-3}\log(2+\abs{\kappa}).
		\]
		Both symbol norms $\norm{g_j}_{\Sigma_6(\Omega_j)}$ are $O(s)$,
		$j=\mathrm{in},\mathrm{out}$. The outer weight has order $3$ uniformly
		in $s$. Indeed, $\log(2+r)\asymp1+\log\jap{r}$ and
		$u^{s-3}(1+\log u)$ decreases on $[1,\infty)$, giving \eqref{eq:3.3}
		for dilations $t\ge1$. For $t\le1$, $\jap{tr}\ge t\jap{r}$ gives
		$\Omega_{\mathrm{out}}(tr)\le t^s\Omega_{\mathrm{out}}(r)$.
		
		Lemma~\ref{lem:3.3}(ii) gives $O(s)$ for $\abs{w}\le3$.
		For $\abs{w}\ge3$ set $R=(\abs{w}/3)^{1/2}$. By \eqref{eq:3.8}
		at time one, since $\Omega_{\mathrm{out}}(R)\le R^s\log(2+R)$,
		\[
		\abs{\mathcal A_s(w)-\mathcal A(w)}
		\lesssim s\big(R^{-3/2}+\abs{w}^{-3/2}
		+R^{s-1}\log(2+R)+\abs{w}^{-5}\big).
		\]
		This proves \eqref{eq:4.6}.
		
		(iii) By Lemma~\ref{lem:3.3}(i) we may take $\chi$ radial,
		$\chi(\kappa)=\chi_{\mathrm{rad}}(\abs{\kappa})$. Since
		$\int_0^{2\pi}\mathrm{e}^{2\mathrm{i}r^3\cos3\vartheta}\,\rd\vartheta=2\pi J_0(2r^3)$, where $J_0$ is the Bessel function of the first kind of order zero, the substitution
		$u=2r^3$ gives
		\[
		\int_{\C}\mathrm{e}^{2\mathrm{i}\Rea\kappa^3}\abs{\kappa}^s\chi(\eta\kappa)\dm(\kappa)
		=2\pi\int_0^\infty J_0(2r^3)\,r^{1+s}\chi_{\mathrm{rad}}(\eta r)\,\rd r
		=\frac{\pi}{3}\,2^{-\nu}\int_0^\infty J_0(u)\,u^{\nu}\,\chi_{\mathrm{rad}}\left(\eta(u/2)^{1/3}\right)\rd u,
		\]
		with $\nu=(s-1)/3\in[-\frac13,\frac12)$.
		The primitive $F(u)=\int_0^u J_0(t)t^\nu\,\rd t$ has a finite limit
		as $u\to\infty$ for these $\nu$, and
		\cite[(10.22.43)]{DLMF} gives
		$F(\infty)=2^\nu\Gamma(\frac{1+\nu}2)/\Gamma(\frac{1-\nu}2)$. Integration by parts and
		the change of variable $v=\eta(u/2)^{1/3}$ give
		\[
		-\frac{\pi}{3}\,2^{-\nu}\int_0^\infty F\bigl(2(v/\eta)^3\bigr)\chi_{\mathrm{rad}}'(v)\,\rd v
		\to \frac{\pi}{3}\,2^{-\nu}F(\infty)
		\]
		by dominated convergence, since $F$ is bounded and $\int_0^\infty\chi_{\mathrm{rad}}'(v)\,\rd v=-1$.
		Substitution of $\nu=(s-1)/3$ gives \eqref{eq:4.7}. At $s=0$ the reflection formula
		$\Gamma(\frac13)\Gamma(\frac23)=2\pi/\sqrt3$ recovers the value in Lemma~\ref{lem:3.5}.
	\end{proof}

	\subsection{Amplitudes with logarithmic behaviour near
		\texorpdfstring{$k=0$}{k=0}}
	\label{subsec:4.2}
	
	\begin{definition}
		\label{def:4.2}
		Fix an integer $N\ge6$, $\lambda\in\R$, $\varepsilon\in(0,1]$ and $\sigma\ge0$, and let
		$f_\natural$ be as in \eqref{eq:4.1}. For an amplitude $f\in C^N(\C\setminus\{0\})$,
		consider the following conditions.
		\begin{enumerate}[label=(B\arabic*),leftmargin=2.6em]
			\item \label{B1}$f(-k)=\overline{f(k)}$ for $k\neq0$.
			\item \label{B2} $f-f_\natural\in\mathcal S^\varepsilon_N$ on a punctured disc
			$0<\abs{k}<k_0$ in the sense of Definition~\ref{def:3.2}, where
			$\log(1/k_0)+\lambda\ge1$.
			\item \label{B3} $\abs{\nabla^jf(k)}\le C\abs{k}^{-j-\sigma}$ for $\abs{k}\ge1$ and
			$0\le j\le N$.
		\end{enumerate}
	\end{definition}
	In addition to $\lambda_\tau$ in \eqref{eq:4.3}, set
	\begin{equation}
		\label{eq:4.8}
		\tau_\lambda=\max\left\{27,\ \mathrm{e}^{3(1-\lambda)}\right\},
		\qquad
		\omega_{\log,\sigma}(k)=\frac{\jap{k}^{-\sigma}}{\log(\mathrm{e}+1/\abs{k})} .
	\end{equation}
	For $\tau\ge\tau_\lambda$ we have $\lambda_\tau\ge1$ and $3\tau^{1/3}\le\tau^{2/3}$.
	
	\begin{theorem}
		\label{thm:4.3}
		Let $f$ satisfy \ref{B1}--\ref{B3} with parameters $\lambda,\varepsilon,\sigma$.
		Then $\mathcal L_\tau[f]$ is real-valued, and the following hold for $\tau\ge\tau_\lambda$.
		\begin{enumerate}[label=(\roman*),leftmargin=2em]
			\item \emph{Self-similar and overlap regions.} For $\abs{x}\le\tau^{2/3}$,
			\begin{equation}
				\label{eq:4.9}
				\mathcal L_\tau[f](x)=\frac{\tau^{-2/3}}{2\pi\lambda_\tau}\,\mathcal A(w)
				+O\left(\frac{\tau^{-2/3}}{\lambda_\tau^2}\,\jap{w}^{-1/2}\log(2+\abs{w})\right),
			\end{equation}
			where $\mathcal A$ is the Airy profile in \eqref{eq:1.4}.
			\item \emph{Oscillatory region.} For $\abs{x}\ge3\tau^{1/3}$,
			\begin{equation}
				\label{eq:4.10}
				\mathcal L_\tau[f](x)=\frac{1}{\sqrt3\,\pi\,(\tau\abs{x})^{1/2}}\,
				\Rea\left[\mathrm{e}^{\mathrm{i}\Phi_{x,\tau}(k_+)}f(k_+)\right]
				+O\left(\frac{\omega_{\log,\sigma}(k_+)}{(\tau\abs{x})^{1/2}\,\tau\abs{k_+}^3}
				+\frac{\abs{x}^{-2}}{\log(2+\abs{x})}\right),
			\end{equation}
			with the stationary phase given by \eqref{eq:3.2}.
			\item \emph{Origin and $L^\infty$ decay.}
			\begin{equation}
				\label{eq:4.11}
				\mathcal L_\tau[f](0)=\frac{\pi}{\sqrt3\,\Gamma(\frac23)^2}\,\frac{\tau^{-2/3}}{\log\tau+3\lambda}
				+O\left(\tau^{-2/3}(\log\tau)^{-2}\right),
				\qquad
				\norm{\mathcal L_\tau[f]}_\infty\le C\,\tau^{-2/3}(\log\tau)^{-1}.
			\end{equation}
			In particular $\norm{\mathcal L_\tau[f]}_\infty\asymp\tau^{-2/3}(\log\tau)^{-1}$ as
			$\tau\to\infty$.
		\end{enumerate}
		The constants depend only on $N,\lambda,\varepsilon,\sigma$, the radius $k_0$ in \ref{B2},
		the bounds in \ref{B2}--\ref{B3}, and $\norm{f}_{C^N(\{k_0\le\abs{k}\le1\})}$.
	\end{theorem}
	
	\begin{proof}
		\emph{Laplace representation.}
		Take a smooth radial cutoff $0\le\chi_*\le1$ supported in $B_{k_0}$
		and equal to one on $B_{k_0/2}$, obtained by rescaling a fixed cutoff.
		Put $f_{\log}=\chi_* f_\natural$ (extended by zero) and $f_R=f-f_{\log}$.
		Since $\log(1/\abs{k})+\lambda\ge1$ on the punctured disc,
		$\abs{\nabla^jf_\natural(k)}\lesssim_j\abs{k}^{-j}$ there.
		Thus \ref{B2}--\ref{B3} and the annular bound give
		\[
		f_R\in\Sigma_N(\omega_{\varepsilon,\sigma}),
		\qquad
		f\in\Sigma_N(\omega_{0,\sigma})\subset\Sigma_N(1).
		\]
		By \eqref{eq:4.2}, for $\abs{k}<k_0$,
		\begin{equation}
			\label{eq:4.12}
			f_{\log}(k)=\frac\pi2\int_0^\infty\mathrm{e}^{-s\lambda}\,G_s(k)\,\rd s,
			\qquad
			G_s=\chi_*\abs{k}^s,
		\end{equation}
		with $0\le\mathrm{e}^{-s\lambda}G_s(k)\le\mathrm{e}^{-s}$ and
		\begin{equation}
			\label{eq:4.13}
			\abs{k}^j\abs{\nabla^jG_s(k)}\le C(1+s)^N\abs{k}^s\,\mathbf 1_{\{\abs{k}\le k_0\}},
			\qquad s\ge0,\ 0\le j\le N .
		\end{equation}
		Since $(s,k)\mapsto\mathrm{e}^{-s\lambda}G_s(k)$ is integrable on $(0,\infty)\times\C$,
		Fubini's theorem gives
		\begin{equation}
			\label{eq:4.14}
			\mathcal L_\tau[f_{\log}](x)=\frac\pi2\int_0^\infty\mathrm{e}^{-s\lambda}\,\mathcal L_\tau[G_s](x)\,\rd s ,
		\end{equation}
		and $\mathcal L_\tau[f]=\mathcal L_\tau[f_{\log}]+\mathcal L_\tau[f_R]$.
		
		For $s\ge1$, \eqref{eq:4.13} gives
		$\norm{G_s}_{\Sigma_N(\abs{k})}\lesssim(1+s)^Nk_0^{s-1}$.
		For $0\le s\le1$, $(1-\chi_*)\abs{k}^s$ is uniformly bounded in
		$\Sigma_N(\abs{k})$. Since $\mathrm{e}^{-\lambda}k_0\le\mathrm{e}^{-1}$,
		Corollary~\ref{cor:3.4} bounds both the tail $s\ge1$ and the cost of
		removing $\chi_*$ on $[0,1]$ by $O(\tau^{-1})$. Hence \eqref{eq:4.5} gives
		\begin{equation}
			\label{eq:4.15}
			\mathcal L_\tau[f_{\log}](x)=\frac{\tau^{-2/3}}{2\pi}\int_0^1\mathrm{e}^{-s\lambda_\tau}\,
			\mathcal A_s\left(\tau^{-1/3}x\right)\rd s+O\left(\tau^{-1}\right),
			\qquad x\in\C,\ \tau>0 .
		\end{equation}
		
		\emph{Self-similar and overlap regions.} For $\tau\ge\tau_\lambda$ and $\abs{x}\le\tau^{2/3}$
		we have $\lambda_\tau\ge1$ and $\abs{w}\le\tau^{1/3}$. Thus
		$\jap{w}^{s/2}\lesssim_\lambda \mathrm{e}^{s\lambda_\tau/2}$ for $0\le s\le1$.
		Lemma~\ref{lem:4.1}(ii) and $\int_0^1s\,\mathrm{e}^{-s\lambda_\tau/2}\,\rd s\lesssim\lambda_\tau^{-2}$ give
		\[
		\int_0^1\mathrm{e}^{-s\lambda_\tau}\bigl(\mathcal A_s(w)-\mathcal A(w)\bigr)\,\rd s
		=O\!\left(\lambda_\tau^{-2}\jap{w}^{-1/2}\log(2+\abs{w})\right).
		\]
		Since $\abs{\mathcal A(w)}\lesssim\jap{w}^{-1/2}$ and $\jap{w}\lesssim\tau^{1/3}$, both the tail
		$\tau^{-2/3}\mathcal A(w)\mathrm{e}^{-\lambda_\tau}/\lambda_\tau$ and the $O(\tau^{-1})$ remainder
		in \eqref{eq:4.15} are $O(\tau^{-2/3}\lambda_\tau^{-2}\jap{w}^{-1/2})$.
		Finally, Corollary~\ref{cor:3.4} with $a=\varepsilon$ gives
		\[
		\abs{\mathcal L_\tau[f_R](x)}\le C\tau^{-(2+\varepsilon)/3}\jap{w}^{(\varepsilon-1)/2}
		\le C\tau^{-2/3}\lambda_\tau^{-2}\jap{w}^{-1/2}.
		\]
		Collecting terms yields \eqref{eq:4.9}.
		
		\emph{Oscillatory region.} Let $\tau\ge\tau_\lambda$ and
		$\abs{x}\ge3\tau^{1/3}$, so $\Lambda\ge1$ and $\abs{x}\ge9$. Put $a_s=\min\{s,3\}$ and
		$\Omega_s=\omega_{a_s,\sigma}$, which is admissible of order $a_s$ uniformly in $s\ge0$. Since
		$\abs{k}^s/\Omega_s(k)\le Ck_0^{s-a_s}$ for $\abs{k}\le k_0$, \eqref{eq:4.13} and
		Lemma~\ref{lem:3.3}(iii) give
		\[
		\mathcal L_\tau[G_s](x)=\frac{1}{6\pi\tau\abs{k_+}}\sum_\pm\mathrm{e}^{\mathrm{i}\Phi_{x,\tau}(k_\pm)}G_s(k_\pm)+E_s,
		\qquad
		\abs{E_s}\le C(1+s)^Nk_0^{s-a_s}\left(\frac{\Omega_s(k_+)}{\tau\abs{k_+}\Lambda}+\abs{x}^{-2-a_s}\right).
		\]
		In \eqref{eq:4.14} the stationary terms integrate to the corresponding sum with amplitude
		$f_{\log}$ by \eqref{eq:4.12}. To integrate the error, observe that for $0<u\le1$,
		\[
		\int_0^\infty (1+s)^N\mathrm{e}^{-s\lambda}k_0^{s-a_s}u^{a_s}\,\rd s
		\lesssim\int_0^3 u^s\,\rd s+u^3\lesssim\frac1{1+\abs{\log u}} .
		\]
		Indeed $a_s=s$ on $[0,3]$, while $\mathrm{e}^{-s\lambda}k_0^s\le\mathrm{e}^{-s}$ on the tail.
		Since $\Omega_s(k_+)=\jap{k_+}^{-\sigma}(\abs{k_+}/\jap{k_+})^{a_s}$, taking
		$u=\abs{k_+}/\jap{k_+}$ bounds the first integrated error by
		$C\omega_{\log,\sigma}(k_+)/(\tau\abs{k_+}\Lambda)$.
		Taking $u=\abs{x}^{-1}$ bounds the second by $C\abs{x}^{-2}/\log(2+\abs{x})$.
		
		For $f_R$, Lemma~\ref{lem:3.3}(iii) with $\Omega=\omega_{\varepsilon,\sigma}$ gives an error
		absorbed into that of \eqref{eq:4.10}, since $\omega_{\varepsilon,\sigma}\le C\omega_{\log,\sigma}$
		and $\abs{x}^{-2-\varepsilon}\le C\abs{x}^{-2}/\log(2+\abs{x})$. Adding the two contributions
		and pairing the stationary terms by \ref{B1}, as in the proof of Theorem~\ref{thm:3.8}, proves \eqref{eq:4.10}.
		
		\emph{$L^\infty$ estimates.}
		At $x=0$, \eqref{eq:4.9} with $3\mathcal A(0)/(2\pi)=c_*$
		gives the expansion in \eqref{eq:4.11} and hence the lower bound.
		For $\abs{x}\le\tau^{2/3}$, \eqref{eq:4.9} gives the upper bound
		since both $\mathcal A$ and $\jap{w}^{-1/2}\log(2+\abs{w})$ are bounded. For $\abs{x}\ge\tau^{2/3}$,
		\eqref{eq:4.10} with $f$ bounded and $\Lambda\ge1$ yields
		$O((\tau\abs{x})^{-1/2}+\abs{x}^{-2})=O(\tau^{-5/6})$.
		Reality follows from \ref{B1} and Lemma~\ref{lem:3.3}(i).
	\end{proof}
	
	\begin{remark}
		\label{rem:4.4}
		For $3\tau^{1/3}\le\abs{x}\le\tau^{2/3}$ we have
		$r_+^2\le\tau^{-1/3}/3$, so $r_+<k_0$ for large $\tau$.
		Since $\log(1/r_+)+\lambda=\lambda_\tau-\frac12\log(\abs{w}/3)$,
		\eqref{eq:3.11} and \ref{B2} show that the leading terms in
		\eqref{eq:4.9} and \eqref{eq:4.10} have the common oscillatory factor
		$\cos(\Phi_{x,\tau}(k_+))/(2\sqrt3\,(\tau\abs{x})^{1/2})$ with coefficients
		$\lambda_\tau^{-1}$ and $(\lambda_\tau-\frac12\log(\abs{w}/3))^{-1}$,
		respectively. Extracting this factor incurs the respective errors
		\[
		O\!\left(\frac{\tau^{-2/3}}{\lambda_\tau\abs{w}^2}\right),
		\qquad
		O\!\left(\frac{r_+^\varepsilon}{(\tau\abs{x})^{1/2}}\right),
		\]
		in addition to the remainders in \eqref{eq:4.9} and \eqref{eq:4.10}.
		The ratio of the second coefficient to the first tends to one precisely
		when $\log\abs{w}=o(\log\tau)$, and to two at $\abs{x}=\tau^{2/3}$.
		This comparison of coefficients is independent of the cosine zeros.
	\end{remark}
	
	\begin{proposition}
		\label{prop:4.5}
		Let $f$ be as in Theorem~\ref{thm:4.3}. For $\tau\ge\tau_\lambda$,
		\begin{equation}
			\label{eq:4.16}
			\mathcal L_\tau[f](0)=\frac{\tau^{-2/3}}{6}\int_0^1\mathrm{e}^{-s\lambda_\tau}\,\phi(s)\,\rd s
			+O\left(\tau^{-(2+\varepsilon)/3}\right),
			\qquad
			\phi(s)=\frac{\Gamma\left(\frac{2+s}{6}\right)}{\Gamma\left(\frac{4-s}{6}\right)} ,
		\end{equation}
		which yields an asymptotic expansion of $\mathcal L_\tau[f](0)$ to arbitrary order in
		powers of $(\log\tau+3\lambda)^{-1}$. In particular,
		\begin{equation}
			\label{eq:4.17}
			\mathcal L_\tau[f](0)=\frac{\pi}{\sqrt3\,\Gamma(\frac23)^2}\,
			\frac{\tau^{-2/3}}{\log\tau+3\lambda+\gamma+\frac32\log3}
			+O\left(\tau^{-2/3}(\log\tau)^{-3}\right).
		\end{equation}
	\end{proposition}
	
	\begin{proof}
		Evaluating \eqref{eq:4.15} at $x=0$ by means of Lemma~\ref{lem:4.1}(iii), and bounding
		$\mathcal L_\tau[f_R]$ as in the proof of Theorem~\ref{thm:4.3}, we obtain
		\eqref{eq:4.16}. Since $\phi$ is smooth on $[0,1]$, repeated integration by parts gives
		$\int_0^1\mathrm{e}^{-s\lambda_\tau}\phi(s)\,\rd s=\sum_{j=0}^{J-1}\phi^{(j)}(0)\lambda_\tau^{-j-1}+O(\lambda_\tau^{-J-1})$
		for every $J\ge1$, yielding the expansion in powers of $(\log\tau+3\lambda)^{-1}$.
		Logarithmic differentiation of $\phi$ and Gauss's multiplication
		formula for $\Gamma$ \cite[(5.5.6)]{DLMF} give
		\[
		\frac{\phi'(0)}{\phi(0)}
		=\frac16\left(\frac{\Gamma'(1/3)}{\Gamma(1/3)}+\frac{\Gamma'(2/3)}{\Gamma(2/3)}\right)
		=-\frac{\gamma}{3}-\frac12\log 3.
		\]
		Taking $J=2$ and using $\phi(0)/6=\mathcal A(0)/(2\pi)$ gives \eqref{eq:4.17}.
	\end{proof}
	
	\begin{corollary}
		\label{cor:4.6}
		Fix $\sigma\ge0$ and integers $N\ge6$, $n\ge N+\sigma$. Let $q_0$ be subcritical and
		satisfy $\Hyp_n$ with $\rho\ge2N+1$, and take $\lambda$ as in \eqref{eq:2.17}. Then
		$\bt_0\in C^N(\C\setminus\{0\})$ and, for every $\varepsilon\in(0,1)$, $\bt_0$ satisfies
		\ref{B1}--\ref{B3} with parameters $\lambda,\varepsilon,\sigma$.
		Thus Theorem~\ref{thm:4.3} and Proposition~\ref{prop:4.5} apply to
		$q_{\mathrm{lin}}=\mathcal L_\tau[\bt_0]$. In particular, \eqref{eq:4.10}
		has the stationary term of \eqref{eq:1.12}, and \eqref{eq:1.9} holds
		with $q$ replaced by $q_{\mathrm{lin}}$ uniformly on $\C$ for
		$\tau\ge\tau_\lambda$.
	\end{corollary}
	
	\begin{proof}
		Lemma~\ref{lem:2.8}, Proposition~\ref{prop:B.9} and
		Corollary~\ref{cor:A.7} give \ref{B1}, \ref{B2} and \ref{B3}, respectively.
		For the stationary term use
		$\bt_0(k_+)=\pi r_+\mathrm{e}^{-\mathrm{i}\theta/2}\bs_0(k_+)$.
		For $\abs{x}\le\tau^{2/3}$ the uniform estimate follows from
		\eqref{eq:4.9} and \eqref{eq:1.4}. Outside this region \eqref{eq:4.10}
		and Lemma~\ref{lem:4.1}(i) bound both $q_{\mathrm{lin}}$ and the Airy
		term by $O(\tau^{-5/6})$.
	\end{proof}

	\section{Nonlinear asymptotics for critical data}
	\label{sec:5}
	
	If $M_{1,0}=0$, vanishing of $\bs_0$ at zero gives an extra factor
	in the localized Cauchy estimates and the bound $q-q_{\mathrm{lin}}
	=O(\tau^{-2+\varepsilon})$. Section~\ref{subsec:5.3} treats the
	angular singularity for $M_{1,0}\ne0$ and the norm asymptotics in both cases.
	
	\emph{Standing assumptions and notation.}
	Unless stated otherwise, suppose that $q_0$ is critical,
	$M_{1,0}=0$ and $\Hyp_n$ holds with $n\ge N\ge6$ and $\rho\ge2N+1$.
	This includes every $q_0\in\Kcl$ by Corollary~\ref{cor:B.13}.
	Use \eqref{eq:A.5} with $\sigma=3$ and $\sigma_{\mathrm{lin}}=\min\{3,n-N\}$.
	Proposition~\ref{prop:B.11} and the Leibniz rule give
	\[
	\abs{k}^j\abs{\nabla^j\bs_0(k)}
	\lesssim \abs{k}\jap{k}^{-2-d_j},\qquad
	d_j=\begin{cases}3,&j=0,1,\\ \sigma_{\mathrm{lin}},&2\le j\le N.\end{cases}
	\]
	Thus $\bs_0\in\Sigma_6(\abs{k})$. Only $j=0,1$ will be needed for integrability.
	Both $\bt_0$ and $\bs_0$ extend by zero at the origin, and their weak gradients
	belong to $L^\infty\cap L^2$. The displayed bound also gives
	$\abs{k}^l\bs_0\in L^2\cap L^s$ for $l=0,1,2$ and $1<s<2$,
	$\bs_0,k\bs_0\in L^1$, and $\jap{k}\bs_0\in L^s$ for every $1<s<\infty$.
	Let $q$ and $\mu$ be given by \eqref{eq:2.35} and \eqref{eq:2.10}.
	We use $q_{\mathrm{lin}},U_1$ from \eqref{eq:1.3}, the scales in \eqref{eq:3.1},
	and write $\Phi=\Phi_{x,\tau}$. By \eqref{eq:2.11},
	$e_{-x}(k)\bs(k,\tau)=\mathrm{e}^{\mathrm{i}\Phi(k)}\bs_0(k)$, so the
	operator of \eqref{eq:2.8} is
	\begin{equation}
		\label{eq:5.1}
		Tf=T_{x,\tau}f=P_k\left[\mathrm{e}^{\mathrm{i}\Phi}\bs_0\,\bar f\right].
	\end{equation}
	For the antilinear operator $T$ fix a spectral exponent
	$\spectralp\in(2,\infty)$ and set $1/p_*=1/\spectralp+1/2$.
	Unless indicated otherwise, norms in the operator estimates are taken in
	$k$ and constants may depend on $\spectralp,q_0$ and $\chi_0$ in
	\eqref{eq:5.4}, uniformly in $x\in\C$, $\tau\ge1$.
	
	\Needspace{4\baselineskip}
	We use the following properties of the solid Cauchy transform and $\dbar_k$
	\cite{MP2018,Perry2016}.
	\begin{enumerate}[label=(P\arabic*),leftmargin=2.6em]
		\item \label{P1} $\norm{P_kf}_{\spectralp}\le C\norm{f}_{p_*}$ (Hardy--Littlewood--Sobolev inequality).
		\item \label{P2} If $f\in L^{p_*}$, then $\dbar_kP_kf=f$ in the sense of distributions. If
		moreover $f\in L^{\spectralp}$, then $\partial_kP_kf$ is the Beurling transform of $f$, and
		$\norm{\partial_kP_kf}_{\spectralp}\le C\norm{f}_{\spectralp}$.
		\item  \label{P3} If $F\in L^{\spectralp}$ and $\dbar_kF\in L^{p_*}$, then $F=P_k[\dbar_kF]$
		(by \ref{P1}--\ref{P2}, $F-P_k[\dbar_kF]\in L^{\spectralp}$ is entire, hence zero).
		\item \label{P4} If $A\in L^{\spectralp'}$ and $B\in L^{p_*}$, then
		\begin{equation}
			\label{eq:5.2}
			\int_{\C}A\,\overline{P_kB}\dm=-\int_{\C}\bar B\,\overline{P_k\bar A}\dm .
		\end{equation}
		Both sides are absolutely convergent double integrals by the
		Hardy--Littlewood--Sobolev inequality, since $1/\spectralp'+1/p_*=3/2$, and the identity
		follows by exchanging the variables in the kernel $\pi^{-1}(\bar k-\bar\zeta)^{-1}$.
		\item \label{P5} If $F,\dbar_kF\in L^1(\C)$, then $\int_{\C}\dbar_kF\dm=0$ (test against
		$\phi(k/R)$ for $\phi\in C_0^\infty(\C)$ equal to $1$ near $0$ and let $R\to\infty$).
	\end{enumerate}

	\subsection{Localization and estimates for
		oscillatory Cauchy transforms}
	\label{subsec:5.1}
	
	For $x\in\C$ and $\tau\ge1$ we put
	\begin{equation}
		\label{eq:5.3}
		\varrho=\varrho(x,\tau)=\tau^{-1/3}\left(1+\tau^{1/3}r_+\right)^{-1/2},
		\qquad
		\beta=r_++\varrho .
	\end{equation}
	Thus $\varrho\asymp\tau^{-1/3}\jap{w}^{-1/4}$ interpolates between
	the cubic scale $\tau^{-1/3}$ and the stationary-phase width
	$(\tau r_+)^{-1/2}$. Fix a radial $\chi_0\in C_0^\infty(\C)$ with
	$0\le\chi_0\le1$, $\chi_0=1$ on $\{\abs{k}\le1\}$ and $\chi_0=0$ on $\{\abs{k}\ge2\}$,
	and set
	\begin{equation}
		\label{eq:5.4}
		\eta_\varrho(k)=\prod_\pm\left(1-\chi_0\left(\frac{k-k_\pm}{\varrho}\right)\right),
		\qquad
		\chi_\varrho=1-\eta_\varrho,
		\qquad
		\mathcal G=\frac{\eta_\varrho}{\mathrm{i}\,\dbar_k\Phi}.
	\end{equation}
	Here $\dbar_k\Phi=3\tau\bar k^2-\bar x$, so that
	\begin{equation}
		\label{eq:5.5}
		\dbar_k\mathrm{e}^{\pm\mathrm{i}\Phi}=\pm\mathrm{i}\left(3\tau\bar k^2-\bar x\right)\mathrm{e}^{\pm\mathrm{i}\Phi},
		\qquad
		\abs{\dbar_k\Phi(k)}=3\tau\abs{k-k_+}\abs{k-k_-}.
	\end{equation}
	The quotient $\mathcal G$ extends smoothly by zero near $k_\pm$, so $\mathrm{i}\,\dbar_k\Phi\,\mathcal G=\eta_\varrho$ everywhere.
	
	\begin{lemma}
		\label{lem:5.1}
		Let $\tau\ge1$ and $x\in\C$. The constants below depend only on $\spectralp$ and $\chi_0$.
		\begin{enumerate}[label=(\roman*),leftmargin=2em]
			\item $\varrho\le\tau^{-1/3}\le1$ and $\frac12\le\tau\varrho^2\beta\le1$.
			\item $\chi_\varrho$ is supported in the union of the discs of radius $2\varrho$ centred
			at $k_\pm$, $\norm{\chi_\varrho}_s\le(8\pi\varrho^2)^{1/s}$ for $1\le s<\infty$, and
			$\min\{1,\abs{k}\}\le\min\{1,2\beta\}$ on $\supp\chi_\varrho$.
			\item With $d(k)=\min_\pm\abs{k-k_\pm}$ and $d_*(k)=\max\{r_+,d(k)\}$, every
			$k\in\supp\eta_\varrho$ satisfies $d(k)\ge\varrho$, $d_*(k)\ge\beta/2$, and
			\begin{equation}
				\label{eq:5.6}
				\abs{\mathcal G(k)}\le\frac{1}{3\tau\,d(k)d_*(k)},
				\qquad
				\abs{\nabla\mathcal G(k)}\le\frac{C}{\tau\,d(k)^2d_*(k)} .
			\end{equation}
			In particular $\norm{\mathcal G}_\infty\le2\varrho$ and $\norm{\nabla \mathcal G}_2\le C\varrho$.
			\item $\norm{\mathcal G}_{\spectralp}+\norm{\nabla\mathcal G}_{p_*}\le C\varrho^{1+2/\spectralp}$,
			$\norm{\mathcal G}_{p_*}\le C\varrho^{1+2/\spectralp}\beta$, and
			\[
			\norm{\min\{1,\abs{k}\}\mathcal G}_{\spectralp}+\norm{\min\{1,\abs{k}\}\,\nabla \mathcal G}_{p_*}\le C\varrho^{1+2/\spectralp}\min\{1,\beta\}.
			\]
		\end{enumerate}
	\end{lemma}
	
	\begin{proof}
		(i), (ii) By \eqref{eq:5.3}, $\varrho\le\tau^{-1/3}$ and
		$\tau\varrho^2\beta=(r_++\varrho)/(r_++\tau^{-1/3})\in[1/2,1]$,
		using $\varrho\ge\tau^{-1/3}/\sqrt2$ if $r_+\le\tau^{-1/3}$.
		The cutoff bounds follow from \eqref{eq:5.4} and
		$\abs{k}\le r_++2\varrho$ on $\supp\chi_\varrho$.
		
		(iii), (iv) By reflection in the origin it suffices to work on the half-plane
		$\{\abs{k-k_+}\le\abs{k-k_-}\}$, where $d(k)=\abs{k-k_+}$. On its intersection with
		$\supp\eta_\varrho$ we have $d\ge\varrho$, and since
		$\abs{k-k_+}+\abs{k-k_-}\ge2r_+$ we obtain
		\[
		\abs{k-k_-}\ge d_*=\max\{r_+,d\}\ge\tfrac12\beta,\qquad \abs{k}\le r_++d\le2d_* .
		\]
		On this set $\nabla\eta_\varrho$ is supported where $d\asymp\varrho$, so
		$\abs{\nabla\eta_\varrho}\lesssim d^{-1}$. As $\abs{\nabla\dbar_k\Phi}\lesssim\tau d_*$,
		\eqref{eq:5.5} and the quotient rule give \eqref{eq:5.6}.
		In particular $\norm{\mathcal G}_\infty\le2/(3\tau\varrho\beta)\le\frac43\varrho\le2\varrho$ by (i).
		
		For $js>2$, polar integration about the nearer stationary point gives
		$\norm{d^{-j}}_{L^s(d\ge\varrho)}\lesssim\varrho^{2/s-j}$.
		With $d_*\ge\beta/2$ and $(\tau\beta)^{-1}\le2\varrho^2$,
		\eqref{eq:5.6} yields
		\[
		\norm{\nabla\mathcal G}_s\lesssim\varrho^{2/s}
		\quad(s=2,p_*),\qquad
		\norm{\mathcal G}_{\spectralp}\lesssim\varrho^{1+2/\spectralp}.
		\]
		The weighted bounds gain $\min\{1,\beta\}$ since
		$\min\{1,\abs{k}\}/d_*\lesssim\min\{1,\beta^{-1}\}$.
		Using $d_*\ge d$ instead gives
		$\norm{\mathcal G}_{p_*}\lesssim\tau^{-1}\varrho^{2/p_*-2}
		\lesssim\beta\varrho^{1+2/\spectralp}$.
	\end{proof}
	
	For $a\in L^{p_*}(\C)$ we write
	\begin{equation}
		\label{eq:5.7}
		\mathcal C_\pm[a]=P_k\left[\mathrm{e}^{\pm\mathrm{i}\Phi}a\right]
	\end{equation}
	for the oscillatory Cauchy transforms of $a$. Thus $T1=\mathcal C_+[\bs_0]$.
	For pointwise values of amplitudes with weak gradient in $L^\infty$ we use
	their locally Lipschitz representatives. If $a(0)=0$, put
	\begin{equation}
		\label{eq:5.8}
		\mathcal N(a)=\sup_{k\neq0}\frac{\abs{a(k)}}{\min\{1,\abs{k}\}}+\norm{\nabla a}_\infty+\norm{\nabla a}_2.
	\end{equation}
	
	For a locally integrable
	amplitude $a$, suppose that $F=\mathrm{e}^{\pm\mathrm{i}\Phi}\mathcal G a$ belongs to
	$L^{\spectralp}$ and that $\dbar_k F$ and $\eta_\varrho a$ belong to $L^{p_*}$.
	By \eqref{eq:5.5}, the weak product rule and \ref{P3},
	\begin{equation}
		\label{eq:5.9}
		P_k[\mathrm{e}^{\pm\mathrm{i}\Phi}\eta_\varrho a]
		=\pm F\mp P_k[\mathrm{e}^{\pm\mathrm{i}\Phi}\dbar_k(\mathcal G a)].
	\end{equation}
	
	\begin{lemma}
		\label{lem:5.2}
		Let $a\in L^{p_*}(\C)$ with $a(0)=0$ and $\mathcal N(a)<\infty$,
		where $\nabla a$ in \eqref{eq:5.8} is the weak gradient. Then, for $\tau\ge1$ and $x\in\C$,
		\begin{equation}
			\label{eq:5.10}
			\norm{\mathcal C_\pm[a]}_{\spectralp}\le C\,\mathcal N(a)\,\varrho^{1+2/\spectralp}\min\{1,\beta\},
		\end{equation}
		where $C$ depends only on $\spectralp$ and $\chi_0$.
	\end{lemma}
	
	\begin{proof}
		Put $M=\mathcal N(a)\varrho^{1+2/\spectralp}\min\{1,\beta\}$.
		By Lemma~\ref{lem:5.1}(ii),(iv), $\abs{a}\le\mathcal N(a)\min\{1,\abs{k}\}$
		and $2/p_*=1+2/\spectralp$ imply
		\[
		\norm{\chi_\varrho a}_{p_*}+\norm{\mathcal G a}_{\spectralp}
		+\norm{a\,\dbar_k\mathcal G}_{p_*}\lesssim M.
		\]
		For the remaining derivative, H\"older's inequality gives
		\[
		\norm{\mathcal G\,\dbar_ka}_{p_*}
		\le\min\bigl\{\norm{\mathcal G}_{p_*}\norm{\nabla a}_\infty,\,
		\norm{\mathcal G}_{\spectralp}\norm{\nabla a}_2\bigr\}
		\lesssim\mathcal N(a)\,\varrho^{1+2/\spectralp}\min\{1,\beta\}
		\]
		by Lemma~\ref{lem:5.1}(iv). These bounds justify \eqref{eq:5.9}
		with amplitude $a$ and yield \eqref{eq:5.10} by \ref{P1}.
	\end{proof}
	
	For $a\in L^{p_*}\cap L^\infty$ with $\nabla a\in L^2$ the same proof,
	omitting the weight and using $\norm{\mathcal G}_{\spectralp}\norm{\nabla a}_2$,
	gives $\norm{\mathcal C_\pm[a]}_{\spectralp}
	\lesssim(\norm{a}_\infty+\norm{\nabla a}_2)\varrho^{1+2/\spectralp}$.
	The gain in \eqref{eq:5.10} is of order $\tau^{-1/3}$ for bounded $w$.
	
	\begin{lemma}
		\label{lem:5.3}
		Let $\tau\ge1$, $x\in\C$ and $K_0=\norm{\bs_0}_\infty+\norm{\bs_0}_2+\norm{\nabla\bs_0}_2$.
		\begin{enumerate}[label=(\roman*),leftmargin=2em]
			\item If $f\in L^{\spectralp}$, then $Tf\in W^{1,\spectralp}$,
			$\dbar_kTf=\mathrm{e}^{\mathrm{i}\Phi}\bs_0\bar f$, and
			$\norm{Tf}_{\spectralp}+\norm{\partial_kTf}_{\spectralp}\le CK_0\norm{f}_{\spectralp}$.
			\item If $h\in W^{1,\spectralp}$, then $\norm{Th}_{\spectralp}\le CK_0\,\varrho\left(\norm{h}_{\spectralp}+\norm{\partial_kh}_{\spectralp}\right)$.
			\item If $f\in L^{\spectralp}$, then $\norm{T^2f}_{\spectralp}\le CK_0^2\,\varrho\norm{f}_{\spectralp}$.
		\end{enumerate}
		Here $C$ depends only on $\spectralp$ and $\chi_0$.
	\end{lemma}
	
	\begin{proof}
		(i) By H\"older's inequality, $\norm{\bs_0\bar f}_{p_*}\le\norm{\bs_0}_2\norm{f}_{\spectralp}$ and
		$\norm{\bs_0\bar f}_{\spectralp}\le\norm{\bs_0}_\infty\norm{f}_{\spectralp}$, so (i) follows from \ref{P1} and \ref{P2}.
		
		(ii) As in the proof of Lemma~\ref{lem:5.2}, we split
		$\bs_0\bar h=\chi_\varrho\bs_0\bar h+\eta_\varrho\bs_0\bar h$. By \ref{P1} and Lemma~\ref{lem:5.1}(ii),
		\[
		\norm{P_k[\mathrm{e}^{\mathrm{i}\Phi}\chi_\varrho\bs_0\bar h]}_{\spectralp}\le C\norm{\chi_\varrho}_2\norm{\bs_0}_\infty\norm{h}_{\spectralp}
		\le C\varrho\norm{\bs_0}_\infty\norm{h}_{\spectralp} .
		\]
		Apply \eqref{eq:5.9} with amplitude $\bs_0\bar h$ and the positive sign.
		Here $F\in L^{\spectralp}$, and the product rule with
		$\dbar_k\bar h=\overline{\partial_kh}$ gives $\dbar_k F\in L^{p_*}$ by
		H\"older's inequality. For the complementary term, applying \ref{P1}
		and H\"older's inequality after integration by
		parts gives
		\[
		\begin{aligned}
			\norm{P_k[\mathrm{e}^{\mathrm{i}\Phi}
				\eta_\varrho\bs_0\bar h]}_{\spectralp}\le&
			\norm{\mathcal G}_\infty
			\norm{\bs_0}_\infty\norm{h}_{\spectralp}
			+C\left(
			\norm{\nabla\mathcal G}_2\norm{\bs_0}_\infty
			+\norm{\mathcal G}_\infty\norm{\nabla\bs_0}_2
			\right)\norm{h}_{\spectralp}
			\\&+C\norm{\mathcal G}_\infty
			\norm{\bs_0}_2\norm{\partial_kh}_{\spectralp}.
		\end{aligned}
		\]
		Part~(ii) now follows from
		Lemma~\ref{lem:5.1}(iii).
		
		(iii) By (i), $h=Tf$ satisfies the hypothesis of (ii) with
		$\norm{h}_{\spectralp}+\norm{\partial_kh}_{\spectralp}\le CK_0\norm{f}_{\spectralp}$.
	\end{proof}
	
	As in the DS~II problem \cite{Perry2016}, we invert $I-T^2$
	by a Neumann series. Since $\varrho\le\tau^{-1/3}$, Lemma~\ref{lem:5.3}(iii)
	gives a threshold $\tau_*=\tau_*(\spectralp,q_0,\chi_0)\ge1$ such that
	\begin{equation}
		\label{eq:5.11}
		\norm{T_{x,\tau}^2}_{\mathcal B(L^{\spectralp})}\le\tfrac12,
		\qquad
		\norm{(I-T_{x,\tau}^2)^{-1}}_{\mathcal B(L^{\spectralp})}\le2,
		\qquad
		x\in\C,\ \tau\ge \tau_* .
	\end{equation}

	\subsection{Miura reconstruction and the case
		of vanishing dipole moment}
	\label{subsec:5.2}
	
	The next two results apply to either spectral type once \eqref{eq:5.11}
	holds. Under $\Hyp_5$, the proof of Proposition~\ref{prop:2.15} gives
	$\bs_0,\abs{k}^5\bs_0\in L^2$, so $\abs{k}^j\bs_0\in L^1\cap L^2$
	for $j=0,1$ by H\"older's inequality on $\abs{k}\le1$ and its
	complement. In particular these functions belong to
	$L^{p_*}\cap L^{\spectralp'}$, and \ref{P1} gives
	$\norm{T}_{\mathcal B(L^{\spectralp})}\lesssim\norm{\bs_0}_2$.
	Since $T1=\mathcal C_+[\bs_0]\in L^{\spectralp}$, we extend $T$ to
	$\C+L^{\spectralp}$ by $T(c+f)=\bar c\,T1+Tf$.
	Write
	\[
	J_+=\norm{\mathcal C_+[\bs_0]}_{\spectralp}
	+\norm{\mathcal C_+[\bt_0]}_{\spectralp},\qquad
	J_-=\norm{\mathcal C_-[\bar\bs_0]}_{\spectralp}
	+\norm{\mathcal C_-[\bar\bt_0]}_{\spectralp}.
	\]
	
	\begin{proposition}
		\label{prop:5.4}
		Assume $\Hyp_5$ and \eqref{eq:5.11} for some $2<\spectralp<\infty$.
		For $\tau\ge\tau_*$ and $x\in\C$, define
		\begin{equation}
			\label{eq:5.12}
			\nu_2=(I-T^2)^{-1}T1,
			\qquad
			\nu_1=1+T\nu_2.
		\end{equation}
		\begin{enumerate}[label=(\roman*),leftmargin=2em]
			\item $\nu_2=T\nu_1$, and $\mu=\nu_1+\nu_2$.
			\item The maps $x\mapsto\nu_1(x,\cdotarg)-1$ and $x\mapsto\nu_2(x,\cdotarg)$ are of
			class $C^1$ from $\R^2$ to $L^{\spectralp}$. The functions $X=\partial_x\nu_1$ and
			$Y=\dbar_x\nu_2$ satisfy
			\begin{equation}
				\label{eq:5.13}
				X=F_X+TY,
				\qquad
				Y=F_Y+TX,
			\end{equation}
			where $F_X=P_k\left[-\mathrm{i}k\,\mathrm{e}^{\mathrm{i}\Phi}\bs_0\bar\nu_2\right]$ and
			$F_Y=P_k\left[-\mathrm{i}\bar k\,\mathrm{e}^{\mathrm{i}\Phi}\bs_0\bar\nu_1\right]$.
			\item Uniformly for $\tau\ge\tau_*$ and $x\in\C$,
			\[
			\norm{\nu_2}_{\spectralp}+\norm{\nu_1-1}_{\spectralp}
			+\norm{X}_{\spectralp}+\norm{Y}_{\spectralp}
			\lesssim_{\spectralp,q_0} J_+ .
			\]
		\end{enumerate}
	\end{proposition}
	
	\begin{proof}
		(i) By \eqref{eq:5.11}, $\nu_1-1$ and $\nu_2$ sum the even and odd
		terms of $\sum_{n\ge1}T^n1$ in $L^{\spectralp}$.
		Thus $\nu_2=T\nu_1$ and $\nu_1+\nu_2$ solves \eqref{eq:2.8}.
		Uniqueness in Proposition~\ref{prop:2.15}(i) gives the claim.
		
		(ii) Since $\bs_0,k\bs_0\in L^2\cap L^{p_*}$,
		dominated convergence and \ref{P1} give $C^1$ dependence on $x$ for
		$T$ in the real operator norm and for $T1$ in $L^{\spectralp}$.
		Smoothness of inversion in \eqref{eq:5.12} gives the same regularity
		for $\nu_1-1,\nu_2$. Differentiating $\nu_1=1+T\nu_2$ and $\nu_2=T\nu_1$
		with $\partial_x\bar f=\overline{\dbar_x f}$ gives \eqref{eq:5.13}.
		
		(iii) By \eqref{eq:5.11}--\eqref{eq:5.12},
		$\norm{\nu_1-1}_{\spectralp}\lesssim\norm{\nu_2}_{\spectralp}\le2J_+$.
		Splitting $\nu_1=1+(\nu_1-1)$ in $F_Y$ and using
		$\pi\bar k\bs_0=\bt_0$, we obtain by \ref{P1}
		\[
		\norm{F_X}_{\spectralp}+\norm{F_Y}_{\spectralp}
		\lesssim J_++\norm{k\bs_0}_2
		\left(\norm{\nu_2}_{\spectralp}+\norm{\nu_1-1}_{\spectralp}\right)
		\lesssim J_+ .
		\]
		Apply \eqref{eq:5.11} to $(I-T^2)X=F_X+TF_Y$ and
		$(I-T^2)Y=F_Y+TF_X$.
	\end{proof}
	
	\begin{lemma}
		\label{lem:5.5}
		Under the hypotheses of Proposition~\ref{prop:5.4}, put
		\begin{equation}
			\label{eq:5.14}
			U(x,\tau)=\frac1\pi\int_{\C}\mathrm{e}^{\mathrm{i}\Phi}\bs_0\,\bar\nu_1\dm,
			\qquad
			V(x,\tau)=\frac1\pi\int_{\C}\mathrm{e}^{\mathrm{i}\Phi}\bs_0\,\bar\nu_2\dm .
		\end{equation}
		Then $U$ and $V$ are continuously differentiable in $x$, and
		\begin{align}
			\dbar_x\nu_1&=-\mathrm{i}\,\bar U\,\nu_2,
			&
			\partial_x\nu_2+\mathrm{i}k\,\nu_2&=\mathrm{i}\,U\,\nu_1,
			\label{eq:5.15}\\
			\dbar_xV&=-\mathrm{i}\abs{U}^2,
			&
			q&=\mathrm{i}\,\dbar_xU+\abs{U}^2 .
			\label{eq:5.16}
		\end{align}
		In particular $\mathrm{i}\,\dbar_xU$ is real-valued, and $\tilde u=-2\mathrm{i}\,\bar U$
		satisfies $\partial_x\tilde u=\overline{\partial_x\tilde u}$ and
		$4q=\Mmap(\tilde u)=2\partial_x\tilde u+\abs{\tilde u}^2$.
		The second equation in \eqref{eq:5.15} holds in $L^{\spectralp}+\C$.
		The identities \eqref{eq:5.18a}--\eqref{eq:5.18b} below hold under
		the same hypotheses.
		If, in addition, $\jap{k}\bs_0\in L^{\spectralp/(\spectralp-2)}$, then
		\[
		\left|q-q_{\mathrm{lin}}-\abs{U_1}^2\right|
		\lesssim_{\spectralp,q_0} J_+J_- .
		\]
	\end{lemma}
	
	\begin{proof}
		\emph{The spatial system.} Since $\bs_0,k\bs_0\in L^1\cap L^{\spectralp'}$, the map
		$x\mapsto\mathrm{e}^{\mathrm{i}\Phi}\bs_0$ is $C^1$ into this intersection
		by dominated convergence. Proposition~\ref{prop:5.4}(ii) therefore
		justifies differentiation in \eqref{eq:5.14}.
		
		Let $g=\mathrm{e}^{\mathrm{i}\Phi}\bs_0\bar\nu_1$, so that $\nu_2=P_kg$ and $U=\frac1\pi\int g\dm$.
		Since $g\in L^1$ and $\zeta g\in L^{p_*}$,
		\begin{equation}
			\label{eq:5.17}
			P_k[\zeta g](k)=\frac1\pi\int_{\C}\frac{(\zeta-k+k)\,g(\zeta)}{k-\zeta}\dm(\zeta)=k\,\nu_2(k)-U .
		\end{equation}
		In particular $k\nu_2\in L^{\spectralp}+\C$.
		Differentiating $\nu_1=1+T\nu_2$ and $\nu_2=T\nu_1$ as in Proposition~\ref{prop:5.4}(ii) gives
		\[
		\begin{aligned}
			\dbar_x\nu_1&=T\big((\partial_x+\mathrm{i}k)\nu_2\big),\\
			(\partial_x+\mathrm{i}k)\nu_2&=\mathrm{i}U+T(\dbar_x\nu_1).
		\end{aligned}
		\]
		Here we used antilinearity and \eqref{eq:5.17}. Set
		\[
		E_1=\dbar_x\nu_1+\mathrm{i}\bar U\nu_2,\qquad
		E_2=(\partial_x+\mathrm{i}k)\nu_2-\mathrm{i}U\nu_1 .
		\]
		Both lie in $L^{\spectralp}$, since $E_2=T(\dbar_x\nu_1)-\mathrm{i}U(\nu_1-1)$.
		Antilinearity, $T\nu_1=\nu_2$ and $T\nu_2=\nu_1-1$ give $E_1=TE_2$ and $E_2=TE_1$.
		By \eqref{eq:5.11}, $(I-T^2)E_1=0$ implies $E_1=E_2=0$, proving \eqref{eq:5.15}.
		
		Differentiating $V$ under the integral sign and using
		$\dbar_x\mathrm{e}^{\mathrm{i}\Phi}=-\mathrm{i}\bar k\,\mathrm{e}^{\mathrm{i}\Phi}$ and \eqref{eq:5.15},
		\[
		\dbar_xV=\frac1\pi\int_{\C}\mathrm{e}^{\mathrm{i}\Phi}\bs_0
		\left(-\mathrm{i}\bar k\,\bar\nu_2+\overline{\partial_x\nu_2}\right)\dm
		=\frac1\pi\int_{\C}\mathrm{e}^{\mathrm{i}\Phi}\bs_0\,\overline{\mathrm{i}U\nu_1}\dm=-\mathrm{i}\,\bar U\,U .
		\]
		By \eqref{eq:2.35}, $q=\mathrm{i}\dbar_x(U+V)$, proving \eqref{eq:5.16}.
		Reality of $q$ implies $\partial_x\tilde u=2\mathrm{i}\dbar_x U\in\R$,
		hence $\Mmap(\tilde u)=4q$.
		
		\emph{Transposition.}
		Differentiate $U$ in \eqref{eq:5.16} using $\bar k\bs_0=\bt_0/\pi$
		and $\dbar_x\bar\nu_1=\bar X$. Then
		\begin{subequations}\label{eq:5.18}
			\begin{equation}\label{eq:5.18a}
				q-q_{\mathrm{lin}}=I_1+I_2+\abs{U}^2,
				\qquad
				I_1=\frac1{\pi^2}\int_{\C}\mathrm{e}^{\mathrm{i}\Phi}\bt_0\,\overline{(\nu_1-1)}\dm,
				\qquad
				I_2=\frac{\mathrm{i}}\pi\int_{\C}\mathrm{e}^{\mathrm{i}\Phi}\bs_0\bar X\dm .
			\end{equation}	
			By \eqref{eq:5.12}--\eqref{eq:5.13} and \ref{P2}, the derivatives
			$\dbar_k X=\mathrm{e}^{\mathrm{i}\Phi}\bs_0(\bar Y-\mathrm{i}k\bar\nu_2)$
			and $\dbar_k(\nu_1-1)=\mathrm{e}^{\mathrm{i}\Phi}\bs_0\bar\nu_2$
			belong to $L^{p_*}$. Since $\bt_0,\bs_0\in L^{\spectralp'}$,
			\ref{P3}--\ref{P4} yield
			\begin{equation}\label{eq:5.18b}
				\begin{aligned}
					I_1&=-\frac1{\pi^2}\int_{\C}\mathrm{e}^{-\mathrm{i}\Phi}\,\bar\bs_0\,\nu_2\,\overline{\mathcal C_-[\bar\bt_0]}\dm,\\
					I_2&=-\frac{\mathrm{i}}\pi\int_{\C}\mathrm{e}^{-\mathrm{i}\Phi}\left(\mathrm{i}\bar k\,\bar\bs_0\,\nu_2+\bar\bs_0\,Y\right)
					\overline{\mathcal C_-[\bar\bs_0]}\dm,\\
					U-U_1&=\frac1\pi\int_{\C}\mathrm{e}^{\mathrm{i}\Phi}\bs_0\,\overline{(\nu_1-1)}\dm
					=-\frac1\pi\int_{\C}\mathrm{e}^{-\mathrm{i}\Phi}\,\bar\bs_0\,\nu_2\,\overline{\mathcal C_-[\bar\bs_0]}\dm .
				\end{aligned}
			\end{equation}
		\end{subequations}
		
		Under the additional integrability assumption, H\"older's inequality
		with exponents $\spectralp/(\spectralp-2),\spectralp,\spectralp$
		and Proposition~\ref{prop:5.4}(iii) give
		\[
		\abs{I_1}+\abs{I_2}+\abs{U-U_1}
		\lesssim \norm{\jap{k}\bs_0}_{\spectralp/(\spectralp-2)}
		(\norm{\nu_2}_{\spectralp}+\norm{Y}_{\spectralp})J_-
		\lesssim J_+J_- .
		\]
		Since $U_1$ and $J_\pm$ are uniformly bounded by $\bs_0\in L^1$
		and \ref{P1}, respectively, $U$ is bounded as well. The estimate follows
		from \eqref{eq:5.18a} and
		$\big|\abs{U}^2-\abs{U_1}^2\big|\le(\abs{U}+\abs{U_1})\abs{U-U_1}$.
	\end{proof}
	
	We now impose the standing assumptions of Section~\ref{sec:5}, in particular $M_{1,0}=0$.
	
	\begin{theorem}
		\label{thm:5.6}
		Under the standing assumptions of this section, for every $0<\varepsilon<1$ there are
		$C>0$ and $\tau_0\ge1$, depending only on $\varepsilon,q_0,\chi_0$, such that
		\begin{equation}
			\label{eq:5.19}
			\abs{q(x,\tau)-q_{\mathrm{lin}}(x,\tau)}\le C\,\tau^{-2+\varepsilon},
			\qquad x\in\C,\ \tau\ge\tau_0 .
		\end{equation}
		Also $\abs{U_1(x,\tau)}\le C\tau^{-1}$ for $x\in\C$ and $\tau\ge1$.
		For $\spectralp\in(2,\infty)$, $x\in\C$ and $\tau\ge\tau_*$, with $\tau_*$ as in \eqref{eq:5.11},
		\begin{equation}
			\label{eq:5.20}
			\abs{q(x,\tau)-q_{\mathrm{lin}}(x,\tau)}
			\le\abs{U_1(x,\tau)}^2+C\varrho^{2+4/\spectralp}\min\{1,\beta\}^2
			\le\abs{U_1(x,\tau)}^2+C\tau^{-1-2/\spectralp},
		\end{equation}
		with $\varrho$ and $\beta$ as in \eqref{eq:5.3}. Here the constant may also depend on $\spectralp$.
	\end{theorem}
	
	\begin{proof}
		By Corollary~\ref{cor:3.4}, $\bs_0\in\Sigma_6(\abs{k})$ gives
		$\abs{U_1}=\pi\abs{\mathcal L_\tau[\bs_0]}\lesssim\tau^{-1}$.
		Both $\bs_0$ and $\bt_0$ vanish at zero and have finite $\mathcal N$
		norm, so Lemma~\ref{lem:5.2} yields
		$J_++J_-\lesssim\varrho^{1+2/\spectralp}\min\{1,\beta\}$.
		Since $\jap{k}\bs_0\in L^{\spectralp/(\spectralp-2)}$,
		Lemma~\ref{lem:5.5} gives the first bound in \eqref{eq:5.20}.
		
		By Lemma~\ref{lem:5.1}(i), $\varrho^2\le(\tau\beta)^{-1}$, hence
		\[
		\varrho^{2+4/\spectralp}\min\{1,\beta\}^2\le\tau^{-1-2/\spectralp}\,\beta^{-1-2/\spectralp}\min\{1,\beta\}^2\le\tau^{-1-2/\spectralp},
		\]
		giving the second bound. Taking $\spectralp=2/(1-\varepsilon)$
		yields \eqref{eq:5.19} since $1+2/\spectralp=2-\varepsilon$.
	\end{proof}
	
	\begin{remark}
		\label{rem:5.7}
		In the Neumann series we count degrees under the real rescaling
		$\bs_0\mapsto h\bs_0$. By \eqref{eq:5.12} and \eqref{eq:5.14},
		$\nu_1-1$ starts at degree two and $U-U_1$ at degree three.
		Thus the quadratic term in $q-q_{\mathrm{lin}}$ is $\abs{U_1}^2$
		by \eqref{eq:5.16}. For bounded $w$, it is $O(\tau^{-2})$, while
		\eqref{eq:5.20} bounds the full correction by
		$O(\tau^{-2}+\tau^{-(4+4/\spectralp)/3})$.
		
		For large velocities the same theorem gives a spatially decaying
		remainder in \eqref{eq:1.8},
		\[
		E=O\!\left((\tau X)^{-1+\varepsilon/2}\right),
		\qquad X=\abs{x}\ge3\tau,\quad 0<\varepsilon<1 .
		\]
		Indeed, with $r=\abs{k_+}$, \eqref{eq:3.8} for $\bs_0\in\Sigma_6(1)$
		gives $\abs{U_1}\lesssim(\tau r)^{-1}+X^{-2}\lesssim(\tau X)^{-1/2}$.
		Use $\varrho\le(\tau r)^{-1/2}$ in \eqref{eq:5.20} with
		$\spectralp=2/(1-\varepsilon)$ and add the linear error
		$O(X^{-2}+X^{-4})$ from \eqref{eq:3.17} with $m=2$, $\sigma=0$.
	\end{remark}

	\subsection{Angular singularity and
		$L^\infty$-norm asymptotics}
	\label{subsec:5.3}
	
	Retain the criticality and regularity assumptions of Section~\ref{sec:5},
	now allowing $M_{1,0}\ne0$. In that case Proposition~\ref{prop:B.11}(i) gives
	\begin{equation}
		\label{eq:5.21}
		\bs_0(k)=\frac{\mathrm{i}}{\pi}\left(M_{1,0}\frac{k}{\bar k}+\overline{M_{1,0}}\right)+O(\abs{k}^{1-\varepsilon}), 
		\qquad \text{as }k\to0 ,
	\end{equation}
	so $\bs_0$ is bounded with no limit at zero. The angular derivative of
	$k/\bar k$ and the symbol bound on the remainder give
	$\abs{\nabla\bs_0(k)}\asymp\abs{k}^{-1}$ near zero. Thus
	$\nabla\bs_0\notin L^2_{\mathrm{loc}}$, precluding direct use of
	Lemmas~\ref{lem:5.2} and~\ref{lem:5.3}. We use $\delta=\tau^{-1/3}\ge\varrho$.
	
	\begin{lemma}
		\label{lem:5.8}
		Let $a\in C^1(\C\setminus\{0\})\cap L^\infty\cap L^2\cap L^{p_*}$, and suppose that
		$\abs{\nabla a(k)}\le A\abs{k}^{-1}$ for $0<\abs{k}\le1$ and $\nabla a\in L^2(\{\abs{k}\ge1\})$. Put
		$K(a)=\norm{a}_\infty+\norm{a}_2+\norm{a}_{p_*}+A+\norm{\nabla a}_{L^2(\abs{k}\ge1)}$ and
		$T_af=P_k[\mathrm{e}^{\mathrm{i}\Phi}a\bar f]$. Then, for $\tau\ge1$ and $x\in\C$,
		\begin{enumerate}[label=(\roman*),leftmargin=2em]
			\item $\norm{\mathcal C_\pm[a]}_{\spectralp}\le C\,K(a)\,\delta^{1+2/\spectralp}(1+\log\tau)^{1/2}$.
			\item $\norm{T_a^2f}_{\spectralp}\le C\,K(a)^2\,\delta\,(1+\log\tau)^{1/2}\norm{f}_{\spectralp}$ for $f\in L^{\spectralp}$,
		\end{enumerate}
		where $C$ depends only on $\spectralp$ and $\chi_0$.
	\end{lemma}
	
	\begin{proof}
		Boundedness of $a$ makes the boundary term on $\abs{k}=r$ vanish as $r\downarrow0$.
		Thus its classical gradient on the punctured plane is its weak gradient, locally in $L^s$ for $1\le s<2$.
		Polar integration gives
		\begin{equation}
			\label{eq:5.22}
			\norm{\abs{k}^{-1}}_{L^{p_*}(\abs{k}\le\delta)}\le C\delta^{2/\spectralp},
			\qquad
			\norm{\nabla a}_{L^2(\abs{k}>\delta)}\lesssim K(a)(1+\log\tau)^{1/2},
		\end{equation}
		since $2/p_*-1=2/\spectralp$ and $\log(1/\delta)=\frac13\log\tau$.
		
		(i) As in Lemma~\ref{lem:5.2}, split using the stationary cutoffs.
		Lemma~\ref{lem:5.1}(ii),(iv) gives
		\[
		\norm{\chi_\varrho a}_{p_*}+\norm{\mathcal G a}_{\spectralp}
		+\norm{a\,\dbar_k\mathcal G}_{p_*}
		\lesssim\norm{a}_\infty\varrho^{1+2/\spectralp}.
		\]
		For $\mathcal G\,\dbar_k a$ split at $\abs{k}=\delta$. By \eqref{eq:5.22},
	\[\norm{\mathcal G\,\dbar_ka}_{L^{p_*}(\abs{k}\le\delta)}\le\norm{\mathcal G}_\infty A\,C\delta^{2/\spectralp}\le CA\delta^{1+2/\spectralp},\] and, by
		H\"older's inequality with $1/p_*=1/\spectralp+1/2$,
		\[\norm{\mathcal G\,\dbar_ka}_{L^{p_*}(\abs{k}>\delta)}\le\norm{\mathcal G}_{\spectralp}\norm{\nabla a}_{L^2(\abs{k}>\delta)}\le
		CK(a)\delta^{1+2/\spectralp}(1+\log\tau)^{1/2}.\] These estimates justify \eqref{eq:5.9} and give (i) by \ref{P1}.
		
		(ii) Let $h=T_af$. Since $a\in L^2\cap L^\infty$, H\"older's inequality
		gives \[\norm{a\bar f}_{p_*}+\norm{a\bar f}_{\spectralp}\le(\norm{a}_2+\norm{a}_\infty)\norm{f}_{\spectralp}.\]
		By \ref{P1}, \ref{P2} and Sobolev embedding for $\spectralp>2$,
		$\norm{h}_{W^{1,\spectralp}}+\norm{h}_\infty\lesssim_{\spectralp}K(a)\norm{f}_{\spectralp}$.
		
		Split $a\bar h$ with the same cutoff. The cutoff term is bounded by
		$C\varrho\norm{a}_\infty\norm{h}_{\spectralp}$ by \ref{P1} and Lemma~\ref{lem:5.1}(ii).
		For the remaining term, $\eta_\varrho a\bar h\in L^{p_*}$ by H\"older and
		$F=\mathrm{e}^{\mathrm{i}\Phi}\mathcal G a\bar h\in L^{\spectralp}$ since $\mathcal G a$ is bounded.
		By the weak product rule, $\norm{F}_{\spectralp}+C\norm{\dbar_k(\mathcal G a\bar h)}_{p_*}$ is bounded by
		\[
		C\varrho\bigl(\norm{a}_\infty\norm{h}_{\spectralp}+\norm{a}_2\norm{\nabla h}_{\spectralp}\bigr)
		+C\norm{\mathcal G\,\dbar_k a}_{p_*}\norm{h}_\infty,
		\]
		using $\norm{\mathcal G}_\infty+\norm{\nabla\mathcal G}_2\lesssim\varrho$ from Lemma~\ref{lem:5.1}(iii).
		In particular $\dbar_kF\in L^{p_*}$, so \eqref{eq:5.9} and \ref{P1} apply. By (i),
		the last term is $O(K(a)\delta^{1+2/\spectralp}(1+\log\tau)^{1/2}\norm{h}_\infty)$.
		Since $\varrho\le\delta\le1$, substituting the bounds for $h$ proves (ii).
	\end{proof}
	
	\begin{proposition}
		\label{prop:5.9}
		Fix integers $n\ge N\ge6$. Let $q_0$ be critical with $M_{1,0}\ne0$ and satisfy
		$\Hyp_n$ with $\rho\ge2N+1$. Let $q$ be its IST solution and fix $\spectralp\in(2,\infty)$.
		There are $C>0$ and $\tau_*\ge1$, depending only on $\spectralp,q_0,\chi_0$,
		such that for all $x\in\C$ and $\tau\ge\tau_*$,
		\[
		\abs{U_1}\le C\tau^{-2/3}\jap{\tau^{-1/3}x}^{-1/2}
		\]
		and
		\begin{equation}
			\label{eq:5.23}
			\abs{q-q_{\mathrm{lin}}}\le\abs{U_1}^2+C\,\tau^{-(2+4/\spectralp)/3}(1+\log\tau).
		\end{equation}
		Consequently, for every $\varepsilon\in(0,1)$ there is $\tau_0$ with
		$\abs{q-q_{\mathrm{lin}}}\le C_\varepsilon\tau^{-4/3+\varepsilon}$ for $x\in\C$, $\tau\ge\tau_0$.
	\end{proposition}
	
	\begin{proof}
		Proposition~\ref{prop:B.11}(i) gives
		$\abs{k}^j\abs{\nabla^j\bt_0(k)}\lesssim\abs{k}$ near zero for $j\le N$.
		Combining this with \eqref{eq:A.5} at $\sigma=3$ yields
		\[
		\abs{k}^j\abs{\nabla^j\bs_0(k)}
		\lesssim \begin{cases}
			\jap{k}^{-4},& j=0,1,\\
			\jap{k}^{-1},& 2\le j\le N .
		\end{cases}
		\]
		In particular $\bs_0\in\Sigma_6(1)$ and
		$\jap{k}\bs_0\in L^{\spectralp/(\spectralp-2)}$.
		Corollary~\ref{cor:3.4} with $a=0$ gives the bound on $U_1$.
		Lemma~\ref{lem:5.8}(ii) gives
	\[	\norm{T^2}_{\mathcal B(L^{\spectralp})}
		\lesssim K(\bs_0)^2\delta(1+\log\tau)^{1/2},\] hence
		\eqref{eq:5.11} for all sufficiently large $\tau$.
		Since $\bt_0(0)=0$ and $\mathcal N(\bt_0)<\infty$,
		Lemma~\ref{lem:5.2} for $\bt_0,\bar\bt_0$ and
		Lemma~\ref{lem:5.8}(i) for $\bs_0,\bar\bs_0$ give
		\[
		J_++J_-\lesssim\varrho^{1+2/\spectralp}
		+\delta^{1+2/\spectralp}(1+\log\tau)^{1/2}.
		\]
		Lemma~\ref{lem:5.5} and $\varrho\le\delta$ yield \eqref{eq:5.23}.
		Choose $\spectralp>2$ with $(2+4/\spectralp)/3>4/3-\varepsilon/2$
		to absorb the logarithm and use $\abs{U_1}\lesssim\delta^2$.
	\end{proof}
	
		\paragraph*{The global $L^\infty$ norm.}
	Both cases use the following observation. Fix any $\kappa_0\ne0$ such that
	$\bs_0(\kappa_0)\ne0$. For $x=3\tau\kappa^2$ we may use either root
	$\kappa$, replacing $\theta/2$ in \eqref{eq:1.8} by $\arg\kappa$.
	Indeed, $\bs_0(-\kappa)=-(\kappa/\bar\kappa)\overline{\bs_0(\kappa)}$
	by \eqref{eq:2.26}, so changing roots conjugates the expression
	inside the real part. The stationary term is
	\[
	\frac{\abs{\bs_0(\kappa)}}{3\tau}\,
	\cos\big(-4\tau\Rea(\kappa^3)-\arg\kappa+\arg\bs_0(\kappa)\big).
	\]
	Choose local $C^1$ arguments near $\kappa_0$. The gradient of $\Rea(\kappa^3)$
	has length $3\abs{\kappa}^2$, whereas the two arguments have bounded derivatives
	there. Along a segment from $\kappa_0$ in this gradient direction of length
	$C(\kappa_0)/\tau$, the phase varies by more than $2\pi$ for a suitable fixed
	$C(\kappa_0)$ and all large $\tau$. At a point on the segment the cosine is one
	and $\abs{\bs_0(\kappa)}=\abs{\bs_0(\kappa_0)}+O_{\kappa_0}(\tau^{-1})$.
	
	\begin{corollary}
		\label{cor:5.10}
		Under the hypotheses of Theorem~\ref{thm:5.6}, as $\tau\to\infty$,
		\begin{equation}
			\label{eq:5.24}
			\norm{q(\cdotarg,\tau)}_\infty
			=\frac{\norm{\bs_0}_\infty}{3\tau}+O(\tau^{-4/3}).
		\end{equation}
		For every fixed $R>0$, $\sup_{\abs{x}\le R\tau^{1/3}}\abs{q(x,\tau)}=O_R(\tau^{-4/3})$.
		For nonzero initial data the global leading amplitude is realized at $\abs{x}\asymp\tau$.
	\end{corollary}
	
	\begin{proof}
		The small-$k$ expansion in Proposition~\ref{prop:B.11}(ii) gives $\bs_0(k)=O(\abs{k})$.
		Thus $\bs_0$ extends continuously by zero at $k=0$ and tends to zero at infinity
		by \eqref{eq:A.5}. Theorem~\ref{thm:3.8} with $m=2$ and spectral
		decay exponent zero, together with
		Theorem~\ref{thm:5.6} with $\varepsilon=1/3$, gives the stated bound
		for $\abs{x}\le R\tau^{1/3}$. For $\abs{x}\ge3\tau^{1/3}$ they give the stationary-phase term
		in \eqref{eq:1.8} with an error bounded by
		$C((\tau\abs{x})^{-1}+\abs{x}^{-4}+\tau^{-5/3})\le C'\tau^{-4/3}$.
		These two estimates yield the upper bound in \eqref{eq:5.24}.
		
		If $\bs_0\equiv0$, the IST reconstruction formula gives $q\equiv0$.
		Otherwise $\abs{\bs_0}$ attains its maximum at some $\kappa_0\ne0$.
		The preceding phase choice gives a point with $\abs{x}\asymp\tau$
		where the stationary term is $\norm{\bs_0}_\infty/(3\tau)+O(\tau^{-2})$.
		The error there is $O(\tau^{-5/3})$, proving the lower bound.
	\end{proof}
	
	\begin{proof}[Proof of Theorem~\ref{thm:1.1}]
		Take $n=N=6$ and $\sigma=3$ in \eqref{eq:A.5}, so that
		$\sigma_{\mathrm{lin}}=0$. We use Corollary~\ref{cor:3.10} with
		decay exponent zero throughout. For the pointwise expansion in (i),
		combine part (a) of that corollary with Proposition~\ref{prop:5.9},
		using $0<\varepsilon'<(1-\varepsilon)/3$ in place of $\varepsilon$ there.
		We prove the norm limit after establishing (iii).
		
		For (ii), combine Corollary~\ref{cor:3.10}(b) with Theorem~\ref{thm:5.6},
		applying the latter with parameter $0<\varepsilon'<(2-\varepsilon)/3$ in place of $\varepsilon$.
		With this choice the nonlinear error is absorbed in the remainders of
		\eqref{eq:1.6} and \eqref{eq:1.7}, uniformly in $x$.
		Corollary~\ref{cor:3.10}(b) gives the vanishing criterion, and
		Corollary~\ref{cor:5.10} gives the norm asymptotics.
		For $q_0=q_\varphi\in\Kcl$, Corollary~\ref{cor:B.13} gives
		$M_{1,0}=M_{2,0}=0$. The refinement of \eqref{eq:1.7} and the value
		at zero follow from Corollaries~\ref{cor:3.10} and~\ref{cor:3.6}
		and \eqref{eq:5.19} with $\varepsilon=1/3$. In this case
		$\tfrac13\norm{\bs_0}_\infty=\tfrac16\norm{\Rmap(2\dbar\varphi)}_\infty$
		by \eqref{eq:2.29}.
		
		For (iii), apply Theorem~\ref{thm:3.8}(ii) with decay exponent zero
		and $m=1,2$ in the respective cases. The identity
		\[\bt_0(k_+)/(\sqrt3\,\pi(\tau\abs{x})^{1/2})
		=\mathrm{e}^{-\mathrm{i}\theta/2}\bs_0(k_+)/(3\tau)\] gives the stationary term.
		Put $X=\abs{x}$ and $r=\abs{k_+}$. Since
		$(\tau X)^{1/2}\tau r^3=3^{-3/2}X^2$ and $Xr\ge3$, the linear
		remainder in \eqref{eq:3.17} is
		\[
		O(X^{-2}r^m+X^{-2-m})
		=O(X^{-2}r^m)=O(\tau^{-m/2}X^{-2+m/2}).
		\]
		Adding the nonlinear errors of Proposition~\ref{prop:5.9} and
		Theorem~\ref{thm:5.6}, respectively, proves (iii).
		
		Finally let $M_{1,0}\ne0$. By Corollary~\ref{cor:3.4} and \eqref{eq:5.21}
		both constants in $C_{\mathrm{dip}}$ are finite, using \eqref{eq:A.5} at
		infinity. The first is positive by Corollary~\ref{cor:3.10}(a). On $\abs{w}\le R$ for fixed $R\ge3$, (i) gives uniform convergence of
		$\tau q(\tau^{1/3}w,\tau)$ to $\mathcal P_{p_1}(w)$.
		On $\abs{w}\ge R$, multiplying the error in (iii) by $\tau$ gives
		$O(R^{-3/2}+\tau^{-1/3+\eta})$ with any fixed $0<\eta<1/3$.
		Consequently
		\[
		\limsup_{\tau\to\infty}\tau\norm{q(\cdotarg,\tau)}_\infty
		\le\max\left\{\sup_{\abs{w}\le R}\abs{\mathcal P_{p_1}(w)},
		\tfrac13\norm{\bs_0}_\infty+C R^{-3/2}\right\}.
		\]
		Let $R\to\infty$. For the lower limit, fixed $w$ gives the first constant.
		For any fixed $\kappa_0\ne0$ with $\bs_0(\kappa_0)\ne0$, the phase choice
		above Corollary~\ref{cor:5.10} and (iii) give the lower bound
		$\abs{\bs_0(\kappa_0)}/3$. Taking the supremum over $\kappa_0$ after the
		time limit avoids any continuity assumption at zero and yields the second constant.
	\end{proof}
	
	\paragraph*{Matching of the self-similar and ray amplitudes.}
	Let $M=M_{1,0}\ne0$ and $p_1(k)=2\mathrm{i}\Rea(Mk)$.
	For $w=3r^2\mathrm{e}^{2\mathrm{i}\vartheta}$ the stationary points
	at time one are $\pm r\mathrm{e}^{\mathrm{i}\vartheta}$. By
	\eqref{eq:3.2}, \eqref{eq:3.8} and \eqref{eq:3.10},
	\[
	\mathcal P_{p_1}(w)
	=\frac{2}{3\pi}\Rea(M\mathrm{e}^{\mathrm{i}\vartheta})
	\sin(4r^3\cos(3\vartheta))+O(r^{-3})
	\qquad \text{as }r\to\infty
	\]
	uniformly in $\vartheta$. For each $\vartheta$ with $\cos(3\vartheta)\ne0$,
	the sine has modulus one along a sequence $r\to\infty$.
	Taking the supremum over this dense set of directions and using
	\eqref{eq:5.21} gives
	\[
	\limsup_{\abs{w}\to\infty}\abs{\mathcal P_{p_1}(w)}
	=\frac{2\abs{M}}{3\pi}
	=\tfrac13\limsup_{k\to0}\abs{\bs_0(k)} .
	\]
 
	\section{Nonlinear asymptotics for subcritical data}
	\label{sec:6}
	
	The singularity $\bs_0(k)=O((\abs{k}\log(1/\abs{k}))^{-1})$ requires
	a separate estimate on $\abs{k}\lesssim\tau^{-1/3}$. We use Stein--Weiss
	there and integrate by parts away from that disc and the stationary points.
	A localized derivative norm gives $\norm{T^2}_{\mathcal B(L^4)}
	=O((\log\tau)^{-1})$. The cancellation in Lemma~\ref{lem:6.8} then
	isolates the quadratic term, and Proposition~\ref{prop:6.11} sharpens
	the error in the oscillatory region.
	
	\emph{Standing assumptions and notation.} Fix $\sigma\ge3$ and integers
	$N\ge6$, $n\ge\max\{N,\sigma+1\}$. Suppose that $q_0$ is subcritical and
	satisfies $\Hyp_n$ with $\rho\ge2N+1$. Let $\lambda$ be as in \eqref{eq:1.5}
	and set $\sigma_{\mathrm{lin}}=\min\{\sigma,n-N\}$. Corollary~\ref{cor:4.6}
	gives \ref{B1}--\ref{B3} with $\lambda,\varepsilon,\sigma_{\mathrm{lin}}$ for each
	$0<\varepsilon<1$. The stronger exponent $\sigma$ is available for
	$j=0,1$ by \eqref{eq:A.5}.
	Let $q,\mu$ be as in \eqref{eq:2.35}, \eqref{eq:2.10}. We retain
	$\Phi,q_{\mathrm{lin}},U_1$ from \eqref{eq:1.3}, the scales in
	\eqref{eq:3.1} and \eqref{eq:5.3}, and the cutoffs and kernel in \eqref{eq:5.4}.
	For $T$ and $\mathcal C_\pm$ we use \eqref{eq:5.1} and \eqref{eq:5.7}
	with the present subcritical datum. In \ref{P1}--\ref{P5} we take
	$\spectralp=4$ and $p_*=\spectralp'=4/3$ unless otherwise indicated. Set
	\begin{equation}
		\label{eq:6.1}
		\delta=\tau^{-1/3},
		\qquad
		\ell_\tau=\log\frac1\delta=\frac13\log\tau.
	\end{equation}
	Throughout this section $\tau\ge\mathrm{e}^6$, so $\ell_\tau\ge2$. We write
	$\omega=\omega_{\log,\sigma}$ as in \eqref{eq:4.8} and set
	\begin{equation}
		\label{eq:6.2}
		\Theta(r)=\frac{1}{\log(1/r)}\quad(0<r\le\mathrm{e}^{-1}),
		\qquad
		\Theta(r)=1\quad(r>\mathrm{e}^{-1}),
		\qquad
		\mathcal W_m(k)=\abs{k}^m\,\omega(k)\,\mathbf 1_{\{\abs{k}\ge\delta\}}(k),
	\end{equation}
	for $m\in\R$. In particular $\Theta(\delta)=1/\ell_\tau$. Unless otherwise indicated,
	$C=C(q_0,\sigma,\chi_0)$ in this section.

	\subsection{Logarithmic weights}
	\label{subsec:6.1}
	
	\begin{lemma}
		\label{lem:6.1}
		\begin{enumerate}[label=(\roman*),leftmargin=2em]
			\item There is a constant $C$ such that
			\begin{equation}
				\label{eq:6.3}
				\abs{\bt_0(k)}+\abs{k}\abs{\nabla\bt_0(k)}\le C\,\omega(k),
				\qquad k\neq0 .
			\end{equation}
			Consequently $\abs{a(k)}+\abs{k}\abs{\nabla a(k)}\le C\abs{k}^m\omega(k)$
			for $a=\bs_0$ with $m=-1$ and for $a=\bt_0,(k/\bar k)\bt_0$ with $m=0$,
			as well as for their complex conjugates.
			\item $\bs_0\in L^1\cap L^2$, $k\bs_0\in L^1\cap L^2$ and $\abs{k}^2\bs_0\in L^{4/3}\cap L^2$.
		\end{enumerate}
	\end{lemma}
	
	\begin{proof}
		Near zero, Proposition~\ref{prop:B.9} gives \eqref{eq:6.3} since
		$\abs{f_\natural}+\abs{k}\abs{\nabla f_\natural}+\abs{k}^{\varepsilon}
		\lesssim\omega(k)$ for sufficiently small $\abs{k}$.
		Use \eqref{eq:A.5} for $j=0,1$ at infinity and $C^1$ regularity on
		compact annuli. The product rule gives the other bounds in (i).
		For (ii), integrate $\abs{\bs_0(k)}\lesssim\abs{k}^{-1}\omega(k)$
		in polar coordinates, using $\int_0^{1/2}\rd r/(r\log^2(1/r))<\infty$
		and $\sigma\ge3$.
	\end{proof}
	
	\begin{lemma}
		\label{lem:6.2}
		\begin{enumerate}[label=(\roman*),leftmargin=2em]
			\item $\Theta$ is continuous and nondecreasing, $\omega(k)\le\Theta(\abs{k})$, and for every
			$\varepsilon>0$ there is $C_{\varepsilon}$ such that $\Theta(r)\le C_{\varepsilon}\Theta(R)(r/R)^{\varepsilon}$
			for $0<R\le r$.
			\item Let $\nu>2$ and $1\le s<\infty$. Then, for $R>0$,
			\[
			\int_{\abs{k}\ge R}\abs{k}^{-\nu}\omega(k)^s\dm(k)\le C_{\nu,s}\,R^{2-\nu}\,\Theta(R)^s,
			\qquad
			\sup_{\abs{k}\ge R}\abs{k}^{-\nu'}\omega(k)\le C_{\nu'}\,R^{-\nu'}\,\Theta(R)
			\quad(\nu'>0).
			\]
			\item Let $\varepsilon>0$. Then, for $r\ge1$ and $\tau\ge\mathrm{e}^6$,
			\begin{equation}
				\label{eq:6.4}
				\Theta(\delta r)\,r^{-\varepsilon}\log(2+r)\le\frac{C_{\varepsilon}}{\ell_\tau}.
			\end{equation}
		\end{enumerate}
	\end{lemma}
	
	\begin{proof}
		Since $\Theta(r)^{-1}=\max\{1,\log(1/r)\}$,
		$\Theta(r)/\Theta(R)\le1+\log(r/R)\lesssim_\varepsilon(r/R)^\varepsilon$
		for $0<R\le r$. This gives (i). For (ii) apply (i) with
		$\varepsilon=(\nu-2)/(2s)$ and integrate in polar coordinates,
		using exponent $\nu'$ for the supremum. For (iii) take $R=\delta$
		and exponent $\varepsilon/2$ in (i), and use $\Theta(\delta)=1/\ell_\tau$
		and boundedness of $r^{-\varepsilon/2}\log(2+r)$ on $[1,\infty)$.
	\end{proof}
	
	\begin{lemma}
		\label{lem:6.3}
		Let $\tau\ge\mathrm{e}^6$ and $x\in\C$. The following estimates hold with
		$C$ depending only on $\sigma$ and $\chi_0$.
		\begin{enumerate}[label=(\roman*),leftmargin=2em]
			\item $\norm{\chi_\varrho\mathcal W_m}_s\le C\delta^{m+2/s}/\ell_\tau$ for $m\in\{-1,0\}$ and
			$s\in\{1,\frac43,2\}$.
			\item $\norm{\mathcal G\mathcal W_m}_s\le C\delta^{m+1+2/s}/\ell_\tau$ for $m\in\{-2,-1,0\}$ and
			$s\in\{\frac43,2,4,\infty\}$, and for $(m,s)=(-2,1)$. Also $\mathcal G\mathcal W_{-1}\in L^1$.
			\item $\norm{\nabla\mathcal G\,\mathcal W_m}_s\le C\delta^{m+2/s}/\ell_\tau$ for $m\in\{-1,0\}$ and
			$s\in\{1,\frac43,2\}$.
		\end{enumerate}
	\end{lemma}
	
	\begin{proof}
		Set $\varkappa=\beta/\delta$. By Lemma~\ref{lem:5.1}(i),
		$\varrho\le\delta$ and $\tfrac12\le\tau\varrho^2\beta\le1$. Since $\tau=\delta^{-3}$,
		$\varkappa\ge\tfrac12$ and $\delta^2/(2\varkappa)\le\varrho^2\le\delta^2/\varkappa$.
		Hence $\beta/\varrho\asymp\varkappa^{3/2}$. Set $\Theta_*=\Theta(4\beta)$.
		Applying \eqref{eq:6.4} with $r=4\varkappa$ gives
		\begin{equation}
			\label{eq:6.5}
			\varkappa^{-\varepsilon}\log(2+\varkappa)\,\Theta_*\le C_{\varepsilon}/\ell_\tau,
			\qquad\varepsilon>0 .
		\end{equation}
		(i) On $\supp\chi_\varrho$, $\abs{k}\le2\beta$ and $\mathcal W_m\le\delta^m\Theta_*$.
		Since this support has area $O(\varrho^2)$, the norm is
		$O(\delta^{m+2/s}\varkappa^{-1/s}\Theta_*)$, which gives (i) by \eqref{eq:6.5}.
		
		(ii), (iii) Let $d(k)$ and $d_*(k)$ be as in Lemma~\ref{lem:5.1}(iii).
		On $\abs{k}\ge4\beta$, both distances $\abs{k-k_\pm}$ are comparable to $\abs{k}$.
		Thus \eqref{eq:5.6} gives $\abs{\mathcal G}\lesssim\tau^{-1}\abs{k}^{-2}$ and
		$\abs{\nabla\mathcal G}\lesssim\tau^{-1}\abs{k}^{-3}$. Lemma~\ref{lem:6.2}(ii) then gives
		\begin{align*}
			\norm{\mathcal G\mathcal W_m}_{L^s(\abs{k}\ge4\beta)}
			&\lesssim\delta^{m+1+2/s}\varkappa^{m-2+2/s}\Theta_*,\\
			\norm{\nabla\mathcal G\,\mathcal W_m}_{L^s(\abs{k}\ge4\beta)}
			&\lesssim\delta^{m+2/s}\varkappa^{m-3+2/s}\Theta_* .
		\end{align*}
		For finite $s$, $(2-m)s>2$ in (ii) and $(3-m)s>2$ in (iii).
		For $s=\infty$ use the supremum estimate in Lemma~\ref{lem:6.2}(ii).
		The powers of $\varkappa$ are at most $-1/2$ and $-1$, respectively,
		so \eqref{eq:6.5} applies.
		
		On $\mathcal R=\{\delta\le\abs{k}<4\beta\}$ use
		$\mathcal W_m\le\delta^m\Theta_*$ and \eqref{eq:5.6}.
		Integrating $C\varrho^2/d$ and $C\varrho^2/d^2$ about the nearer
		stationary point over $\varrho\le d\le5\beta$ gives, also for coincident points,
		\[
		\norm{\mathcal G}_{L^{4/3}(\mathcal R)}\lesssim\varrho^2\beta^{1/2},
		\qquad \norm{\nabla\mathcal G}_{L^1(\mathcal R)}\lesssim\varrho^2\log(2+\varkappa).
		\]
		Lemma~\ref{lem:5.1}(iii) also gives $\norm{\mathcal G}_\infty+\norm{\nabla\mathcal G}_2\lesssim\varrho$.
		Interpolating between $4/3$ and $\infty$ for $\mathcal G$, and between $1$ and $2$ for its gradient, gives
		\begin{align*}
			\norm{\mathcal G}_{L^s(\mathcal R)}
			&\lesssim\delta^{1+2/s}\varkappa^{-1/2} &&(4/3\le s\le\infty),\\
			\norm{\nabla\mathcal G}_{L^s(\mathcal R)}
			&\lesssim\delta^{2/s}\varkappa^{-1/s}[\log(2+\varkappa)]^{2/s-1} &&(1\le s\le2).
		\end{align*}
		Since $\mathcal W_m$ vanishes for $\abs{k}<\delta$, multiplication by $\delta^m\Theta_*$ on $\mathcal R$
		and \eqref{eq:6.5} with $\varepsilon=1/2$ complete the estimates in these ranges.
		For $(m,s)=(-2,1)$, use $\norm{\mathcal G}_\infty\lesssim\varrho$ to obtain
		\[\norm{\mathcal G\mathcal W_{-2}}_{L^1(\mathcal R)}\lesssim\varrho\Theta_*\log(4\beta/\delta)
		\lesssim\delta/\ell_\tau.\] Finally, $\mathcal G\mathcal W_{-1}$ is bounded on $\mathcal R$ and
		$O(\tau^{-1}\abs{k}^{-3})$ on $\abs{k}\ge4\beta$, hence integrable.
	\end{proof}

	\subsection{Oscillatory Cauchy transforms and the inverse \texorpdfstring{$\dbar$}{dbar}-problem}
	\label{subsec:6.2}
	
	For $h\in L^4$ we put
	\begin{equation}
		\label{eq:6.6}
		\mathfrak N(h)=\norm{h}_4+\delta\,\norm{\partial_kh}_{L^4(D_\delta)},
		\qquad
		D_\delta=\left\{k\in\C:\abs{k}>\delta/2\right\},
	\end{equation}
	where $\partial_k h$ is the distributional derivative on $D_\delta$. We set
	$\mathfrak N(h)=\infty$ if $\partial_k h\notin L^4(D_\delta)$.
	
	\begin{lemma}
		\label{lem:6.4}
		In dimension two, every $f\in L^4(\C)$ satisfies
		\[
		\norm{\int_{\C}\frac{\abs{f(\zeta)}}{\abs{\zeta}\abs{k-\zeta}}\dm(\zeta)}_{L^4_k}\le C\norm{f}_4.
		\]
		Consequently, if $\abs{a(k)}\le c_a/\abs{k}$, then $\norm{P_k[af]}_4\le Cc_a\norm{f}_4$.
	\end{lemma}
	
	\begin{proof}
		Apply the Stein--Weiss inequality \cite{SW1958} for the Riesz potential of order one to
		$\abs{f(\zeta)}/\abs{\zeta}$. Both Lebesgue exponents are $4$, and the input and output weight exponents are $1$ and
		$0$, respectively. The second bound follows by taking the absolute value of the Cauchy kernel.
	\end{proof}
	
	\begin{lemma}
		\label{lem:6.5}
		Let $m\in\{-1,0\}$, $c_a>0$, and let $a\in C^1(\C\setminus\{0\})$ satisfy
		\begin{equation}
			\label{eq:6.7}
			\abs{a(k)}+\abs{k}\abs{\nabla a(k)}\le c_a\abs{k}^m\omega(k),
			\qquad k\neq0 .
		\end{equation}
		Then $a\in L^1\cap L^2$, and for $\tau\ge\mathrm{e}^6$ and $x\in\C$ the following hold, with $C$
		depending only on $\sigma$ and $\chi_0$.
		\begin{enumerate}[label=(\roman*),leftmargin=2em]
			\item $\norm{\mathcal C_\pm[a]}_4\le C\,c_a\,\delta^{m+3/2}/\ell_\tau$. If $m=-1$, then also
			$\abs{\int_{\C}\mathrm{e}^{\pm\mathrm{i}\Phi}a\dm}\le C\,c_a\,\delta/\ell_\tau$.
			\item If $\mathfrak N(h)<\infty$, then
			\[
			\norm{P_k\left[\mathrm{e}^{\pm\mathrm{i}\Phi}a\,\bar h\right]}_4\le C\,c_a\,\delta^{m+1}\,\frac{\mathfrak N(h)}{\ell_\tau},
			\qquad
			\abs{\int_{\C}\mathrm{e}^{\pm\mathrm{i}\Phi}a\,\bar h\dm}\le C\,c_a\,\delta^{m+3/2}\,\frac{\mathfrak N(h)}{\ell_\tau}.
			\]
		\end{enumerate}
	\end{lemma}
	
	\begin{proof}
		The bounds in \eqref{eq:6.7} give $a\in L^1\cap L^2$ as in
		Lemma~\ref{lem:6.1}(ii). Split $a=a'+\tilde a$ with $a'=\chi_0(k/\delta)a$.

		\emph{The inner region.}
	 On $\supp a'\subset\{\abs{k}\le2\delta\}$ we have
		$\abs{a'}\le c_a\abs{k}^m\Theta(2\delta)\le Cc_a\abs{k}^m/\ell_\tau$, hence
		\begin{equation}
			\label{eq:6.8}
			\norm{a'}_1\le Cc_a\frac{\delta^{m+2}}{\ell_\tau},
			\qquad
			\norm{a'}_{4/3}\le Cc_a\frac{\delta^{m+3/2}}{\ell_\tau},
			\qquad
			\sup_{k\neq0}\abs{k\,a'(k)}\le Cc_a\frac{\delta^{m+1}}{\ell_\tau}.
		\end{equation}
		These bounds give (i) for $a'$ by \ref{P1}. For (ii) use
		Lemma~\ref{lem:6.4} with $\sup\abs{ka'}$ and bound the scalar integral
		by $\norm{a'}_{4/3}\norm{h}_4$.
		
	\emph{The outer region.} The function $\tilde a=(1-\chi_0(k/\delta))a$ vanishes on
		$\abs{k}\le\delta$. Since the cutoff derivative is $O(\abs{k}^{-1})$ on its support,
		$\abs{\tilde a}\le c_a\mathcal W_m$ and $\abs{\nabla\tilde a}\lesssim c_a\mathcal W_{m-1}$.
		For $g=1$ or $g=\bar h$, put
		\[
		F=\mathrm{e}^{\pm\mathrm{i}\Phi}\mathcal G\,\tilde a\,g,
		\qquad
		E=\mathrm{e}^{\pm\mathrm{i}\Phi}\left(\dbar_k(\mathcal G\tilde a)\,g+\mathcal G\tilde a\,\dbar_kg\right).
		\]
		Here $\dbar_kg=0$ for $g=1$ and $\dbar_kg=\overline{\partial_k h}$ on
		$D_\delta$ for $g=\bar h$. Since $\tilde a$ vanishes on $\abs{k}\le\delta$, this product
		has no boundary term at $k=0$. The weak product rule gives
		$\dbar_k F=\pm\mathrm{e}^{\pm\mathrm{i}\Phi}\eta_\varrho\tilde a g+E$.
		Whenever $F\in L^4$ and $\dbar_kF,\eta_\varrho\tilde ag\in L^{4/3}$,
		\eqref{eq:5.9} with amplitude $\tilde ag$ gives
		\begin{equation}
			\label{eq:6.9}
			P_k\left[\mathrm{e}^{\pm\mathrm{i}\Phi}\eta_\varrho\,\tilde a\,g\right]=\pm F\mp P_k[E],
		\end{equation}
		and if $F,\dbar_kF\in L^1$, then \ref{P5} gives
		$\int\mathrm{e}^{\pm\mathrm{i}\Phi}\eta_\varrho\tilde ag\dm=\mp\int E\dm$. Moreover
		\[
		\abs{E}\le Cc_a\left(\abs{\nabla\mathcal G}\,\mathcal W_m+\abs{\mathcal G}\,\mathcal W_{m-1}\right)\abs{g}
		+c_a\abs{\mathcal G}\,\mathcal W_m\,\abs{\dbar_kg}.
		\]
		
		Take $s=4/3$ for the Cauchy transform and $s=1$
		for the scalar integral. In the latter case we
		restrict to $m=-1$ when $g=1$. Set
		\[
		(t_{4/3},t_1,H_g)=
		\begin{cases}
			(4/3,1,1), & g=1,\\[2pt]
			(2,4/3,\mathfrak N(h)), & g=\bar h.
		\end{cases}
		\]
		For $g=\bar h$ we have
		$1/s=1/t_s+1/4$.
		
		By H\"older's inequality and Lemma~\ref{lem:6.3},
		\[
		\norm{\chi_\varrho\tilde a g}_s+\norm{E}_s
		\lesssim c_a\,\delta^{m+2/t_s} H_g/\ell_\tau,\qquad
		\norm{F}_4\lesssim c_a\,\delta^{m+2/t_{4/3}}H_g/\ell_\tau .
		\]
		Indeed, the first two weights in the bound for $E$ have $L^{t_s}$ norm
		$O(\delta^{m+2/t_s}/\ell_\tau)$.
		For $g=\bar h$ the last weight gains an extra $\delta$, cancelling the factor
		$\delta^{-1}$ in $\norm{\partial_k h}_{L^4(D_\delta)}\le\delta^{-1}\mathfrak N(h)$.
		For $F$ use $\mathcal G\mathcal W_m$ in $L^4$ or $L^\infty$, respectively.
		
		Since $\tilde ag\in L^{4/3}\cap L^1$, the product rule gives $\dbar_kF\in L^s$
		in the indicated cases. For the scalar bounds $F\in L^1$ follows from
		$\mathcal G\mathcal W_{-1}\in L^1$ for $g=1$ and
		$\mathcal G\mathcal W_m\in L^{4/3}$ for $g=\bar h$.
		Apply \ref{P1} and \eqref{eq:6.9} at $s=4/3$, and \ref{P5} at $s=1$.
		Adding \eqref{eq:6.8} proves both parts.
	\end{proof}
	
	\begin{lemma}
		\label{lem:6.6}
		Let $\tau\ge\mathrm{e}^6$ and $x\in\C$.
		\begin{enumerate}[label=(\roman*),leftmargin=2em]
			\item If $f\in L^4$, then $\norm{Tf}_4\le C\norm{f}_4$ and
			$\delta\norm{\partial_kTf}_{L^4(D_\delta)}\le C\norm{f}_4/\ell_\tau$. In particular
			$\mathfrak N(Tf)\le C\norm{f}_4$. Moreover $\mathfrak N(T1)\le C\delta^{1/2}/\ell_\tau$.
			\item If $\mathfrak N(h)<\infty$, then $\mathfrak N(Th)\le C\,\mathfrak N(h)/\ell_\tau$.
			\item If $f\in L^4$, then $\norm{T^2f}_4\le C\norm{f}_4/\ell_\tau$.
		\end{enumerate}
	\end{lemma}
	
	\begin{proof}
		(i) By \ref{P1} and H\"older's inequality, $\norm{Tf}_4\lesssim\norm{\bs_0}_2\norm{f}_4$.
		Write $\bs_0=s_{\mathrm{in}}+s_{\mathrm{out}}$, where $s_{\mathrm{in}}=\chi_0(8k/\delta)\bs_0$ is supported in
		$\{\abs{k}\le\delta/4\}$. By Lemma~\ref{lem:6.1}(i), $\abs{s_{\mathrm{in}}}\lesssim\abs{k}^{-1}\Theta(\delta)$
		and $\abs{s_{\mathrm{out}}}\lesssim\abs{k}^{-1}\omega(k)\mathbf 1_{\{\abs{k}\ge\delta/8\}}$.
		Integrating the inner bound and applying Lemma~\ref{lem:6.2}(ii) to the outer one gives
		\[
		\delta^{-1}\norm{s_{\mathrm{in}}}_1+\delta^{-1/2}\norm{s_{\mathrm{in}}}_{4/3}
		+\delta\norm{s_{\mathrm{out}}}_\infty+\delta^{1/2}\norm{s_{\mathrm{out}}}_4\lesssim\ell_\tau^{-1}.
		\]
		
		For $k\in D_\delta$ and $\abs{\zeta}\le\delta/4$ we have $\abs{k-\zeta}\ge\abs{k}/2$.
		For $g\in L^1$ supported in this disc, differentiation of the Cauchy kernel gives
		$\abs{\partial_kP_k[g](k)}\lesssim\abs{k}^{-2}\norm{g}_1$, hence
		$\norm{\partial_kP_k[g]}_{L^4(D_\delta)}\lesssim\delta^{-3/2}\norm{g}_1$.
		Apply this estimate to $\mathrm{e}^{\mathrm{i}\Phi}s_{\mathrm{in}}\bar f$ and \ref{P2} to
		$\mathrm{e}^{\mathrm{i}\Phi}s_{\mathrm{out}}\bar f$. For $f\in L^4$, H\"older's inequality gives
		\[\delta\norm{\partial_kTf}_{L^4(D_\delta)}
		\lesssim\delta(\delta^{-3/2}\norm{s_{\mathrm{in}}}_{4/3}+\norm{s_{\mathrm{out}}}_\infty)\norm{f}_4
		\lesssim\ell_\tau^{-1}\norm{f}_4.\]
		For $T1$ the same kernel estimates give
	\[	\delta\norm{\partial_kT1}_{L^4(D_\delta)}\lesssim\delta(\delta^{-3/2}\norm{s_{\mathrm{in}}}_1+\norm{s_{\mathrm{out}}}_4)
		\lesssim\delta^{1/2}/\ell_\tau.\]Lemma~\ref{lem:6.5}(i) gives the same bound for $\norm{T1}_4$.
		
		(ii) Combine Lemma~\ref{lem:6.5}(ii) for $a=\bs_0$, $m=-1$, with the
		derivative estimate in (i). Applying (ii) to $h=Tf$ and using (i) gives (iii).
	\end{proof}
	
	By Lemma~\ref{lem:6.6}(iii) there is $\tau_*\ge\mathrm{e}^6$, depending only on $q_0$, $\sigma$ and $\chi_0$, such
	that
	\begin{equation}
		\label{eq:6.10}
		\norm{T_{x,\tau}^2}_{\mathcal B(L^4)}\le\tfrac12,
		\qquad
		\norm{(I-T_{x,\tau}^2)^{-1}}_{\mathcal B(L^4)}\le2,
		\qquad
		x\in\C,\ \tau\ge\tau_* .
	\end{equation}
	
	\Needspace{5\baselineskip}
	\begin{proposition}
		\label{prop:6.7}
		Let $\tau\ge\tau_*$ and $x\in\C$, and define $\nu_1$, $\nu_2$ by \eqref{eq:5.12}.
		\begin{enumerate}[label=(\roman*),leftmargin=2em]
			\item We have $\nu_2=T\nu_1$ and $\mu=\nu_1+\nu_2$. The identities
			\eqref{eq:5.13}--\eqref{eq:5.16} and \eqref{eq:5.18} hold with $\spectralp=4$.
			\item $\mathfrak N(\nu_2)+\mathfrak N(\nu_1-1)\le C\delta^{1/2}/\ell_\tau$ and
			$\norm{\nu_1-1}_4\le C\delta^{1/2}/\ell_\tau^2$.
			\item $\norm{Y}_4\le C\delta^{3/2}/\ell_\tau$.
			\item $\abs{U_1}\le C\delta/\ell_\tau$ and $\abs{U-U_1}+\abs{V}\le C\delta/\ell_\tau^2$.
		\end{enumerate}
	\end{proposition}
	
	\begin{proof}
		(i) For $\spectralp=4$, \eqref{eq:6.10} is \eqref{eq:5.11}.
		Proposition~\ref{prop:5.4} and Lemma~\ref{lem:5.5} therefore apply
		under $\Hyp_5$. In particular, $\jap{k}\bs_0\in L^2$ by
		Lemma~\ref{lem:6.1}(ii).
		
		(ii) By \eqref{eq:6.10} and Lemma~\ref{lem:6.6}(i),
		$\norm{\nu_2}_4\le2\norm{T1}_4\lesssim\delta^{1/2}/\ell_\tau$.
		Applying Lemma~\ref{lem:6.6}(i) first to $T\nu_2$ and then to
		$T(\nu_1-1)$ gives
		\[
		\mathfrak N(\nu_1-1)\lesssim\norm{\nu_2}_4,\qquad
		\mathfrak N(\nu_2)\lesssim\mathfrak N(T1)+\norm{\nu_1-1}_4
		\lesssim\delta^{1/2}/\ell_\tau .
		\]
		Part (ii) of that lemma now gives
		$\norm{\nu_1-1}_4\lesssim\mathfrak N(\nu_2)/\ell_\tau$.
		
		(iii) In \eqref{eq:5.13}, use $\pi\bar k\bs_0=\bt_0$,
		$\pi k\bs_0=(k/\bar k)\bt_0$ and split $\nu_1=1+(\nu_1-1)$.
		Lemmas~\ref{lem:6.1}(i) and~\ref{lem:6.5} with $m=0$ give
		\[
		\norm{F_X}_4+\norm{F_Y}_4
		\lesssim\frac{\delta^{3/2}}{\ell_\tau}
		+\frac{\delta}{\ell_\tau}\big(\mathfrak N(\nu_1-1)+\mathfrak N(\nu_2)\big)
		\lesssim\frac{\delta^{3/2}}{\ell_\tau}
		\]
		by (ii). Apply \eqref{eq:6.10} and Lemma~\ref{lem:6.6}(i) to
		$(I-T^2)Y=F_Y+TF_X$.
		
		(iv) Apply Lemma~\ref{lem:6.5}(i) to $U_1$ and part (ii) of that lemma
		to $U-U_1$ and $V$ in \eqref{eq:5.14}, with $a=\bs_0$ and $m=-1$.
		The latter two are bounded by
		$C\delta^{1/2}(\mathfrak N(\nu_1-1)+\mathfrak N(\nu_2))/\ell_\tau
		\lesssim\delta/\ell_\tau^2$ by (ii).
	\end{proof}

	\subsection{The quadratic correction and the uniform two-term expansion}
	\label{subsec:6.3}
	
	The next identity removes the term $I_1$ of \eqref{eq:5.18}.
	
	\begin{lemma}
		\label{lem:6.8}
		For $\tau\ge\tau_*$ and $x\in\C$,
		\begin{equation}
			\label{eq:6.11}
			q-q_{\mathrm{lin}}=\abs{U}^2+U_1\bar V+I_Y,
			\qquad
			I_Y=-\frac{\mathrm{i}}\pi\int_{\C}\mathrm{e}^{-\mathrm{i}\Phi}\,\bar\bs_0\,Y\,\overline{\mathcal C_-[\bar\bs_0]}\dm .
		\end{equation}
	\end{lemma}
	
	\begin{proof}
		By Proposition~\ref{prop:6.7}(i), we may combine the first two
		lines of \eqref{eq:5.18b} to obtain
		\[
		I_1+I_2-I_Y=\frac1\pi\int_{\C}\mathrm{e}^{-\mathrm{i}\Phi}
		\bar\bs_0\nu_2\left(\bar k\,\overline{\mathcal C_-[\bar\bs_0]}
		-\pi^{-1}\overline{\mathcal C_-[\bar\bt_0]}\right)\dm .
		\]
		Apply \eqref{eq:5.17} to $g=\mathrm{e}^{-\mathrm{i}\Phi}\bar\bs_0\in L^1$.
		Since $\zeta g=\pi^{-1}\mathrm{e}^{-\mathrm{i}\Phi}\bar\bt_0\in L^{4/3}$ and $\pi^{-1}\int g\dm=\bar U_1$,
		conjugating the resulting identity gives
		\begin{equation}
			\label{eq:6.12}
			\bar k\,\overline{\mathcal C_-[\bar\bs_0]}=U_1+\pi^{-1}\,\overline{\mathcal C_-[\bar\bt_0]} .
		\end{equation}
		The bracket thus equals $U_1$. The integrals converge absolutely since
		$\bs_0\nu_2\in L^1\cap L^{4/3}$ and $\mathcal C_-[\bar\bt_0]\in L^4$.
		By \eqref{eq:5.14}, $I_1+I_2-I_Y=U_1\bar V$. Substitution in
		\eqref{eq:5.18a} proves \eqref{eq:6.11}.
	\end{proof}
	
	\begin{theorem}
		\label{thm:6.9}
		Under the standing assumptions of this section, let $\tau_*$ be as in \eqref{eq:6.10}.
		For all $x\in\C$ and $\tau\ge\tau_*$,
		\begin{equation}
			\label{eq:6.13}
			\abs{q(x,\tau)-q_{\mathrm{lin}}(x,\tau)}
			\le C\,\tau^{-2/3}(\log\tau)^{-2}.
		\end{equation}
		More precisely,
		\begin{equation}
			\label{eq:6.14}
			\abs{q-q_{\mathrm{lin}}-\abs{U_1}^2}
			\le C\,\tau^{-2/3}(\log\tau)^{-3},
			\qquad \abs{U_1}\le C\,\tau^{-1/3}(\log\tau)^{-1}.
		\end{equation}
	\end{theorem}
	
	\begin{proof}
		By Lemma~\ref{lem:6.8}, \[q-q_{\mathrm{lin}}-\abs{U_1}^2-I_Y
		=(\abs{U}^2-\abs{U_1}^2)+U_1\bar V.\] Proposition~\ref{prop:6.7}(iv) bounds the right-hand side by
		 \[(\abs{U}+\abs{U_1})\abs{U-U_1}+\abs{U_1}\abs{V}\lesssim\delta^2/\ell_\tau^3.\]
		It remains to bound $I_Y$.
		Write $H_{\bs}=\mathcal C_-[\bar\bs_0]$ and $H_{\bt}=\mathcal C_-[\bar\bt_0]$.
		By Lemma~\ref{lem:6.5}(i), Proposition~\ref{prop:6.7}
		and the conjugate of \eqref{eq:6.12},
		\[
		\norm{H_{\bs}}_4\le C\frac{\delta^{1/2}}{\ell_\tau},\quad
		\norm{H_{\bt}}_4+\norm{Y}_4\le C\frac{\delta^{3/2}}{\ell_\tau},\quad
		\abs{U_1}\le C\frac{\delta}{\ell_\tau},\quad
		k\,H_{\bs}=\overline{U_1}+\pi^{-1}H_{\bt} .
		\]
		On $B_{2\delta}$ the pointwise bound \eqref{eq:6.3} and $\Theta(2\delta)\le C/\ell_\tau$
		give $\abs{\bs_0(k)}\le C/(\abs{k}\ell_\tau)$. Thus
		$\norm{\bs_0}_{L^s(B_{2\delta})}\le C_s\delta^{2/s-1}/\ell_\tau$ for $1\le s<2$.
		Let $H_{\mathrm{in}}=P_k[\mathbf 1_{B_{2\delta}}\mathrm{e}^{-\mathrm{i}\Phi}\bar\bs_0]$.
		The Hardy--Littlewood--Sobolev inequality \ref{P1}, with input exponents $8/5$ and $4/3$, gives
		$\norm{H_{\mathrm{in}}}_8\le C\delta^{1/4}/\ell_\tau$ and
		$\norm{H_{\mathrm{in}}}_4\le C\delta^{1/2}/\ell_\tau$.
		By \ref{P2}, $\dbar_k(H_{\bs}-H_{\mathrm{in}})=0$ on $B_{2\delta}$. The mean value
		inequality for this holomorphic function yields
		\[
		\norm{H_{\bs}-H_{\mathrm{in}}}_{L^\infty(B_\delta)}
		\le C\delta^{-1/2}\norm{H_{\bs}-H_{\mathrm{in}}}_{L^4(B_{2\delta})}
		\le C/\ell_\tau .
		\]
		Consequently $\norm{H_{\bs}}_{L^8(B_\delta)}\le C\delta^{1/4}/\ell_\tau$.
		H\"older's inequality with exponents $8/5,4,8$ gives
		\[
		\int_{B_\delta}\abs{\bs_0 Y H_{\bs}}\dm
		\le \norm{\bs_0}_{L^{8/5}(B_\delta)}\norm{Y}_4\norm{H_{\bs}}_{L^8(B_\delta)}
		\le C\delta^2/\ell_\tau^3.
		\]
		On $B_\delta^c$ we use the identity for $k\,H_{\bs}$. Since $\abs{\bs_0/k}\le C\abs{k}^{-2}\omega(k)$,
		Lemma~\ref{lem:6.2}(ii) gives
		\[\norm{\bs_0/k}_{L^{4/3}(B_\delta^c)}\le C\delta^{-1/2}/\ell_\tau,\qquad\norm{\bs_0/k}_{L^2(B_\delta^c)}\le C\delta^{-1}/\ell_\tau.\] Hence
		\[
		\int_{B_\delta^c}\abs{\bs_0 Y H_{\bs}}\dm
		\le \norm{Y}_4\left(\abs{U_1}\norm{\bs_0/k}_{L^{4/3}(B_\delta^c)}
		+\pi^{-1}\norm{H_{\bt}}_4\norm{\bs_0/k}_{L^2(B_\delta^c)}\right)
		\le C\delta^2/\ell_\tau^3.
		\]
		Equation~\eqref{eq:6.11} now gives $\abs{I_Y}\le C\delta^2/\ell_\tau^3$.
		Together with the preceding bounds on $\abs{U}^2-\abs{U_1}^2$ and $U_1\bar V$, this proves
		\eqref{eq:6.14}. The bound on $U_1$ then gives \eqref{eq:6.13}.
	\end{proof}
	
	\begin{remark}
		\label{rem:6.10}
		The series for $U-U_1$, $V$ and $I_Y$ start at degrees three, two
		and three in $\bs_0$, respectively. Thus \eqref{eq:6.14} isolates
		the quadratic term of \eqref{eq:6.11} in the large-time expansion.
		By Lemma~\ref{lem:5.5} and Proposition~\ref{prop:6.7}, for $\tau\ge\tau_*$
		the function $\tilde u=-2\mathrm{i}\bar U$ satisfies
		$\partial_x\tilde u\in\R$, $4q=2\partial_x\tilde u+\abs{\tilde u}^2$
		and $\norm{\tilde u}_\infty\lesssim\tau^{-1/3}(\log\tau)^{-1}$.
		For the initial Miura preimage see Remark~\ref{rem:2.17}.
		
		The argument for Theorem~\ref{thm:6.9} requires only $\Hyp_5$,
		$\bt_0\in C^1(\C\setminus\{0\})$ and \eqref{eq:6.3} for some
		$\sigma\ge3$.
	\end{remark}
	
	\begin{proposition}
		\label{prop:6.11}
		Under the standing assumptions of Section~\ref{sec:6}, let $\tau_*$ be as in
		\eqref{eq:6.10}, let $\abs{x}\ge3\tau^{1/3}$, and put $r=\abs{k_+}$ and $z=r/\delta$.
		For $\tau\ge\tau_*$, uniformly in this region,
		\begin{equation}
			\label{eq:6.15}
			\abs{q(x,\tau)-q_{\mathrm{lin}}(x,\tau)}
			\lesssim\frac{\delta^2}{z\ell_\tau^2}
			\asymp\frac{1}{(\tau\abs{x})^{1/2}(\log\tau)^2}.
		\end{equation}
	\end{proposition}
	
	\begin{proof}
		\emph{Separation of scales.}
		Put $X=\abs{x}=3\tau r^2=3z^2/\delta$, $L=\ell_\tau$ and $R=(16X)^{-1}=\delta/(48z^2)$.
		Then $z\ge1$, $2R<r/4$, $\varrho\asymp\delta z^{-1/2}$ and $\beta\asymp r$.
		We first show that for $a=\bs_0$ or $\bar\bs_0$,
		\begin{equation}
			\label{eq:6.16}
			\norm{\mathcal C_\pm[a]}_4\lesssim\frac{\delta^{1/2}}{zL},
			\qquad
			\abs{\int_{\C}\mathrm{e}^{\pm\mathrm{i}\Phi}a\dm}
			\lesssim\frac{\delta}{zL}.
		\end{equation}
		Corollary~\ref{cor:B.14}(i), \eqref{eq:A.5} and regularity on compact annuli give
		\[
		\abs{k}^j\abs{\nabla^j a(k)}
		\lesssim \abs{k}^{-1}
		\begin{cases}
			\omega(k),&j=0,1,\\
			\Theta(\abs{k}),&2\le j\le6 .
		\end{cases}
		\]
		Here $\omega(k)\le\Theta(\abs{k})$. Set $a_0(k)=\chi_0(k/R)a(k)$,
		$h(k)=(\chi_0(4k/r)-\chi_0(k/R))a(k)$ and $g(k)=(1-\chi_0(4k/r))a(k)$, so that
		$a=a_0+h+g$.
		
		For $a_0$, \ref{P1} and radial integration bound the two quantities in
		\eqref{eq:6.16} by $CR^{1/2}\Theta(2R)$ and $CR\Theta(2R)$, respectively.
		Since $2R<\delta$, we have $\Theta(2R)\le\Theta(\delta)=L^{-1}$, and $R=\delta/(48z^2)$
		with $z\ge1$ gives the bounds in \eqref{eq:6.16}.
		
		On $\supp h$ we have $R\le\abs{k}\le r/2$, $\abs{\dbar_k\Phi}\gtrsim X$ and
		$\abs{\nabla(\dbar_k\Phi)^{-1}}\lesssim(Xr)^{-1}$. The cutoff derivatives are
		$O(\abs{k}^{-1})$ on their supports, so
		$\abs{h}+\abs{k}\abs{\nabla h}\lesssim\abs{k}^{-1}\omega(k)\mathbf 1_{\{\abs{k}\ge R\}}$,
		and $\abs{h}/r\lesssim\abs{k}^{-2}\omega(k)$ on this annulus. Thus
		Lemma~\ref{lem:6.2}(ii) gives
		\[
		\norm{h}_4+\norm{\nabla h}_{4/3}+r^{-1}\norm{h}_{4/3}
		\lesssim R^{-1/2}\Theta(R).
		\]
		Set $b_\pm=h/(\pm\mathrm{i}\dbar_k\Phi)$, extended by zero
		near the stationary points. Then $\mathrm{e}^{\pm\mathrm{i}\Phi}b_\pm
		\in C_0^1(\C)$, so the product rule and \ref{P3} give
		\[
		\mathcal C_\pm[h]=\mathrm{e}^{\pm\mathrm{i}\Phi}b_\pm
		-P_k\!\left[\mathrm{e}^{\pm\mathrm{i}\Phi}\dbar_k b_\pm\right].
		\]
		By \ref{P1} and the bounds for $(\dbar_k\Phi)^{-1}$ and its gradient,
		\[
		\norm{\mathcal C_\pm[h]}_4\lesssim X^{-1}R^{-1/2}\Theta(R)
		\lesssim\delta^{1/2}/(zL).
		\]
		By \ref{P5}, the same integration by parts for the scalar integral gives
		\[
		\abs{\int_{\C}\mathrm{e}^{\pm\mathrm{i}\Phi}h\dm}
		\lesssim X^{-1}\int_R^{r/2}\Theta(u)\,\frac{\rd u}{u}
		\lesssim X^{-1}\Theta(r)\log(2+z)
		\lesssim\delta/(zL),
		\]
		since $r/R=48z^3$ and \eqref{eq:6.4} applies with exponent one.
		
		On $\supp g\subset\{\abs{k}\ge r/4\}$, $g$ satisfies the same two bounds as
		$a$. Use the first one for $\mathcal N(g)$ and the bound with $\Theta$ for
		all six derivatives in the symbol norm. Lemma~\ref{lem:6.2}(ii)
		with $\nu=4$, $s=2$ for $\norm{\nabla g}_2$, and part (i) for the suprema, give
		\[
		\mathcal N(g)\lesssim(r^{-2}+r^{-1})\Theta(r),
		\qquad
		\norm{g}_{\Sigma_6(1)}\lesssim r^{-1}\Theta(r).
		\]
		In particular, $\min\{1,\beta\}\mathcal N(g)\lesssim r^{-1}\Theta(r)$ for both $r\le1$ and
		$r>1$, and $g\in L^{4/3}$ by the decay of $\omega$ at infinity. Lemma~\ref{lem:5.2}
		with $\spectralp=4$ and Corollary~\ref{cor:3.4} with $a=0$ (taking conjugates for the
		minus sign) now give
		\begin{align*}
			\norm{\mathcal C_\pm[g]}_4
			&\lesssim\varrho^{3/2}r^{-1}\Theta(r)
			\lesssim\delta^{1/2}z^{-7/4}\Theta(r),\\
			\abs{\int_{\C}\mathrm{e}^{\pm\mathrm{i}\Phi}g\dm}
			&\lesssim\delta^2\jap{w}^{-1/2}r^{-1}\Theta(r)
			\lesssim\delta z^{-2}\Theta(r).
		\end{align*}
		Since $\abs{w}=3z^2$ and $\Theta(r)\lesssim z^{1/2}/L$ by Lemma~\ref{lem:6.2}(i),
		these estimates prove \eqref{eq:6.16}.
		
		\emph{Nonlinear estimate.} By \eqref{eq:6.10} and Lemma~\ref{lem:6.6}(i),
		\[
		\norm{\nu_2}_4+\mathfrak N(\nu_1-1)\lesssim\delta^{1/2}/(zL).
		\]
		By Lemma~\ref{lem:6.5}(ii) applied with $a=\bs_0$, $m=-1$ to $h=\nu_1-1$,
		$\abs{U-U_1}\lesssim\delta/(zL^2)$. Since $\abs{U_1}\lesssim\delta/(zL)$ by
		\eqref{eq:6.16}, we have $\abs{U}+\abs{U_1}\lesssim\delta/(zL)$.
		Proposition~\ref{prop:6.7}(iii),(iv) gives $\abs{V}\lesssim\delta/L^2$ and
		$\norm{Y}_4\lesssim\delta^{3/2}/L$. Hence
		\[
		\abs{I_Y}\lesssim\norm{\bs_0}_2\norm{Y}_4\norm{\mathcal C_-[\bar\bs_0]}_4
		\lesssim\delta^2/(zL^2).
		\]
		Equation~\eqref{eq:6.11} now gives \eqref{eq:6.15}.
	\end{proof}
	
\begin{proposition}
	\label{prop:6.12}
	Under the standing assumptions of this section,
	put $L=\lambda_\tau$ and $w=\delta x$.
	Using \eqref{eq:3.5} and \eqref{eq:4.4}, for $0\le s\le1$, define
	\[
	\mathcal B_s(w)
	=\pi^2\mathcal L_1\!\left[
	\frac{\abs{k}^s}{\bar k}\right](w)
,\qquad
	D(w)=\frac{1}{2\pi}
	\left.\partial_s\mathcal A_s(w)\right|_{s=0}
	+\frac{\abs{\mathcal B_0(w)}^2}{4\pi^2}.
	\]
	The real-valued profile $D\in C^2(\C)$ is bounded
	and satisfies
	$D(w)-D(0)=O(\abs{w}^2)$ as $w\to0$.
	Uniformly for $x\in\C$ as $\tau\to\infty$,
	\begin{equation}
		\label{eq:6.17}
		q(x,\tau)=\delta^2\left(
		\frac{\mathcal A(w)}{2\pi L}
		+\frac{D(w)}{L^2}\right)
		+O(\delta^2L^{-3}).
	\end{equation}
\end{proposition}

\begin{proof}
	\emph{Profile regularity and symmetry.}
	For $-5/4\le a\le1$,
	Lemma~\ref{lem:3.3}(ii),(iii) gives
	\[
	\norm{\mathcal L_\tau[G]}_\infty
	\lesssim \delta^{2+a}
	\norm{G}_{\Sigma_6(\abs{k}^a)}.
	\]
	Indeed, in the oscillatory region the additional
	factor in \eqref{eq:3.8} is bounded by
	$C(z^{a-1}+z^{-4-2a})$,
	where $z=r_+/\delta\ge1$.
	Taking $\tau=1$ and $a=s,s-1$ shows that
	$\mathcal A_s$ and $\mathcal B_s$ are uniformly
	bounded for $0\le s\le1$.
	
	For $0\le s\le1/2$, the amplitudes
	$\abs{k}^s\log^2\abs{k}$ and
	$\abs{k}^s\log\abs{k}/\bar k$,
	split smoothly at $\abs{k}=1$, are uniformly
	bounded in $\Sigma_6(\abs{k}^{-5/4})$
	on the inner region and in
	$\Sigma_6(\abs{k}^{3/4})$ on the outer region.
	Taylor's formula applied to the amplitudes,
	followed by the preceding estimate, gives
	uniformly in $w$
	\[
	\mathcal A_s(w)
	=\mathcal A(w)+s\dot{\mathcal A}_0(w)+O(s^2),
	\qquad
	\mathcal B_s(w)=\mathcal B_0(w)+O(s),
	\]
	where
	$\dot{\mathcal A}_0
	=\pi^2\mathcal L_1[\log\abs{k}]
	=\left.\partial_s\mathcal A_s\right|_{s=0}$,
	with the derivative taken from the right.
	
	The same symbol bounds hold for
	$\log\abs{k}$ and $1/\bar k$.
	Since multiplication by $k$ or $\bar k$ raises
	the symbol order by one and $3/4+1<2$,
	two applications of \eqref{eq:3.7} give
	$\dot{\mathcal A}_0,\mathcal B_0\in C^2(\C)$.
	Hence $D$ is bounded and belongs to $C^2(\C)$.
	Its reality follows from Lemma~\ref{lem:3.3}(i).
	
	For $\alpha=\mathrm{e}^{2\pi\mathrm{i}/3}$,
	a change of variables in \eqref{eq:3.5} gives
	\[
	\mathcal A_s(\alpha w)=\mathcal A_s(w),
	\qquad
	\mathcal B_s(\alpha w)=\bar\alpha\mathcal B_s(w).
	\]
	Thus $\mathcal B_0(0)=0$ and
	$D(\alpha w)=D(w)$, whence $\nabla D(0)=0$.
	Taylor's theorem yields
	$D(w)-D(0)=O(\abs{w}^2)$.
	Moreover,
	$\mathrm{i}\dbar_w\mathcal B_0=\mathcal A$
	by \eqref{eq:3.7}, so the quadratic contribution
	is nontrivial.
	
	\emph{Uniform expansion.}
	Fix $0<\varepsilon<1$ and write
	$\bt_0=f_{\log}+f_R$ as in the proof of
	Theorem~\ref{thm:4.3}.
	We have, uniformly in $x$,
	\begin{align*}
		q_{\mathrm{lin}}(x,\tau)
		&=\frac{\delta^2}{2\pi}
		\int_0^1\mathrm{e}^{-Ls}\mathcal A_s(w)\,\rd s
		+O(\delta^{2+\varepsilon}),\\
		U_1(x,\tau)
		&=\frac{\delta}{2\pi}
		\int_0^1\mathrm{e}^{-Ls}\mathcal B_s(w)\,\rd s
		+O(\delta^{1+\varepsilon}).
	\end{align*}
	The first formula follows from \eqref{eq:4.15}
	and Corollary~\ref{cor:3.4} with $a=\varepsilon$.
	
	For the second, use
	$U_1=\mathcal L_\tau[\bt_0/\bar k]$.
	Since $f_R/\bar k\in\Sigma_6(\abs{k}^{\varepsilon-1})$,
	the estimate at the beginning of the proof gives
	$\mathcal L_\tau[f_R/\bar k]=O(\delta^{1+\varepsilon})$.
	Division of \eqref{eq:4.12} by $\bar k$ preserves
	absolute integrability in $(s,k)$.
	Moreover, by \eqref{eq:4.13},
	\begin{align*}
		\norm{(1-\chi_*)\abs{k}^s/\bar k}_{\Sigma_6(1)}
		&\lesssim 1,
		&&0\le s\le1,\\
		\norm{\chi_*\abs{k}^s/\bar k}_{\Sigma_6(1)}
		&\lesssim (1+s)^6 k_0^{s-1},
		&&s\ge1.
	\end{align*}
	Since $\mathrm{e}^{-\lambda}k_0\le\mathrm{e}^{-1}$,
	Corollary~\ref{cor:3.4} with $a=0$ bounds both
	the cutoff error and the tail by $O(\delta^2)$.
	The second formula now follows from \eqref{eq:3.6}.
	
	Integrating the uniform expansions at $s=0$
	and using the exponential decay on $[1/2,1]$,
	we obtain
	\begin{align*}
		q_{\mathrm{lin}}(x,\tau)
		&=\frac{\delta^2}{2\pi}
		\left(\frac{\mathcal A(w)}{L}
		+\frac{\dot{\mathcal A}_0(w)}{L^2}\right)
		+O(\delta^2L^{-3}),\\
		U_1(x,\tau)
		&=\frac{\delta}{2\pi L}\mathcal B_0(w)
		+O(\delta L^{-2}).
	\end{align*}
	Substitution in \eqref{eq:6.14} proves
	\eqref{eq:6.17}.
\end{proof}

	\begin{proof}[Proof of Theorem~\ref{thm:1.2}]
		Take $n=N=6$ and $\sigma=3$, so $\sigma_{\mathrm{lin}}=0$.
		Throughout this proof $L=\lambda_\tau=\ell_\tau+\lambda$ as in
		Proposition~\ref{prop:6.12}.
		For large $\tau$, \eqref{eq:6.10} and Corollary~\ref{cor:4.6} apply.
		Part (iii) follows from \eqref{eq:6.14}.
		
		\emph{Airy profile and  $L^\infty$-norm asymptotics.}
			 For (i), \eqref{eq:6.17} and
		\eqref{eq:1.4} give \eqref{eq:1.9}.
		Put $H_L(w)=\mathcal A(w)/(2\pi)+D(w)/L$. By Lemma~\ref{lem:3.5}
		there are $c,r>0$ such that $\mathcal A(w)>0$ and
		$\mathcal A(0)-\mathcal A(w)\ge c\abs{w}^2$ for $\abs{w}\le r$.
		Since $D(w)-D(0)=O(\abs{w}^2)$, for large $L$ we have $H_L(w)>0$ and
		$H_L(0)-H_L(w)\ge c\abs{w}^2/(4\pi)$ there.
		On $\abs{w}\ge r$, strict maximality and decay at infinity give a uniform gap
		below $\mathcal A(0)$ for $\abs{\mathcal A(w)}$. Boundedness of $D$ preserves
		a positive gap for $\abs{H_L(w)}$ below $H_L(0)$.
		Taking the supremum in \eqref{eq:6.17} therefore gives
		\[
		\norm{q(\cdotarg,\tau)}_\infty
		=\frac{\delta^2}{L}H_L(0)+O(\delta^2L^{-3})
		=q(0,\tau)+O(\delta^2L^{-3}).
		\]
		This proves \eqref{eq:1.11}. As $\mathcal B_0(0)=0$, the proof
		of Proposition~\ref{prop:6.12} gives $U_1(0,\tau)=O(\delta L^{-2})$.
		Thus \eqref{eq:6.14} and \eqref{eq:4.17} give
		\eqref{eq:1.10}, with $c_*=\frac{3}{2\pi}\mathcal A(0)$.
		
		\emph{Oscillatory region.} For (ii), put $X=\abs{x}$ and $r=\abs{k_+}$. By
		Corollary~\ref{cor:4.6} with decay exponent zero and
		$(\tau X)^{1/2}\tau r^3=3^{-3/2}X^2$, the linear error in
		\eqref{eq:4.10} is
		\[
		O\!\left(\frac{X^{-2}}{\log(\mathrm{e}+r^{-1})}
		+\frac{X^{-2}}{\log(2+X)}\right)
		=O\!\left(\frac{X^{-2}}{\log(\mathrm{e}+r^{-1})}\right),
		\]
		since $Xr\ge3$ and $X\ge3$. Adding \eqref{eq:6.15} gives \eqref{eq:1.12}.
		For $x=\tau\xi$ with $\xi$ in a compact subset $K$ of $\C\setminus\{0\}$, we have
		$\abs{x}\asymp_K\tau$ and $\abs{k_+}\asymp_K1$, so $\abs{x}\ge3\tau^{1/3}$ uniformly for large $\tau$.
		The linear error in \eqref{eq:4.10} is $O_K(\tau^{-2})$, while \eqref{eq:6.15}
		gives $O_K(\tau^{-1}(\log\tau)^{-2})$ for the nonlinear error. This proves \eqref{eq:1.13}
		and \eqref{eq:1.14}.
	\end{proof}
	
	\begin{remark}
		\label{rem:6.13}
		\begin{enumerate}[label=(\alph*),leftmargin=2em]
			\item   The coefficients of $(\log\tau)^{-1}$ and $(\log\tau)^{-2}$
			in $\tau^{2/3}\norm{q(\cdotarg,\tau)}_\infty$ are $c_*$ and
			$-c_*(3\lambda+\gamma+\tfrac32\log3)$, respectively.
			\item  Fix $r_0\in(0,\mathrm{e}^{-1}]$ sufficiently small so that
			\eqref{eq:2.18} gives $\abs{\bs_0(k)}\asymp\abs{k}^{-1}\Theta(\abs{k})$ on $0<\abs{k}\le r_0$.
			For $\delta\le r=\abs{k_+}\le r_0$ and $z=r/\delta$, the envelope of the stationary term in
			\eqref{eq:1.12} is $\abs{\bs_0(k_+)}/(3\tau)\asymp\delta^2\Theta(r)/z$.
			The linear error in \eqref{eq:1.12} is $O(\abs{x}^{-2}\Theta(r))$
			because $(\log(\mathrm{e}+r^{-1}))^{-1}\asymp\Theta(r)$ on this interval.
			By Proposition~\ref{prop:6.11} and $\Theta(r)\ge\ell_\tau^{-1}$, the total error
			divided by this envelope is $O(z^{-3}+\ell_\tau^{-1})$. In particular, it tends to zero
			whenever $\abs{x}/\tau^{1/3}\to\infty$ and $\abs{x}/\tau\to0$. This comparison is with the
			envelope and remains meaningful at zeros of the oscillation.
			\item  
			For subcritical data, any family $x_\tau$ with
			$\abs{q(x_\tau,\tau)}/\norm{q(\cdotarg,\tau)}_\infty\to1$ satisfies
			$\tau^{-1/3}x_\tau\to0$ by Lemma~\ref{lem:3.5} and \eqref{eq:1.9}.
			This leaves the exact maximizer at finite times undetermined.
		\end{enumerate}
	\end{remark}

\appendix
\titleformat{\section}{\normalfont\Large\bfseries}{Appendix~\thesection.}{0.6em}{}

\section{The scattering transform away from \texorpdfstring{$k=0$}{k=0}}
\label{app:A}

Theorem~\ref{thm:A.6} gives pointwise bounds on the spectral derivatives
of $\bt$, supplementing the weighted integrability estimate of
\cite[Lemma~2.6(iii)]{MP2018}. We differentiate the Lippmann--Schwinger
operator in $k$ on $L^\infty_{-N}$ and use translations to control
spatial derivatives of $\mu$. Integration by parts in \eqref{eq:2.4}
then yields \ref{A3} and (B3) under the hypotheses of Corollary~\ref{cor:A.7}.

Throughout this appendix $q$ satisfies \Hyp. From Appendix~\ref{app:B}
we use only the kernel $g_k(x)=g_1(kx)$ of Lemma~\ref{lem:B.1}
and the integral equation \eqref{eq:B.4}.
Fix an integer
$N\ge1$ and put $\mathcal Y_N=L^1_{2N}(\R^2)\cap L^p_N(\R^2)$, with the sum norm. For $\tilde q\in\mathcal Y_N$ write
\begin{equation}
	\label{eq:A.1}
	\norm{\tilde q}_{\mathcal Y_N}=\norm{\jap{\cdotarg}^{2N}\tilde q}_1+\norm{\jap{\cdotarg}^{N}\tilde q}_p,
	\qquad
	S_k(\tilde q)f=g_k*(\tilde q f),
\end{equation}
where $p\in(1,2)$ is the exponent in \Hyp{} and $S_k=S_k(q)$ is the operator of Section~\ref{subsec:B.1}.
For $\mathbf m=(m_1,m_2)\in\N_0^2$ set $D_x^{\mathbf m}=\partial_{x_1}^{m_1}\partial_{x_2}^{m_2}$
and $\abs{\mathbf m}=m_1+m_2$. We use the componentwise order on multi-indices,
$\binom{\mathbf m}{\mathbf m'}=\binom{m_1}{m_1'}\binom{m_2}{m_2'}$, and the Kronecker symbol $\delta_{\mathbf m,0}$.
For $n\in\N_0$ we say that $q$ satisfies $(\mathrm R_{n,N})$ if
$\norm{D_x^{\mathbf m}q}_{\mathcal Y_N}<\infty$ for $\abs{\mathbf m}\le n$. Peetre's inequality
$\jap{x+y}^s\le2^{s/2}\jap{x}^s\jap{y}^s$ for $s\ge0$ will be used without comment.

\begin{lemma}
	\label{lem:A.1}
	Let $n\in\N_0$, and let $q$ satisfy $\Hyp_n$ with $\rho\ge2N+1$. Then $q$ satisfies
	$(\mathrm R_{n,N})$. In particular, every $q\in\Sch(\C)$ which satisfies \Hyp{} satisfies
	$(\mathrm R_{n,N})$ for all $n$ and $N$.
\end{lemma}

\begin{proof}
	For $F=D_x^{\mathbf m}q$, $\abs{\mathbf m}\le n$, H\"older's inequality gives
	$\norm{F}_{\mathcal Y_N}\le(1+\norm{\jap{\cdotarg}^{2N-\rho}}_{p'})\norm{F}_{L^p_\rho}$.
	The factor is finite since $\rho-2N\ge1$ and $p'>2$.
\end{proof}

\begin{lemma}
	\label{lem:A.2}
	For $0<\kappa_0\le1$ and $\abs{k}\ge\kappa_0$, there are constants
	$C_j=C_j(p,\kappa_0)$ such that
	\begin{equation}
		\label{eq:A.2}
		\norm{g_k}_{L^{p'}(\abs{z}\le1)}+\sup_{\abs{z}>1}\abs{g_k(z)}\le C_0\jap{k}^{-2/p'},
		\qquad
		\abs{\nabla_k^j\left[g_1(kz)\right]}\le C_j\abs{k}^{-1}\left(1+\abs{z}^{j-1}\right)\quad(j\ge1),
	\end{equation}
	for $z\in\C\setminus\{0\}$.
\end{lemma}

\begin{proof}
	By \eqref{eq:B.5}, the singular part of $g_1$ at zero is $(2/\pi)\mathrm{e}^{-\mathrm{i}w}\log\abs{w}$
	with a real-analytic remainder. Thus $\abs{g_1(w)}\lesssim1+\abs{\log\abs{w}}$ and
	$\abs{\nabla^j g_1(w)}\lesssim_j\abs{w}^{-j}$ for $0<\abs{w}\le1$ and $j\ge1$.
	At infinity Lemma~\ref{lem:B.1}(i) gives $O_j(\abs{w}^{-1})$ for all $j\ge0$.
	In particular $g_1\in L^{p'}$ since $p'>2$. Scaling gives
	$\norm{g_k}_{L^{p'}(\abs{z}\le1)}\le\abs{k}^{-2/p'}\norm{g_1}_{p'}$.
	For $\abs{z}>1$, $g_1(kz)$ is bounded uniformly when $\kappa_0\le\abs{k}\le1$
	and is $O(\abs{k}^{-1})$ when $\abs{k}\ge1$. This proves the first bound in \eqref{eq:A.2}.
	
	By the chain rule, $\abs{\nabla_k^j[g_1(kz)]}\lesssim_j\abs{z}^j\abs{\nabla^j g_1(kz)}$.
	For $\abs{kz}\le1$ this is $O_j(\abs{k}^{-j})$ and for $\abs{kz}\ge1$ it is
	$O_j(\abs{k}^{-1}\abs{z}^{j-1})$. Since $\abs{k}\ge\kappa_0$, the second bound follows.
\end{proof}

\begin{lemma}
	\label{lem:A.3}
	Let $0<\kappa_0\le1$, and let $\tilde q$ be measurable with $\norm{\tilde q}_{\mathcal Y_N}<\infty$. The constants
	below depend only on $N$, $p$ and $\kappa_0$.
	\begin{enumerate}[label=(\roman*),leftmargin=2em]
		\item For $\abs{k}\ge \kappa_0$, the operator $S_k(\tilde q)$ maps $L^\infty_{-N}(\R^2)$ into $L^\infty(\R^2)$,
		and
		\[
		\norm{S_k(\tilde q)f}_\infty\le C\jap{k}^{-2/p'}\norm{\tilde q}_{\mathcal Y_N}\norm{f}_{L^\infty_{-N}} .
		\]
		For $1\le j\le N+1$, let $\nabla_k^jS_k(\tilde q)$ be the integral operators with kernels
		$\nabla_k^j[g_1(k(x-y))]\,\tilde q(y)$. Then
		\[
		\norm{\nabla_k^jS_k(\tilde q)}_{\mathcal B(L^\infty_{-N})}\le C\abs{k}^{-1}\norm{\tilde q}_{\mathcal Y_N},
		\qquad 1\le j\le N+1 .
		\]
		The map $k\mapsto S_k(\tilde q)\in\mathcal B(L^\infty_{-N})$ is of class $C^N$ on $\C\setminus\{0\}$, and its
		derivatives of orders $1\le j\le N$ are these operators.
		\item $\left(S_k(\tilde q)f\right)(\cdotarg+h)=S_k\left(\tilde q(\cdotarg+h)\right)\left[f(\cdotarg+h)\right]$ for $h\in\C$.
		\item If $q$ satisfies $(\mathrm R_{0,N})$ and $k\neq0$, then $S_k=S_k(q)$ is compact on
		$L^\infty_{-N}(\R^2)$.
	\end{enumerate}
\end{lemma}

\begin{proof}
	(i) For $f\in L^\infty_{-N}$,
	$\norm{\tilde q f}_1+\norm{\tilde q f}_p\le
	\norm{\tilde q}_{\mathcal Y_N}\norm{f}_{L^\infty_{-N}}$.
	Splitting the convolution at $\abs{x-y}=1$ and applying H\"older's
	inequality and \eqref{eq:A.2} gives the first bound.
	For $1\le j\le N+1$, \eqref{eq:A.2} and Peetre's inequality give
	\[
	\abs{\int_{\R^2}\nabla_k^j\left[g_1(k(x-y))\right]\tilde q(y)f(y)\dm(y)}
	\le C\abs{k}^{-1}\jap{x}^{j-1}\int_{\R^2}\jap{y}^{N+j-1}\abs{\tilde q(y)}\dm(y)\,\norm{f}_{L^\infty_{-N}},
	\]
	and $j-1\le N$, $N+j-1\le2N$.

	For $\abs{k}\ge\kappa_0$ and $\abs{h}<\kappa_0/2$, apply
	Taylor's formula along $[k,k+h]$ to the kernels off the diagonal.
	For each kernel derivative of order $0\le m<N$, the remainder after
	the linear term defines an operator of norm $O(\abs{h}^2)$ by the
	preceding estimate with $j=m+2\le N+1$ and $\kappa_0/2$ in place of
	$\kappa_0$. This identifies the Fr\'echet derivatives through order $N$.
	For $m=N$ the bound with $j=N+1$ gives an
	$O(\abs{h})$ difference in operator norm by the mean value theorem.
	Thus $k\mapsto S_k(\tilde q)$ is $C^N$ on $\C\setminus\{0\}$.
	
	(ii) This is the change of variables $y\mapsto y+h$ in the convolution.
	
	(iii) Let $f$ belong to the unit ball of $L^\infty_{-N}$, and put $F=qf$. Then
	$\norm{F}_1+\norm{F}_p\le\norm{q}_{\mathcal Y_N}$. By (i), $u=g_k*F$ is bounded by
	$C\norm{q}_{\mathcal Y_N}$. By \eqref{eq:B.6},
	$\partial_xg_k(x)=-\mathrm{i}k\,g_k(x)+(\pi x)^{-1}$ and $\dbar_xg_k(x)=e_{-k}(x)(\pi\bar x)^{-1}$ in
	$\mathcal D'(\R^2)$, so that $\partial u=-\mathrm{i}k\,u+P_x F$ and
	$\abs{\dbar u}\le\pi^{-1}\abs{\cdotarg}^{-1}*\abs{F}$.
	
	By the Hardy--Littlewood--Sobolev inequality,
	$\nabla u$ is uniformly bounded in
	$L^\infty+L^{\widetilde p}$.
	For $d=\abs{x-y}>0$, it follows that
	\[
	\norm{\nabla u}_{L^{\widetilde p}(B_{2d}(x))}
	\lesssim 1+d^{2/\widetilde p}.
	\]
	Since $\widetilde p>2$, Morrey's inequality yields
	\[
	\abs{u(x)-u(y)}
	\lesssim d^{1-2/\widetilde p}
	\norm{\nabla u}_{L^{\widetilde p}(B_{2d}(x))}
	\lesssim d+d^{1-2/\widetilde p}.
	\]
 Moreover
	$\jap{x}^{-N}\abs{u(x)}\le C\jap{x}^{-N}$ with $N\ge1$. The Arzel\`a--Ascoli
	theorem shows that $\{S_kf\}$ is relatively compact in $L^\infty_{-N}(\R^2)$.
\end{proof}

\begin{lemma}
	\label{lem:A.4}
	Let $q$ satisfy $(\mathrm R_{0,N})$.
	\begin{enumerate}[label=(\roman*),leftmargin=2em]
		\item For every $k\in\C\setminus\{0\}$ the operator $I-S_k$ is invertible on
		$L^\infty_{-N}(\R^2)$, and the normalized CGO solution of \eqref{eq:2.3} is
		$\mu(\cdotarg,k)=(I-S_k)^{-1}1$.
		\item The map $k\mapsto(I-S_k)^{-1}\in\mathcal B(L^\infty_{-N})$ is of class $C^N$ on
		$\C\setminus\{0\}$, and for $0<\kappa_0\le1$ and $0\le j\le N$,
		$\sup_{\abs{k}\ge \kappa_0}\norm{\nabla_k^j(I-S_k)^{-1}}_{\mathcal B(L^\infty_{-N})}<\infty$.
	\end{enumerate}
\end{lemma}

\begin{proof}
	(i) Let $f\in L^\infty_{-N}$ satisfy $f=S_kf$. Then $F=qf\in L^p$, and $f=g_k*F$ is the
	solution in $W^{1,\tilde p}(\R^2)$ of
	$\dbar(\partial+\mathrm{i}k)f=qf$ (see Section~\ref{subsec:B.1}). Since $k$ is not exceptional
	(Theorem~\ref{thm:2.4}(ii)), $f=0$. By Lemma~\ref{lem:A.3}(iii) and the Fredholm
	alternative, $I-S_k$ is invertible. The function $\tilde\mu=(I-S_k)^{-1}1$ satisfies
	$\tilde\mu-1=g_k*(q\tilde\mu)\in W^{1,\tilde p}(\R^2)$ and solves \eqref{eq:2.3}. By uniqueness,
	$\tilde\mu=\mu(\cdotarg,k)$.
	
	(ii) Lemma~\ref{lem:A.3}(i) and smoothness of inversion give $C^N$ dependence on $k$.
	Since $\norm{S_k}\to0$ at infinity, the Neumann series there and continuity on compact annuli
	bound $(I-S_k)^{-1}$ uniformly for $\abs{k}\ge\kappa_0$.
	Differentiating $(I-S_k)(I-S_k)^{-1}=I$ and using the uniform bounds on $\nabla_k^jS_k$
	from Lemma~\ref{lem:A.3}(i) gives the derivative estimates by induction.
\end{proof}

\begin{lemma}
	\label{lem:A.5}
	Let $n\in\N_0$ and let $q$ satisfy $(\mathrm R_{n,N})$. For $k\neq0$ and $\abs{\mathbf m}\le n$, the
	distributional derivative $\mu_{\mathbf m}(\cdotarg,k)=D_x^{\mathbf m}\mu(\cdotarg,k)$ belongs to
	$L^\infty_{-N}(\R^2)$, and
	\begin{equation}
		\label{eq:A.3}
		(I-S_k)\,\mu_{\mathbf m}=\delta_{\mathbf m,0}+\sum_{0\neq\mathbf m'\le\mathbf m}\binom{\mathbf m}{\mathbf m'}\,
		S_k\left(D_x^{\mathbf m'}q\right)\mu_{\mathbf m-\mathbf m'} .
	\end{equation}
	The map $k\mapsto\mu_{\mathbf m}(\cdotarg,k)\in L^\infty_{-N}(\R^2)$ is of class $C^N$ on $\C\setminus\{0\}$,
	$D_x^{\mathbf m}\nabla_k^j\mu=\nabla_k^j\mu_{\mathbf m}$ in $\mathcal D'(\R^2)$, and for $0<\kappa_0\le1$ and
	$0\le j\le N$,
	\[
	\sup_{\abs{k}\ge \kappa_0}\norm{\nabla_k^j\mu_{\mathbf m}(\cdotarg,k)}_{L^\infty_{-N}}<\infty .
	\]
\end{lemma}

\begin{proof}
	Fix $k\ne0$. By density of $C_0^\infty(\R^2)$ in $\mathcal Y_N$ and comparability of $\jap{x+h}$
	with $\jap{x}$ for $\abs{h}\le1$, translations are strongly continuous on $\mathcal Y_N$.
	Since $D_x^{\mathbf m}q\in\mathcal Y_N$ for $\abs{\mathbf m}\le n$, standard difference-quotient
	averaging and induction show that $h\mapsto q(\cdotarg+h)$ is $C^n$ into $\mathcal Y_N$, with
	derivatives $(D_x^{\mathbf m}q)(\cdotarg+h)$.
	
	By Lemma~\ref{lem:A.3}(i), $\tilde q\mapsto S_k(\tilde q)$ is bounded and linear from $\mathcal Y_N$ to $\mathcal
	B(L^\infty_{-N})$. The operator $I-S_k(q)$ is invertible by Lemma~\ref{lem:A.4}(i), so the smoothness of
	inversion and the translation identity in Lemma~\ref{lem:A.3}(ii) give, for $h$ near zero,
	\[
	\mu(\cdotarg+h,k)=(I-S_k(q(\cdotarg+h)))^{-1}1.
	\]
	The right-hand side is $C^n$ in $h$ with values in $L^\infty_{-N}$. Pairing with a compactly supported test
	function identifies its derivatives at $h=0$ with $D_x^{\mathbf m}\mu$ in the sense of distributions.
	Differentiating $(I-S_k(q(\cdotarg+h)))\mu(\cdotarg+h,k)=1$ at $h=0$ now gives \eqref{eq:A.3} by the Leibniz rule.
	
	Applying $(I-S_k)^{-1}$ in \eqref{eq:A.3} gives a recursion in $\abs{\mathbf m}$.
	Lemmas~\ref{lem:A.3}(i) and~\ref{lem:A.4}(ii), applied to the operators in this recursion,
	give $C^N$ dependence on $k$ and uniform derivative bounds for $\abs{k}\ge\kappa_0$ by induction.
	Pairing with a compactly supported test function is continuous on $L^\infty_{-N}$.
	Differentiating the distributional identity $D_x^{\mathbf m}\mu=\mu_{\mathbf m}$ in $k$ therefore gives
	$D_x^{\mathbf m}\nabla_k^j\mu=\nabla_k^j\mu_{\mathbf m}$.
\end{proof}

\begin{theorem}
	\label{thm:A.6}
	Let $n\in\N_0$ and let $q$ satisfy $(\mathrm R_{n,N})$. Then $\bt=\Tmap q\in C^N(\C\setminus\{0\})$, and for
	every $\kappa_0>0$ there is $C$ such that
	\begin{equation}
		\label{eq:A.4}
		\abs{\nabla^j\bt(k)}\le C\abs{k}^{-n},
		\qquad \abs{k}\ge \kappa_0,\ 0\le j\le N .
	\end{equation}
\end{theorem}

\begin{proof}
	We may assume $\kappa_0\le1$. By Lemma~\ref{lem:A.4}(i) and \eqref{eq:2.4},
	$\bt(k)=\int e_k\,q\,\mu(\cdotarg,k)\dm$. The pairing
	$(g,f)\mapsto\int gf\dm$ is bounded on $L^1_N\times L^\infty_{-N}$.
	Since $\jap{\cdotarg}^{2N}q\in L^1$, dominated convergence gives $C^N$ dependence of
	$e_kq$ on $k$ in $L^1_N$, with
	$\partial_k^\alpha\dbar_k^\beta(e_kq)=\mathrm{i}^{\alpha+\beta}x^\alpha\bar x^\beta e_kq$. Together with
	Lemma~\ref{lem:A.5} for $\mathbf m=0$, the Leibniz rule shows that $\bt\in C^N(\C\setminus\{0\})$ and that
	$\partial_k^{j_1}\dbar_k^{j_2}\bt(k)$ is a linear combination of the integrals
	\[
	\int_{\R^2}e_k\,G\dm,
	\qquad
	G=x^\alpha\bar x^\beta\,q\,\partial_k^{j_1-\alpha}\dbar_k^{j_2-\beta}\mu(\cdotarg,k),
	\qquad
	\alpha\le j_1,\ \beta\le j_2 .
	\]
	For $j_1+j_2\le N$, Lemma~\ref{lem:A.5} bounds each mixed derivative of $\mu$ appearing in
	$\dbar_x^lG$ by $C\jap{x}^N$, uniformly for $\abs{k}\ge\kappa_0$ and $0\le l\le n$.
	Since $q\in W^{n,p}_{\mathrm{loc}}$, the weak Leibniz rule gives
	\[
	\abs{\dbar_x^lG(x)}\lesssim\jap{x}^{\alpha+\beta+N}\sum_{j=0}^l\abs{\dbar_x^j q(x)} .
	\]
	Since $\alpha+\beta+N\le2N$, $(\mathrm R_{n,N})$ gives uniform $L^1$
	bounds for $G,\ldots,\dbar_x^n G$. Integrating by parts against
	$\dbar_x e_k=\mathrm{i}\bar k e_k$ gives
	$\abs{\int e_kG\dm}\le\abs{k}^{-n}\norm{\dbar_x^nG}_1$,
	as all terms involving derivatives of a cutoff at radius $R$ vanish
	as $R\to\infty$. This proves \eqref{eq:A.4}.
\end{proof}

\begin{corollary}
	\label{cor:A.7}
	Let $N\ge1$ and $\sigma\ge0$, let $n\ge N+\sigma$ be an integer, and let $q$ satisfy $\Hyp_n$
	with $\rho\ge2N+1$. Then $\bt=\Tmap q\in C^N(\C\setminus\{0\})$, and
	\[
	\abs{\nabla^j\bt(k)}\le C\abs{k}^{-j-\sigma},
	\qquad\abs{k}\ge1,\ 0\le j\le N .
	\]
	In particular, when $N\ge6$, $\bt$ satisfies condition \ref{A3} of Definition~\ref{def:3.7}, equivalently
	condition \ref{B3} of Definition~\ref{def:4.2}, with this $\sigma$.
\end{corollary}

\begin{proof}
	By Lemma~\ref{lem:A.1}, $q$ satisfies $(\mathrm R_{n,N})$. Theorem~\ref{thm:A.6} with $\kappa_0=1$ gives
	the statement, since $\abs{k}^{-n}\le\abs{k}^{-j-\sigma}$ for $\abs{k}\ge1$ and $j\le N$.
\end{proof}
For the nonlinear problem it is useful to keep the stronger low-order
estimates in \eqref{eq:A.4}. Suppose $N\ge6$, $\sigma\ge3$,
$n\ge\max\{N,\sigma+1\}$, and $q$ satisfies $\Hyp_n$ with $\rho\ge2N+1$.
Setting $\sigma_{\mathrm{lin}}=\min\{\sigma,n-N\}$, we have
\begin{equation}
	\label{eq:A.5}
	\abs{k}^j\abs{\nabla^j\bt(k)}
	\lesssim\begin{cases}
		\abs{k}^{-\sigma},&j=0,1,\\
		\abs{k}^{-\sigma_{\mathrm{lin}}},&2\le j\le N ,
	\end{cases}
	\qquad\abs{k}\ge1 .
\end{equation}
Indeed, \eqref{eq:A.4} bounds the left-hand side by $C\abs{k}^{j-n}$.
Only $j=0,1$ enter the weighted integrability estimates, while the
linear estimates allow $\sigma_{\mathrm{lin}}=0$.
As for the linearization in Remark~\ref{rem:2.2}, spatial derivatives
of $q$ give spectral decay and moments give spectral regularity.
For Schwartz potentials satisfying \Hyp, all derivatives of $\bt$
therefore decay rapidly at infinity.

\section{The scattering transform near \texorpdfstring{$k=0$}{k=0}}
\label{app:B}

For subcritical potentials, Proposition~\ref{prop:B.9} gives a logarithmic
gain in the remainder of \eqref{eq:2.16} and estimates its derivatives
through order $N$. For critical potentials, Proposition~\ref{prop:B.11}
determines the leading terms
from the multipole moments of $q\psi_0$ and a real coefficient $b$,
extending \eqref{eq:2.30} beyond $\Kcl$. Corollary~\ref{cor:B.13}
identifies $b$ with the coefficient in Lemma~\ref{lem:2.10} on $\Kcl$.

Following Music \cite[\S4]{Music2014}, we rescale $k$ to a fixed circle
(Lemma~\ref{lem:B.2}). Isolating the rank-one logarithmic term in the
Lippmann--Schwinger operator determines the invertibility criterion at zero energy
(Lemma~\ref{lem:B.7}) and symbol estimates for the remainders.

\paragraph*{Notation.}
Throughout this appendix $q$ satisfies \Hyp. We take $\psi_0,a,c_\infty$ as in
Theorem~\ref{thm:2.4}, with $c_\infty=1$ in the critical case, and set $F_0=q\psi_0$.
Whenever the integral converges, define
\begin{equation}
	\label{eq:B.1}
	M_{m,n}=\int_{\R^2}x^m\bar x^n F_0(x)\dm(x),\qquad m,n\in\N_0 .
\end{equation}
Since $F_0$ is real-valued, $M_{n,m}=\overline{M_{m,n}}$. In particular,
$M_{1,1}\in\R$, and $M_{1,0}$ and $M_{2,0}$ are the dipole and quadrupole moments.
We use the bilinear pairing $\langle f,g\rangle=\int_{\R^2}fg\dm$
whenever $fg\in L^1$. By \eqref{eq:2.19},
$\langle q,\psi_0\rangle=\langle F_0,1\rangle=\frac\pi2a$. For
$k\in\C\setminus\{0\}$ and $\ell\in\R$ we put
\begin{equation}
	\label{eq:B.2}
	\ell_k=\log\abs{k}+\gamma,\qquad
	D(\ell)=c_\infty-a\ell,\qquad
	D_k=D(\ell_k),
\end{equation}
so that the leading term in \eqref{eq:2.16} is $\frac\pi2a/D_k$. In the
subcritical case $D_k=a\left(\log(1/\abs{k})+\lambda\right)$, with $\lambda$
as in \eqref{eq:2.17}. In the critical case $D_k\equiv1$. If $q\in L^p_\rho(\R^2)$ and
$0\le m<\rho-2/p'$, in particular if $0\le m\le\rho-1$, then
\begin{equation}
	\label{eq:B.3}
	\int_{\R^2}\jap{y}^m\log(2+\abs{y})\,\abs{q(y)}\dm(y)<\infty
	\qquad\text{and}\qquad
	\jap{\cdotarg}^mq\in L^p(\R^2),
\end{equation}
by H\"older's inequality, since $(\rho-m)p'>2$. Here $\rho-2/p'>\rho-1$
because $p'>2$.

\subsection{Faddeev Green's function and the Lippmann--Schwinger equation}
\label{subsec:B.1}

For $k\in\C\setminus\{0\}$ let $g_k$ denote the Faddeev Green's function
\cite{Faddeev1965,Siltanen1999} for the operator $\dbar_x(\partial_x+\mathrm{i}k)$, that is, the
convolution kernel for which $u=g_k*f$ is the solution in
$W^{1,\tilde p}(\R^2)$ of $\dbar(\partial+\mathrm{i}k)u=f$, $f\in L^p(\R^2)$
\cite{Nachman1996,MP2018}. In the normalization
$-\Delta+Q$ of \cite{Nachman1996,CMMPSS2015} the corresponding kernel is
$-\frac14g_k$. Since $\mu(\cdotarg,k)-1\in W^{1,\tilde p}(\R^2)$, the
normalized CGO solutions of \eqref{eq:2.3} satisfy the Lippmann--Schwinger
equation
\begin{equation}
	\label{eq:B.4}
	\mu(\cdotarg,k)=1+g_k*\left(q\,\mu(\cdotarg,k)\right).
\end{equation}
We use the entire function $\Ein(z)=\sum_{n\ge1}(-1)^{n-1}z^n/(n\,n!)$ and
the exponential integral $\mathrm{E}_1(z)=\Ein(z)-\log z-\gamma$,
$z\in\C\setminus(-\infty,0]$, of \cite[\S6.2]{DLMF}, and we denote by
\[
g_0(x)=\frac2\pi\log\abs{x}
\]
the logarithmic potential, which satisfies $\dbar\partial g_0=\delta_0$ by
\eqref{eq:1.16}.

\begin{lemma}
	\label{lem:B.1}
	For $w\in\C\setminus\{0\}$ let
	\begin{equation}
		\label{eq:B.5}
		g_1(w)=\frac2\pi\,\mathrm{e}^{-\mathrm{i}w}
		\left(\gamma+\log\abs{w}-\Rea\Ein(-\mathrm{i}w)\right)
		=-\frac2\pi\,\mathrm{e}^{-\mathrm{i}w}\,\Rea\mathrm{E}_1(-\mathrm{i}w).
	\end{equation}
	Here $\Rea\mathrm{E}_1$ is extended continuously across the negative real axis.
	\begin{enumerate}[label=(\roman*),leftmargin=2em]
		\item $g_k(x)=g_1(kx)$ for $k,x\in\C\setminus\{0\}$. On $\C\setminus\{0\}$,
		\begin{equation}
			\label{eq:B.6}
			\partial_wg_1+\mathrm{i}\,g_1=\frac{1}{\pi w},
			\qquad
			\dbar_wg_1=\frac{\mathrm{e}^{-2\mathrm{i}\Rea w}}{\pi\bar w},
		\end{equation}
		and for every integer $j\ge0$ there is $C_j$ such that
		$\abs{\nabla^jg_1(w)}\le C_j\abs{w}^{-1}$ for $\abs{w}\ge1$.
		\item For $k,x\in\C\setminus\{0\}$,
		\begin{equation}
			\label{eq:B.7}
			g_k(x)=g_0(x)+\frac2\pi\,\ell_k+h(kx),
			\qquad
			h(w):=g_1(w)-\frac2\pi\left(\gamma+\log\abs{w}\right),
		\end{equation}
		and $h$ extends to a continuous function on $\C$ with $h(0)=0$.
		\item Let
		\begin{align}
			h^{(1)}(w)&=\frac2\pi\left[-\mathrm{i}w\left(\gamma+\log\abs{w}\right)
			+\frac{\mathrm{i}}{2}\left(w-\bar w\right)\right],
			\label{eq:B.8}\\
			h^{(2)}(w)&=\frac2\pi\left[-\frac{w^2}{2}\left(\gamma+\log\abs{w}\right)
			+\frac{w^2-\abs{w}^2}{2}-\frac{w^2+\bar w^2}{8}\right],
			\label{eq:B.9}
		\end{align}
		and $h^{[1]}=h$, $h^{[2]}=h-h^{(1)}$, $h^{[3]}=h-h^{(1)}-h^{(2)}$. We set $h^{(1)}(0)=h^{(2)}(0)=0$ by continuity. For
		$n\in\{1,2,3\}$, $\varepsilon\in(0,1)$ and every integer $j\ge0$ there is a
		constant $C$ such that
		\begin{equation}
			\label{eq:B.10}
			\abs{\nabla_k^j\left[h^{[n]}(kx)\right]}
			\le C\,\abs{k}^{n-1+\varepsilon-j}\,\jap{x}^{\max\{n-1+\varepsilon,\,j-1\}},
			\qquad 0<\abs{k}\le1,\ x\in\C .
		\end{equation}
	\end{enumerate}
	The function $h^{(1)}$ is odd and $h^{(2)}$ is even.
\end{lemma}

For $n=1$ and $j=0$ in \eqref{eq:B.10}, compare Nachman's estimate
\cite{Nachman1996} as quoted in \cite[Lemma~A.4]{CMMPSS2015}.
\begin{proof}
	(i) Put
	$v(w)=\gamma+\log\abs{w}-\Rea\Ein(-\mathrm{i}w)$.
	Since $\Ein'(z)=(1-\mathrm{e}^{-z})/z$
	and $v$ is real-valued,
	\[
	\partial_wv=\frac{\mathrm{e}^{\mathrm{i}w}}{2w},
	\qquad
	\dbar_wv=\frac{\mathrm{e}^{-\mathrm{i}\bar w}}{2\bar w}.
	\]
	Substituting into
	$g_1=(2/\pi)\mathrm{e}^{-\mathrm{i}w}v$
	gives \eqref{eq:B.6}.
	Both identities hold in $\mathcal D'(\C)$,
	since the boundary terms on $\abs{w}=\rho$
	are $O(\rho\abs{\log\rho})$ as $\rho\downarrow0$.
	
	By \cite[\S6.12(i)]{DLMF},
	$\mathrm{e}^{z}\mathrm{E}_1(z)=O(\abs{z}^{-1})$
	as $\abs{z}\to\infty$, uniformly up to the cut
	from either side. Hence \eqref{eq:B.5} gives
	\[
	\abs{g_1(w)}
	\le\frac2\pi
	\abs{\mathrm{e}^{-\mathrm{i}w}
		\mathrm{E}_1(-\mathrm{i}w)}
	\lesssim\abs{w}^{-1},
	\qquad \abs{w}\ge1.
	\]
	Since all derivatives of the right-hand sides
	of \eqref{eq:B.6} are $O(\abs{w}^{-1})$
	in this region, the derivative estimates
	follow by induction.
	
	For $k\ne0$ set $\widetilde g_k(x)=g_1(kx)$.
	By \eqref{eq:B.6},
	\[
	(\partial_x+\mathrm{i}k)\widetilde g_k
	=\frac1{\pi x},
	\qquad
	\dbar_x(\partial_x+\mathrm{i}k)
	\widetilde g_k=\delta_0.
	\]
	For every $f\in C^\infty_0(\C)$,
	the convolution $\widetilde g_k*f$ and its
	first derivatives are $O(\abs{x}^{-1})$
	at infinity. Thus
	$\widetilde g_k*f\in W^{1,\widetilde p}(\C)$
	since $\widetilde p>2$.
	Uniqueness in this space gives
	$\widetilde g_k=g_k$.
	
	(ii) The decomposition \eqref{eq:B.7} follows
	from (i) and
	$\log\abs{kx}=\log\abs{k}+\log\abs{x}$.
	By \eqref{eq:B.5},
	\begin{equation}
		\label{eq:B.11}
		h(w)=\frac2\pi\left[
		\left(\mathrm{e}^{-\mathrm{i}w}-1\right)
		\left(\gamma+\log\abs{w}\right)
		-\mathrm{e}^{-\mathrm{i}w}
		\Rea\Ein(-\mathrm{i}w)\right].
	\end{equation}
	Hence
	$h(w)=O(\abs{w}(1+\abs{\log\abs{w}}))$
	as $w\to0$, proving continuity at the origin
	with $h(0)=0$.
	
	(iii) Expanding \eqref{eq:B.11} using
	$\Ein(z)=z-z^2/4+O(z^3)$ gives
	\eqref{eq:B.8}--\eqref{eq:B.9}
	and the stated parity properties.
	
	Near zero we have
	\[
	h^{[n]}(w)=A_n(w)
	+(\gamma+\log\abs{w})B_n(w),
	\]
	where $A_n$ and $B_n$ are real-analytic
	and vanish to order at least $n$.
	Together with (i) and the explicit subtracted
	terms, this yields, for $r=\abs{w}$,
	\[
	\abs{\nabla^j h^{[n]}(w)}
	\lesssim
	\begin{cases}
		r^{n-j}(1+\abs{\log r}),
		& 0<r\le1,\\[2mm]
		r^{-1}+r^{n-1-j}(1+\log r),
		& r\ge1.
	\end{cases}
	\]
	
	Set $\sigma=n-1+\varepsilon$ and
	$m=\max\{\sigma,j-1\}$.
	Both bounds imply
	\[
	\abs{\nabla^j h^{[n]}(w)}
	\lesssim
	\abs{w}^{\sigma-j}\jap{w}^{m-\sigma}.
	\]
	For $0<\abs{k}\le1$ and $x\ne0$,
	the chain rule gives
	\[
	\abs{\nabla_k^j[h^{[n]}(kx)]}
	\lesssim
	\abs{k}^{\sigma-j}\abs{x}^{\sigma}
	\jap{kx}^{m-\sigma}
	\le
	\abs{k}^{\sigma-j}\jap{x}^{m},
	\]
	proving \eqref{eq:B.10}.
	For $x=0$ the composition vanishes identically.
\end{proof}
To track the effect of dilations, we follow \cite{MP2018} and write \eqref{eq:B.4} as
$(I-S_k)\mu(\cdotarg,k)=1$, where $S_kf=g_k*(qf)$. We also use the operators
\begin{gather*}
	S_0f=g_0*(qf),\qquad
	\Pi f=\langle q,f\rangle ,\qquad
	H_kf=h_k*(qf),\\
	H^{[n]}_kf=h^{[n]}_k*(qf),\qquad
	H^{(n)}_kf=h^{(n)}_k*(qf),
\end{gather*}
where $h_k(x)=h(kx)$, $h^{[n]}_k(x)=h^{[n]}(kx)$, $h^{(n)}_k(x)=h^{(n)}(kx)$,
and $\Pi f$ is regarded as a constant function. Thus $H_k=H^{[1]}_k$. When the
dependence on the potential is to be stressed we write $S_k(q)$, $S_0(q)$,
$\Pi(q)$, and so on. For functions $\psi$ and $\vartheta$ we denote by
$\psi\otimes\vartheta$ the rank-one operator
$f\mapsto\langle\vartheta,f\rangle\psi$. Thus $\Pi=1\otimes q$. By
\eqref{eq:B.7},
\begin{equation}
	\label{eq:B.12}
	S_k=S_0+\tfrac2\pi\,\ell_k\,\Pi+H_k .
\end{equation}
For $\ell\in\R$ we introduce the zero-energy operators
\begin{equation}
	\label{eq:B.13}
	B(\ell)=I-S_0-\tfrac2\pi\,\ell\,\Pi ,
	\qquad\text{so that}\qquad
	I-S_k=B(\ell_k)-H_k ;
\end{equation}
$B(0)=I-S_0$ is the zero-energy Lippmann--Schwinger operator with the
logarithmic kernel $g_0$. If $s\ge0$, $\jap{\cdotarg}^sq\in L^p(\R^2)$ and
$\int\jap{y}^s\log(2+\abs{y})\abs{q(y)}\dm(y)<\infty$, the integrals defining $S_kf$, $S_0f$, $\Pi f$ and
$H_kf$ converge absolutely at every $x$ for $f\in L^\infty_{-s}$. For $s>0$ this weight admits logarithmic
growth at infinity. At $s=0$ the identities below are understood pointwise, since $S_0f$ may grow like
$\log\abs{x}$. Bounds for the higher-order remainders use the moment hypotheses of
Lemma~\ref{lem:B.5}.

\begin{lemma}
	\label{lem:B.2}
	Let $s\ge0$, assume that $\jap{\cdotarg}^sq\in L^p(\R^2)$ and
	$\int\jap{y}^s\log(2+\abs{y})\abs{q(y)}\dm(y)<\infty$, and for $r>0$ let
	\[
	q^r(x)=r^2q(rx),\qquad (U_rf)(x)=f(rx).
	\]
	Then $q^r$ satisfies the same assumptions, $U_r$ is an isomorphism of
	$L^\infty_{-s}(\R^2)$, and for $k\in\C\setminus\{0\}$ and $\ell\in\R$ the
	following hold.
	\begin{enumerate}[label=(\roman*),leftmargin=2em]
		\item $S_k(q^r)=U_r\,S_{k/r}(q)\,U_r^{-1}$ and
		$H_k(q^r)=U_r\,H_{k/r}(q)\,U_r^{-1}$.
		\item $\Pi(q^r)=U_r\,\Pi(q)\,U_r^{-1}$ and
		$S_0(q^r)=U_r\left(S_0(q)-\tfrac2\pi(\log r)\,\Pi(q)\right)U_r^{-1}$, hence
		\begin{equation}
			\label{eq:B.14}
			B(\ell;q^r)=U_r\,B(\ell-\log r;q)\,U_r^{-1}.
		\end{equation}
		\item With the choice $\psi_0(q^r)=U_r\psi_0(q)$,
		we have $a(q^r)=a$ and
		$c_\infty(q^r)=c_\infty+a\log r$,
		so that
		$D(\ell;q^r)=D(\ell-\log r;q)$.
	\end{enumerate}
	In particular, let $r_k=\mathrm{e}^{-\gamma}/\abs{k}$ and $\kappa=r_kk$, so that
	$\abs{\kappa}=\mathrm{e}^{-\gamma}$ and $\ell_\kappa=0$. Then
	\begin{equation}
		\label{eq:B.15}
		I-S_k(q)=U_{r_k}^{-1}\left(I-S_0(q^{r_k})-H_\kappa(q^{r_k})\right)U_{r_k},
		\qquad
		B(\ell_k;q)=U_{r_k}^{-1}\left(I-S_0(q^{r_k})\right)U_{r_k},
	\end{equation}
	and $D_k=c_\infty(q^{r_k})$ is the denominator in the leading term $\pi a/(2D_k)$ of \eqref{eq:2.16}.
\end{lemma}

\begin{proof}
	The weight bounds follow from $\jap{rx}\asymp_r\jap{x}$.
	In (i) and (ii) substitute $y=z/r$ and use
	$g_k(x-z/r)=g_{k/r}(rx-z)$ and
	$\log\abs{x-z/r}=\log\abs{rx-z}-\log r$, respectively.
	Part (iii) follows from Lemma~\ref{lem:2.12}(ii) and \eqref{eq:2.31}.
	Taking $r=r_k$ gives \eqref{eq:B.15} and $c_\infty(q^{r_k})=D_k$
	by \eqref{eq:B.12}, since $\ell_\kappa=0$ and $-\log r_k=\ell_k$.
\end{proof}

\subsection{Symbol estimates and invertibility
	of the Lippmann--Schwinger operator}
\label{subsec:B.2}

We use the symbol classes of Definition~\ref{def:3.2}.

\begin{lemma}
	\label{lem:B.3}
	Let $\alpha,\beta\in\R$ and let $N\ge0$ be an integer.
	\begin{enumerate}[label=(\roman*),leftmargin=2em]
		\item $\mathcal S^\alpha_N(Y)\subset\mathcal S^\beta_N(Y)$ if $\beta\le\alpha$.
		\item If $f\in\mathcal S^\alpha_N(Y)$, $g\in\mathcal S^\beta_N(Z)$, and
		$Y\times Z\to W$, $(y,z)\mapsto y\cdot z$, is a bounded bilinear map, then
		$f\cdot g\in\mathcal S^{\alpha+\beta}_N(W)$.
		\item $k^m\bar k^n\in\mathcal S^{m+n}_N$ for $m,n\in\mathbb Z$, and
		$\ell_k\in\mathcal S^{-\varepsilon_1}_N$ for every $\varepsilon_1>0$. If $q$ is subcritical, then
		for $\abs{k}$ small $D_k\ge\frac a2\log(1/\abs{k})\ge1$ and
		$\abs{\nabla^j(D_k^{-1})}\le C_j\abs{k}^{-j}D_k^{-1}$, $j\le N$. In particular
		$D_k^{-1}\in\mathcal S^0_N$.
		\item If $A\in\mathcal S^\alpha_N(\mathcal B(Y))$ with $\alpha>0$, then $I-A(k)$ is
		invertible for $\abs{k}$ small, and
		$(I-A)^{-1}-I\in\mathcal S^\alpha_N(\mathcal B(Y))$.
	\end{enumerate}
\end{lemma}

\begin{proof}
	(i) follows from $\abs{k}<1$ and (ii) from the Leibniz rule. For (iii), $k^m\bar k^n$ is homogeneous,
	$\nabla^j\ell_k=O(\abs{k}^{-j})$ for $j\ge1$, and $\ell_k=O_{\varepsilon_1}(\abs{k}^{-\varepsilon_1})$.
	Since $D_k=a(\log(1/\abs{k})+\lambda)$ with $a>0$, it satisfies the stated lower bound near zero.
	Differentiating $D_kD_k^{-1}=1$ and using $\nabla^jD_k=O(\abs{k}^{-j})$ and $D_k\ge1$
	gives $\abs{\nabla^j(D_k^{-1})}\lesssim_j\abs{k}^{-j}D_k^{-1}$ by induction.
	
	(iv) Since $\norm{A(k)}=O(\abs{k}^\alpha)$, the inverse exists and is uniformly bounded near zero.
	The identity $(I-A)^{-1}-I=(I-A)^{-1}A$ gives the zeroth-order bound.
	Differentiating $(I-A)(I-A)^{-1}=I$ gives
	$\norm{\nabla^j(I-A)^{-1}}\lesssim\abs{k}^{\alpha-j}$ for $1\le j\le N$
	by induction and the symbol bounds on $A$.
\end{proof}

\begin{remark}
	\label{rem:B.4}
	Let $\mathbb A=\{\kappa\in\C:\tfrac12\le\abs{\kappa}\le2\}$. By the chain rule,
	a $C^N$ function $f$ on a punctured disc belongs to $\mathcal S^\alpha_N$ if and only if
	\[
	\sup_{r\ge R_0}\ r^{\alpha}\,\norm{f(\cdotarg/r)}_{C^N(\mathbb A)}<\infty
	\]
	for some $R_0>0$. Since $\bt(\kappa/r)=\Tmap(q^r)(\kappa)$ by Lemma~\ref{lem:2.12}(ii),
	a symbol remainder of order $\alpha$ is equivalent to a $C^N(\mathbb A)$ remainder of
	order $r^{-\alpha}$ for the dilated data of Lemma~\ref{lem:B.2}. Taking
	$r=\tau^{1/3}$ gives the derivative bounds for the rescaled data in Remark~\ref{rem:2.14}.
\end{remark}

\begin{lemma}
	\label{lem:B.5}
	Let $s>0$ and let $N\ge0$ be an integer, and assume that
	$\jap{\cdotarg}^sq\in L^p(\R^2)$ and
	$\int\jap{y}^{2s}\log(2+\abs{y})\abs{q(y)}\dm(y)<\infty$.
	\begin{enumerate}[label=(\roman*),leftmargin=2em]
		\item $S_0$ is compact on $L^\infty_{-s}(\R^2)$, its range consists of
		continuous functions, and for $f\in L^\infty_{-s}(\R^2)$
		\begin{equation}
			\label{eq:B.16}
			S_0f(x)=\tfrac2\pi\,\langle q,f\rangle\log\abs{x}+o(1),
			\qquad\abs{x}\to\infty .
		\end{equation}
		Moreover $\langle qg,S_0f\rangle=\langle qf,S_0g\rangle$ for
		$f,g\in L^\infty_{-s}(\R^2)$, the double integral being absolutely convergent.
		\item Let $n\in\{1,2,3\}$ and $\varepsilon\in(0,1)$, and set
		$m=\max\{n-1+\varepsilon,N\}$. If $m\le s$, then
		$H^{[n]}_k\in\mathcal S^{n-1+\varepsilon}_N(\mathcal B(L^\infty_{-s}))$, and the
		derivatives $\nabla^jH^{[n]}_k$ are the integral operators whose kernels are the
		corresponding derivatives of $h^{[n]}(k(x-y))q(y)$. For measurable functions $f,g$
		independent of $k$, it suffices for the scalar pairing that
		$\int\jap{x}^m(\abs{g(x)}+\abs{q(x)f(x)})\dm(x)<\infty$, with no restriction
		$m\le s$. Under this moment condition $\langle g,H^{[n]}_kf\rangle\in\mathcal S^{n-1+\varepsilon}_N$.
		\item For $n\in\{1,2,3\}$ let
		$e^{[n]}_k(x)=e_k(x)-\sum_{m=0}^{n-1}\left(2\mathrm{i}\Rea(kx)\right)^m/m!$.
		Then
		\[
		\abs{\nabla^j_ke^{[n]}_k(x)}\le C_j\abs{k}^{n-j}\jap{x}^{\max\{n,j\}},
		\qquad 0\le j\le N,\quad 0<\abs{k}\le1.
		\]
		If $s'\ge0$, $f\in\mathcal S^\alpha_N(L^\infty_{-s'})$ and $\int\jap{x}^{\max\{n,N\}+s'}\abs{g}\dm<\infty$, then
		$\langle e^{[n]}_k\,g,f(k)\rangle\in\mathcal S^{n+\alpha}_N$.
	\end{enumerate}
\end{lemma}

\begin{proof}
	(i) Write $X=L^\infty_{-s}(\R^2)$ and $F=qf$.
	By hypothesis,
	\[
	\norm{F}_p+
	\int\log(2+\abs{y})\abs{F(y)}\dm(y)
	\lesssim\norm{f}_X.
	\]
	Splitting at $\abs{x-y}=1$ and applying
	H\"older's inequality near the diagonal gives
	\[
	(\abs{g_0}*\abs{F})(x)
	\lesssim\log(2+\abs{x})\norm{f}_X.
	\]
	Thus $S_0f=g_0*F$ converges absolutely, and
	\eqref{eq:B.16} follows as in the proof of
	\eqref{eq:2.22}, with $4F$ in place of $4q\psi_0$.
	
	Since $\partial S_0f=P_xF$ and
	$\dbar S_0f=\overline{P_x\bar F}$,
	the Cauchy transform estimate
	\cite[Lemma~2.1(i)]{MP2018} gives
	\[
	\norm{\nabla S_0f}_{\tilde p}
	\lesssim\norm{F}_p
	\lesssim\norm{f}_X.
	\]
	By Morrey's inequality, the image of the unit
	ball of $X$ is equicontinuous on compact sets.
	The logarithmic bound above gives
	\[
	\sup_{\norm{f}_X\le1}
	\jap{x}^{-s}\abs{S_0f(x)}
	\to0
	\qquad\text{as }\abs{x}\to\infty.
	\]
	The Arzel\`a--Ascoli theorem therefore yields
	compactness on $X$.
	The same convolution bound gives
	\[
	\int\abs{qg}
	\bigl(\abs{g_0}*\abs{qf}\bigr)\dm
	\lesssim\norm{f}_X\norm{g}_X.
	\]
	The symmetry of the pairing follows from
	Fubini's theorem and the evenness of $g_0$.
	
	(ii) Put $\sigma=n-1+\varepsilon$ and
	$m=\max\{\sigma,N\}$, and define
	\[
	K(k)F(x)=\int
	h^{[n]}(k(x-y))F(y)\dm(y).
	\]
	By \eqref{eq:B.10} and Peetre's inequality,
	for $0\le j\le N+1$,
	\[
	\abs{\nabla_k^j[h^{[n]}(k(x-y))]}
	\lesssim
	\abs{k}^{\sigma-j}\jap{x}^m\jap{y}^m,
	\]
	since $\max\{\sigma,j-1\}\le m$.
	The kernel and its derivatives vanish on
	the diagonal.
	
	The corresponding integral operators from
	$L^1_m$ to $L^\infty_{-m}$ thus have norms
	bounded by $C\abs{k}^{\sigma-j}$.
	On compact subdiscs of $0<\abs{k}<1$,
	the bound through order $N+1$ justifies
	Taylor expansion in operator norm, as in
	Lemma~\ref{lem:A.3}(i). Hence
	\[
	K\in\mathcal S_N^\sigma
	\bigl(\mathcal B(L^1_m,L^\infty_{-m})\bigr),
	\]
	with derivatives given by the differentiated
	kernels.
	If $m\le s$, multiplication by $q$ maps
	$X$ boundedly into $L^1_m$, since
	\[
	\norm{qf}_{L^1_m}
	\le\norm{f}_X
	\int\jap{y}^{m+s}\abs{q(y)}\dm(y)
	\lesssim\norm{f}_X.
	\]
	As $L^\infty_{-m}\hookrightarrow X$,
	the asserted operator estimate follows from
	$H_k^{[n]}f=K(k)(qf)$.
	For $g,qf\in L^1_m$, the scalar assertion
	follows directly from the continuous pairing
	between $L^1_m$ and $L^\infty_{-m}$,
	independently of the restriction $m\le s$.
	
	(iii) Taylor's formula for
	$\mathrm{e}^{\mathrm{i}\theta}$,
	with $\theta=2\Rea(kx)$, gives
	\[
	\abs{\nabla_k^j e_k^{[n]}(x)}
	\lesssim
	\begin{cases}
		\abs{k}^{n-j}\abs{x}^n,
		& j<n,\\[1mm]
		\abs{x}^j,
		& j\ge n.
	\end{cases}
	\]
	This yields the stated estimate for
	$0<\abs{k}\le1$.
	Under the assumed moment condition,
	dominated convergence gives
	\[
	e_k^{[n]}g\in\mathcal S_N^n(L^1_{s'}).
	\]
	Applying Lemma~\ref{lem:B.3}(ii) to the
	continuous bilinear pairing
	$L^1_{s'}\times L^\infty_{-s'}\to\C$
	yields
	$\langle e_k^{[n]}g,f(k)\rangle
	\in\mathcal S_N^{n+\alpha}$.
\end{proof}
To invert $B(\ell)$ in \eqref{eq:B.13}, we first prove a uniqueness result
for solutions of $L_q f=0$ that tend to zero at infinity.

\begin{lemma}
	\label{lem:B.6}
	Let $f\in C(\R^2)\cap W^{2,p}_{\mathrm{loc}}(\R^2)$ satisfy $L_qf=0$ and
	$f(x)\to0$ as $\abs{x}\to\infty$. Then $f\equiv0$.
\end{lemma}

\begin{proof}
	It suffices to treat real $f$. By positivity, continuity and
	\eqref{eq:2.20}, $\inf\psi_0>0$. Local elliptic regularity gives
	$\psi_0\in W^{2,p}_{\mathrm{loc}}$ since $\Delta\psi_0=4q\psi_0$.
	Thus $f,\psi_0\in W^{1,\tilde p}_{\mathrm{loc}}$, with $\tilde p>2$,
	and $g=f/\psi_0$ is continuous, belongs to $H^1_{\mathrm{loc}}$ and
	tends to zero at infinity. The weak product rule gives
	\[
	\nabla\cdot(\psi_0^2\nabla g)
	=\nabla\cdot(\psi_0\nabla f-f\nabla\psi_0)
	=\psi_0\Delta f-f\Delta\psi_0=0 .
	\]
	On each disc $B_R$, $\psi_0^2$ is bounded above and below by positive
	constants. The weak maximum principle \cite[Theorem~8.1]{GT2001}
	applied to $\pm g$ yields
	$\sup_{B_R}\abs{g}\le\max_{\partial B_R}\abs{g}\to0$
	as $R\to\infty$.
\end{proof}

\begin{lemma}
	\label{lem:B.7}
	Let $s>0$ and assume the decay hypotheses of Lemma~\ref{lem:B.5} for this $s$. Then
	$\psi_0\in L^\infty_{-s}(\R^2)$, $\langle F_0,f\rangle$ is defined for
	$f\in L^\infty_{-s}(\R^2)$, and for every $\ell\in\R$ the following hold.
	\begin{enumerate}[label=(\roman*),leftmargin=2em]
		\item $B(\ell)\psi_0=D(\ell)$, and $\langle F_0,B(\ell)f\rangle=D(\ell)\,\langle q,f\rangle$
		for $f\in L^\infty_{-s}(\R^2)$.
		\item $B(\ell)$ is invertible on $L^\infty_{-s}(\R^2)$ if and only if
		$D(\ell)\neq0$.
		\item If $D(\ell)\ne0$, then for every $g\in L^\infty_{-s}(\R^2)$
		\begin{equation}
			\label{eq:B.17}
			B(\ell)^{-1}1=\frac{\psi_0}{D(\ell)},
			\qquad
			\langle q,B(\ell)^{-1}g\rangle=\frac{\langle F_0,g\rangle}{D(\ell)} .
		\end{equation}
		\item If $q$ is subcritical, there is $\Gamma_\infty\in\mathcal B(L^\infty_{-s})$,
		independent of $\ell$, such that
		\begin{equation}
			\label{eq:B.18}
			B(\ell)^{-1}=\Gamma_\infty+\frac{2}{\pi a}\,\frac{1}{D(\ell)}\,\psi_0\otimes F_0
			\qquad\text{whenever }D(\ell)\ne0 .
		\end{equation}
		If $q$ is critical, then $B(\ell)$ is invertible for every $\ell\in\R$, and
		\begin{equation}
			\label{eq:B.19}
			B(\ell)^{-1}=B(0)^{-1}+\frac2\pi\,\ell\,\psi_0\otimes F_0 .
		\end{equation}
		\item If $D(\ell)\ne0$, then
		$\langle q\,B(\ell)^{-1}g,g'\rangle=\langle q\,B(\ell)^{-1}g',g\rangle$ for all
		$g,g'\in L^\infty_{-s}(\R^2)$.
	\end{enumerate}
\end{lemma}

By Lemma~\ref{lem:B.2}, $I-S_0(q^r)$ is therefore invertible exactly
when $c_\infty(q^r)\ne0$. Its inverse sends $1$ to
$\psi_0(q^r)/c_\infty(q^r)$ and is conjugate to $B(-\log r)^{-1}$.

\begin{proof}
	By \eqref{eq:2.14} and the continuity of $\psi_0$,
	$0<\psi_0\le C\log(2+\abs{x})$, so $\psi_0\in L^\infty_{-s}(\R^2)$ and
	$\int\jap{y}^s\abs{F_0}\dm<\infty$.
	
	(i) Since $\psi_0-S_0\psi_0=c_\infty$ and $\langle q,\psi_0\rangle=\pi a/2$,
	$B(\ell)\psi_0=c_\infty-a\ell=D(\ell)$. By the symmetry in Lemma~\ref{lem:B.5}(i),
	$\langle F_0,(I-S_0)f\rangle=\langle qf,\psi_0-S_0\psi_0\rangle=c_\infty\langle q,f\rangle$.
	Subtracting the rank-one term gives $\langle F_0,B(\ell)f\rangle=D(\ell)\langle q,f\rangle$.
	
	(ii) By Lemma~\ref{lem:B.5}(i), $B(\ell)-I$ is compact, so $B(\ell)$ is
	invertible if and only if it is injective. If $D(\ell)=0$, then
	$\psi_0\in\ker B(\ell)$ by (i). Conversely, let $D(\ell)\neq0$ and $B(\ell)f=0$.
	By (i), $\langle q,f\rangle=0$, so $f=S_0f$. By Lemma~\ref{lem:B.5}(i),
	$f$ is continuous and $f(x)\to0$ as $\abs{x}\to\infty$. Moreover,
	$\dbar\partial f=qf$, so that $L_qf=0$ and $f\in W^{2,p}_{\mathrm{loc}}$. Hence
	$f=0$ by Lemma~\ref{lem:B.6}.
	
	(iii) The first identity follows from (i). The second follows by applying (i)
	to $f=B(\ell)^{-1}g$.
	
	(iv) For $D(\ell_1)D(\ell)\ne0$, the resolvent identity and \eqref{eq:B.17} give
	\[
	B(\ell)^{-1}-B(\ell_1)^{-1}
	=B(\ell)^{-1}\,\tfrac2\pi(\ell-\ell_1)\Pi\,B(\ell_1)^{-1}
	=\tfrac2\pi\,\frac{\ell-\ell_1}{D(\ell)D(\ell_1)}\,\psi_0\otimes F_0 .
	\]
	In the subcritical case fix $\ell_1$ with $D(\ell_1)=1$. Since $a(\ell-\ell_1)=1-D(\ell)$, the identity gives
	\eqref{eq:B.18} for every $D(\ell)\ne0$, with
	$\Gamma_\infty=B(\ell_1)^{-1}-\frac{2}{\pi a}\psi_0\otimes F_0$.
	This is a bounded operator by (ii) and $\int\jap{y}^s\abs{F_0(y)}\dm(y)<\infty$.
	Consequently, for fixed $q,s$ and each $d>0$, $\sup_{\abs{D(\ell)}\ge d}\norm{B(\ell)^{-1}}<\infty$.
	In the critical case $D\equiv1$, and taking $\ell_1=0$ gives \eqref{eq:B.19}.
	
	(v) Let $f=B(\ell)^{-1}g$ and $h=B(\ell)^{-1}g'$. Then
	\[
	\langle qh,g\rangle
	=\langle qh,f\rangle-\langle qh,S_0f\rangle
	-\tfrac2\pi\,\ell\,\langle q,h\rangle\langle q,f\rangle ,
	\]
	which is symmetric in $(f,h)$ by Lemma~\ref{lem:B.5}(i). Hence
	$\langle qh,g\rangle=\langle qf,g'\rangle$.
\end{proof}

\begin{lemma}
	\label{lem:B.8}
	Under the hypotheses of Lemma~\ref{lem:B.7}, there is
	$k_0>0$ such that, for $0<\abs{k}<k_0$, $D_k\ne0$, the operator
	$I-B(\ell_k)^{-1}H_k$ is invertible on $L^\infty_{-s}(\R^2)$, and the
	normalized CGO solution is given by
	\begin{equation}
		\label{eq:B.20}
		\mu(\cdotarg,k)=\frac{1}{D_k}\left(I-B(\ell_k)^{-1}H_k\right)^{-1}\psi_0 ;
	\end{equation}
	it is the unique solution in $L^\infty_{-s}(\R^2)$ of
	$\mu=B(\ell_k)^{-1}\left(1+H_k\mu\right)$. Moreover,
	\begin{equation}
		\label{eq:B.21}
		\bt(k)=\frac\pi2\,\frac{a}{D_k}
		+\frac{1}{D_k}\,\langle F_0,H_k\mu(\cdotarg,k)\rangle
		+\langle(e_k-1)\,q,\mu(\cdotarg,k)\rangle .
	\end{equation}
\end{lemma}

\begin{proof}
	Let $\varepsilon=\min\{s,\frac12\}$. By Lemma~\ref{lem:B.5}(ii) with
	$n=1$ and $N=0$, $\norm{H_k}_{\mathcal B(L^\infty_{-s})}\le C\abs{k}^\varepsilon$.
	In the subcritical case $D_k\to+\infty$ as $k\to0$, and \eqref{eq:B.18}
	gives $\norm{B(\ell_k)^{-1}}\le C$ for $\abs{k}$ small. In the critical case
	\eqref{eq:B.19} gives $\norm{B(\ell_k)^{-1}}\le C(1+\abs{\ell_k})$.
	In both cases $\norm{B(\ell_k)^{-1}H_k}\le\frac12$ for $\abs{k}$ small, so that
	$I-S_k=B(\ell_k)\left(I-B(\ell_k)^{-1}H_k\right)$ is invertible on
	$L^\infty_{-s}(\R^2)$. Since $W^{1,\tilde p}(\R^2)\subset L^\infty(\R^2)$, the
	normalized CGO solution belongs to $L^\infty_{-s}(\R^2)$ and, by
	\eqref{eq:B.4}, it is the unique solution of $(I-S_k)\mu=1$ in this space. Thus $\mu=\left(I-B(\ell_k)^{-1}H_k\right)^{-1}B(\ell_k)^{-1}1$, which is
	\eqref{eq:B.20} by \eqref{eq:B.17}. Applying $\langle q,\cdotarg\rangle$ to
	$\mu=B(\ell_k)^{-1}(1+H_k\mu)$ and using \eqref{eq:B.17} we find
	$\langle q,\mu\rangle=\left(\frac\pi2a+\langle F_0,H_k\mu\rangle\right)/D_k$.
	Since $\bt(k)=\langle e_kq,\mu\rangle=\langle q,\mu\rangle+\langle(e_k-1)q,\mu\rangle$
	by \eqref{eq:2.4}, this is \eqref{eq:B.21}.
\end{proof}

\subsection{Subcritical potentials}
\label{subsec:B.3}

\begin{proposition}
	\label{prop:B.9}
	Let $N\ge1$ be an integer, and let $q$ be subcritical and satisfy \Hyp{} with
	$\rho\ge2N+1$. Then there is $k_0>0$ such that $\bt$ is of class $C^N$ on
	$\{0<\abs{k}<k_0\}$ and
	\begin{equation}
		\label{eq:B.22}
		\bt(k)=\frac{\pi}{2}\,\frac{a}{c_\infty-a\left(\log\abs{k}+\gamma\right)}+R(k)
		=\frac{\pi}{2}\,\frac{1}{\log(1/\abs{k})+\lambda}+R(k),
	\end{equation}
	where, for every $\varepsilon\in(0,1)$ and $0\le j\le N$,
	\begin{equation}
		\label{eq:B.23}
		\abs{\nabla^jR(k)}\le C_{\varepsilon}\,\frac{\abs{k}^{\varepsilon-j}}{\log(1/\abs{k})},
		\qquad 0<\abs{k}<k_0 .
	\end{equation}
	In particular $R\in\mathcal S^\varepsilon_N$ for every $\varepsilon\in(0,1)$.
\end{proposition}

\begin{proof}
	Take $s=N$ and $0<\varepsilon<1$. Since $2N\le\rho-1$,
	\eqref{eq:B.3} gives the moment assumptions in
	Lemmas~\ref{lem:B.5}--\ref{lem:B.8}. By Lemma~\ref{lem:B.5}(ii)
	with $n=1$ and $\max\{\varepsilon,N\}=N$,
	$H_k\in\mathcal S_N^\varepsilon(\mathcal B(L^\infty_{-s}))$.
	By \eqref{eq:B.18} and Lemma~\ref{lem:B.3}(iii),
	$B(\ell_k)^{-1}=\Gamma_\infty+\tfrac{2}{\pi a}D_k^{-1}\psi_0\otimes F_0$ belongs to
	$\mathcal S^0_N(\mathcal B(L^\infty_{-s}))$. Hence
	$B(\ell_k)^{-1}H_k\in\mathcal S^\varepsilon_N(\mathcal B(L^\infty_{-s}))$, and by
	Lemma~\ref{lem:B.3}(iv),
	\[
	\tilde\mu(\cdotarg,k):=\left(I-B(\ell_k)^{-1}H_k\right)^{-1}\psi_0
	\in\mathcal S^0_N(L^\infty_{-s}).
	\]
	By \eqref{eq:B.20}, $\mu=D_k^{-1}\tilde\mu$, and by \eqref{eq:B.21} the
	remainder in \eqref{eq:B.22} is
	\[
	R(k)=\frac{1}{D_k^2}\,\langle F_0,H_k\tilde\mu\rangle
	+\frac{1}{D_k}\,\langle e^{[1]}_k\,q,\tilde\mu\rangle .
	\]
	Here $\langle F_0,H_k\tilde\mu\rangle\in\mathcal S^\varepsilon_N$ by
	Lemma~\ref{lem:B.3}(ii), and
	$\langle e^{[1]}_kq,\tilde\mu\rangle\in\mathcal S^1_N\subset\mathcal S^\varepsilon_N$ by
	Lemma~\ref{lem:B.5}(iii), applied with $g=q$, $n=1$ and $s'=s$, since
	$\max\{1,N\}+s=2N$. As $\abs{\nabla^j(D_k^{-1})}\le C\abs{k}^{-j}D_k^{-1}$ and
	$D_k\ge\frac a2\log(1/\abs{k})\ge1$ (Lemma~\ref{lem:B.3}(iii)), the Leibniz
	rule gives \eqref{eq:B.23}, and $\bt$ inherits the regularity of $\tilde\mu$.
\end{proof}

\begin{remark}
	\label{rem:B.10}
	\begin{enumerate}[label=(\alph*),leftmargin=2em]
		\item Keeping one more term in the argument above one obtains, under the
		same hypotheses,
		\begin{equation}
			\label{eq:B.24}
			\bt(k)=\frac{\frac\pi2a+2\mathrm{i}\Rea(M_{1,0}k)}{D_k}+R'(k),
		\end{equation}
		with $\abs{\nabla^j R'(k)}\le C_\eta\abs{k}^{2-\eta-j}/\log(1/\abs{k})$
		for every $0<\eta<1$ and $0\le j\le N$. Fix $\eta$ and choose $1-\eta/2<\varepsilon<1$.
		With $s=N$ as above, Lemma~\ref{lem:B.3}(iv) gives
		$\tilde\mu=\psi_0+\tilde\nu$ with
		$\tilde\nu\in\mathcal S_N^\varepsilon(L^\infty_{-s})$. Oddness of $h^{(1)}$ gives
		$\langle F_0,H_k^{(1)}\psi_0\rangle=0$ by exchanging $x$ and $y$ in the double integral.
		Hence $\langle F_0,H_k\psi_0\rangle=\langle F_0,H_k^{[2]}\psi_0\rangle\in\mathcal S_N^{1+\varepsilon}$
		by the scalar pairing estimate in Lemma~\ref{lem:B.5}(ii), which also
		applies when $N=1$ and $1+\varepsilon>s$. By part~(iii) of that lemma,
		$\langle e_k^{[1]},F_0\rangle=2\mathrm{i}\Rea(M_{1,0}k)+\langle e_k^{[2]},F_0\rangle$
		with $\langle e_k^{[2]},F_0\rangle\in\mathcal S_N^2$. The required moments of $F_0$ have
		order at most $\max\{2,N\}\le2N$ and follow from \eqref{eq:B.3} and $\psi_0=O(\log(2+\abs{x}))$.
		The terms containing $\tilde\nu$ have orders $2\varepsilon$ and $1+\varepsilon$, both at least $2-\eta$.
		Keeping a factor $D_k^{-1}$ in each remainder term of \eqref{eq:B.21} and applying
		Lemma~\ref{lem:B.3}(iii) gives the stated logarithmic gain through order $N$.
		\item The correction term in \eqref{eq:B.24} is consistent with
		Lemma~\ref{lem:2.12}(i). Replacing $q$ by $q(\cdotarg+h)$ replaces
		$M_{1,0}$ by $M_{1,0}-\frac\pi2ah$ and multiplies $\bt$ by
		$e_{-h}(k)=1-2\mathrm{i}\Rea(hk)+O(\abs{k}^2)$. In particular, in the subcritical
		case $M_{1,0}$ can be made to vanish by a translation.
	\end{enumerate}
\end{remark}

\subsection{Critical potentials}
\label{subsec:B.4}

In the critical case $a=0$, $c_\infty=1$, $D_k\equiv1$, $\psi_0$ is bounded,
and $\int F_0\dm=\langle q,\psi_0\rangle=0$.

\begin{proposition}
	\label{prop:B.11}
	Let $N\ge0$ be an integer, and let $q$ be critical and satisfy \Hyp{} with
	$\rho\ge2\max\{N,2\}+1$. All remainder estimates below hold for every $0<\varepsilon<1$.
	\begin{enumerate}[label=(\roman*),leftmargin=2em]
		\item As $k\to0$,
		\begin{equation}
			\label{eq:B.25}
			\bt(k)=2\mathrm{i}\Rea(M_{1,0}k)+R_1(k),\qquad R_1\in\mathcal S^{2-\varepsilon}_N .
		\end{equation}
		\item Suppose that $M_{1,0}=0$. Then there is a unique
		$\psi_1\in C(\R^2)\cap W^{2,p}_{\mathrm{loc}}(\R^2)$ with $L_q\psi_1=0$ and
		$\psi_1(x)-x\to0$ as $\abs{x}\to\infty$. The number
		\begin{equation}
			\label{eq:B.26}
			b:=-\frac{1}{2\pi}\int_{\R^2}\bar x\,q(x)\,\psi_1(x)\dm(x)
		\end{equation}
		is real, and
		\begin{equation}
			\label{eq:B.27}
			\bt(k)=-\Rea\left(M_{2,0}k^2\right)+2\pi b\,\abs{k}^2+R_2(k),
			\qquad R_2\in\mathcal S^{2+\varepsilon}_N .
		\end{equation}
		In particular, if $M_{2,0}$ also vanishes, then $\bt(k)=2\pi b\,\abs{k}^2+R_2(k)$,
		with $\abs{\nabla^jR_2(k)}\le C_\varepsilon\abs{k}^{2+\varepsilon-j}$ near $k=0$
		for $0\le j\le N$.
	\end{enumerate}
\end{proposition}

\begin{proof}
Fix $\varepsilon\in(0,1)$ and choose
$0<\varepsilon_1<\widetilde\varepsilon<1$ such that
\[
2(1-\widetilde\varepsilon)+\varepsilon_1
\le\min\{\varepsilon,1-\varepsilon\}.
\]
Put $s=\max\{N,2\}$. Since $2s\le\rho-1$,
\eqref{eq:B.3} gives the hypotheses of
Lemmas~\ref{lem:B.5}--\ref{lem:B.8}
and a finite logarithmic moment of order $2s$ for $q$.

For $n=1,2$, the operator estimates in
Lemma~\ref{lem:B.5}(ii) apply since
\[
\max\{n-1+\widetilde\varepsilon,N\}\le s.
\]
The third-order kernel remainder occurs only in a
scalar pairing with $F_0$ in both variables, for which
$\max\{2+\widetilde\varepsilon,N\}\le2s$ suffices.

The exponential remainders in
Lemma~\ref{lem:B.5}(iii) require moments of orders
\[
\max\{1,N\}+s,\qquad
\max\{3,N\},\qquad
\max\{2,N\}+1,
\]
all bounded by $2s$. By
	\eqref{eq:B.19} and Lemma~\ref{lem:B.3}(iii),
	\[
	B(\ell_k)^{-1}=B(0)^{-1}+\tfrac2\pi\,\ell_k\,\psi_0\otimes F_0
	\in\mathcal S^{-\varepsilon_1}_N(\mathcal B(L^\infty_{-s})),
	\]
	and by Lemma~\ref{lem:B.5}(ii),
	$H_k\in\mathcal S^{\tilde\varepsilon}_N(\mathcal B(L^\infty_{-s}))$ and
	$H^{[2]}_k\in\mathcal S^{1+\tilde\varepsilon}_N(\mathcal B(L^\infty_{-s}))$. By
	Lemma~\ref{lem:B.8}, $\mu=\psi_0+\nu$ with
	\begin{equation}
		\label{eq:B.28}
		\nu=\left(I-B(\ell_k)^{-1}H_k\right)^{-1}B(\ell_k)^{-1}H_k\psi_0 ,
	\end{equation}
	and by Lemma~\ref{lem:B.3}, $\nu\in\mathcal S^{\tilde\varepsilon-\varepsilon_1}_N(L^\infty_{-s})$.
	
	(i) By \eqref{eq:B.21} with $a=0$ and $D_k=1$,
	\[
	\bt(k)=\langle F_0,H_k\psi_0\rangle+\langle e^{[1]}_k,F_0\rangle
	+\langle F_0,H_k\nu\rangle+\langle e^{[1]}_kq,\nu\rangle .
	\]
	As in Remark~\ref{rem:B.10}(a), $\langle F_0,H^{(1)}_k\psi_0\rangle=0$ because
	$h^{(1)}$ is odd, hence
	$\langle F_0,H_k\psi_0\rangle=\langle F_0,H^{[2]}_k\psi_0\rangle\in\mathcal S^{1+\tilde\varepsilon}_N$.
	Next, $\langle e^{[1]}_k,F_0\rangle=2\mathrm{i}\Rea(M_{1,0}k)+\langle e^{[2]}_k,F_0\rangle$
	with $\langle e^{[2]}_k,F_0\rangle\in\mathcal S^2_N$ (Lemma~\ref{lem:B.5}(iii)
	with $f=\psi_0$ and $s'=0$). The last two terms belong to
	$\mathcal S^{2\tilde\varepsilon-\varepsilon_1}_N$ and $\mathcal S^{1+\tilde\varepsilon-\varepsilon_1}_N$. Since
	$2\tilde\varepsilon-\varepsilon_1\ge2-\varepsilon$, this proves \eqref{eq:B.25}.
	
	(ii) \emph{Construction of $\psi_1$.}
	Let $\psi_1=B(0)^{-1}x$, where
	$x\in L^\infty_{-1}\subset L^\infty_{-s}$. By \eqref{eq:B.17} with $\ell=0$,
	$\langle q,\psi_1\rangle=\langle F_0,x\rangle=M_{1,0}=0$, so that
	$\psi_1-x=S_0\psi_1=o(1)$ at infinity by \eqref{eq:B.16}. As in the
	proof of Lemma~\ref{lem:B.7}(ii), $\psi_1\in C(\R^2)\cap
	W^{2,p}_{\mathrm{loc}}(\R^2)$ and $L_q\psi_1=0$. Uniqueness follows from
	Lemma~\ref{lem:B.6}. Since $B(0)$ commutes with complex
	conjugation, $B(0)^{-1}\bar x=\overline{\psi_1}$, and
	Lemma~\ref{lem:B.7}(v) with $\ell=0$, $g=x$, $g'=\bar x$ gives
	$\langle\bar x\,q,\psi_1\rangle=\langle q\overline{\psi_1},x\rangle
	=\overline{\langle\bar x\,q,\psi_1\rangle}$, so that $b\in\R$. Let
	\begin{equation}
		\label{eq:B.29}
		\Xi(x)=\frac2\pi\int_{\R^2}(x-y)\log\abs{x-y}\,F_0(y)\dm(y),
		\qquad
		\widetilde\Xi=x\psi_0-\psi_1 .
	\end{equation}
	The logarithmic moment bound \eqref{eq:B.3} and boundedness of
	$\psi_0$ give $\abs{\Xi(x)}\lesssim\jap{x}\log(2+\abs{x})$, so
	$\Xi\in L^\infty_{-s}$ since $s\ge2$. The same bound with the absolute
	value inside the integral justifies Fubini's theorem, and antisymmetry
	gives $\langle F_0,\Xi\rangle=0$. Also $\widetilde\Xi\in L^\infty_{-1}$
	because $\psi_1=x+o(1)$ and $\psi_0$ is bounded.
	Since $B(0)\psi_1=x$ and $B(0)\psi_0=1$,
	$B(0)\widetilde\Xi=xS_0\psi_0-S_0(x\psi_0)=\Xi$.
	In \eqref{eq:B.8} all terms linear in $x-y$ or its conjugate without the factor $\log\abs{x-y}$
	integrate to zero against $F_0(y)$ by $M_{0,0}=M_{1,0}=0$. The remaining term gives
	\begin{equation}
		\label{eq:B.30}
		H^{(1)}_k\psi_0=-\mathrm{i}k\,\Xi .
	\end{equation}
	
	\emph{Expansion of $\mu$.} By \eqref{eq:B.19},
	$\langle F_0,\Xi\rangle=0$ and $B(0)\widetilde\Xi=\Xi$, we have
	$B(\ell_k)^{-1}\Xi=\widetilde\Xi$. Splitting $H_k=H^{(1)}_k+H^{[2]}_k$ in
	\eqref{eq:B.28} and using \eqref{eq:B.30}, we obtain
	\begin{equation}
		\label{eq:B.31}
		\mu=\psi_0-\mathrm{i}k\,\widetilde\Xi+R_\mu,
		\qquad
		R_\mu=B(\ell_k)^{-1}H^{[2]}_k\psi_0
		+\left[\left(I-B(\ell_k)^{-1}H_k\right)^{-1}-I\right]B(\ell_k)^{-1}H_k\psi_0 .
	\end{equation}
	Since $B(\ell_k)^{-1}H_k\psi_0=-\mathrm{i}k\widetilde\Xi+B(\ell_k)^{-1}H^{[2]}_k\psi_0\in\mathcal S^1_N(L^\infty_{-s})$,
	Lemma~\ref{lem:B.3} gives $R_\mu\in\mathcal S^{1+\tilde\varepsilon-\varepsilon_1}_N(L^\infty_{-s})$.
	
	\emph{Expansion of $\bt$.} By \eqref{eq:B.21} and \eqref{eq:B.31}, the two terms
	containing $R_\mu$ are $\langle F_0,H_kR_\mu\rangle\in\mathcal S^{1+2\tilde\varepsilon-\varepsilon_1}_N$
	and $\langle e^{[1]}_kq,R_\mu\rangle\in\mathcal S^{2+\tilde\varepsilon-\varepsilon_1}_N$.
	The remaining four contributions are
	\begin{align*}
		J_1&=\langle F_0,H_k\psi_0\rangle, & J_2&=-\mathrm{i}k\langle F_0,H_k\widetilde\Xi\rangle,\\
		J_3&=\langle e^{[1]}_k,F_0\rangle, & J_4&=-\mathrm{i}k\langle e^{[1]}_kq,\widetilde\Xi\rangle .
	\end{align*}
	Expand $h$ and $e_k$ to second order in $J_1,J_3$
	and to first order in $J_2,J_4$, which already
	contain a factor $k$.
	
	For $J_1$, the scalar estimate in
	Lemma~\ref{lem:B.5}(ii) with $n=3$ gives a
	remainder in $\mathcal S_N^{2+\widetilde\varepsilon}$,
	since $F_0$ has a moment of order
	$\max\{2+\widetilde\varepsilon,N\}\le2s$.
	For $J_2$, the same conclusion follows with $n=2$
	after multiplication by $k$.
	
	For $J_3$ and $J_4$, Lemma~\ref{lem:B.5}(iii)
	with $(n,s')=(3,0)$ and $(2,1)$, respectively,
	gives remainders in $\mathcal S_N^3$,
	using $\widetilde\Xi\in L^\infty_{-1}$.
	
	For $J_1$ and $J_2$, splitting $\log\abs{k(x-y)}=\log\abs{k}+\log\abs{x-y}$ in $h^{(2)}(k(x-y))$
	and $h^{(1)}(k(x-y))$ leaves the logarithmic terms $-\frac1\pi k^2(x-y)^2\log\abs{x-y}$ and
	$-\frac{2\mathrm{i}}{\pi}k(x-y)\log\abs{x-y}$ together with homogeneous polynomials in $x-y$ and $\bar x-\bar y$
	of degree two (for $J_1$) or one (for $J_2$). Because $M_{0,0}=M_{1,0}=M_{0,1}=0$, every such
	polynomial integrates to zero against $F_0(x)F_0(y)$ and against $F_0(x)q(y)\widetilde\Xi(y)$,
	respectively. For $J_1$, \eqref{eq:B.30} gives
	$\langle F_0,H^{(1)}_k\psi_0\rangle=-\mathrm{i}k\langle F_0,\Xi\rangle=0$, and writing
	$(x-y)^2=x(x-y)-y(x-y)$ with the symmetry of $F_0(x)F_0(y)$ gives
	\[
	\langle F_0,H^{(2)}_k\psi_0\rangle
	=-\frac{k^2}{\pi}\iint F_0(x)F_0(y)(x-y)^2\log\abs{x-y}\dm(x)\dm(y)
	=-k^2\,\langle xF_0,\Xi\rangle .
	\]
	For $J_2$, $\frac2\pi\int(x-y)\log\abs{x-y}\,F_0(x)\dm(x)=-\Xi(y)$ gives
	$\langle F_0,H^{(1)}_k\widetilde\Xi\rangle=\mathrm{i}k\langle q\widetilde\Xi,\Xi\rangle$, so
	$J_2=k^2\langle q\widetilde\Xi,\Xi\rangle$ modulo $\mathcal S^{2+\tilde\varepsilon}_N$.
	
	For $J_3$ and $J_4$, since $M_{1,0}=0$,
	\[
	J_3=-\tfrac12\left(M_{2,0}k^2+2M_{1,1}\abs{k}^2+M_{0,2}\,\bar k^2\right),
	\qquad
	J_4=k^2\langle xq,\widetilde\Xi\rangle+\abs{k}^2\langle\bar xq,\widetilde\Xi\rangle,
	\]
	modulo $\mathcal S^3_N$.
	
Since $q\widetilde\Xi-xF_0=-q\psi_1$,
Lemma~\ref{lem:B.7}(v) with $\ell=0$, $g=x$
and $g'=\Xi$ gives
\[
\begin{aligned}
	&\langle q\widetilde\Xi-xF_0,\Xi\rangle
	+\langle xq,\widetilde\Xi\rangle\\
	&\qquad
	=-\langle q\psi_1,\Xi\rangle
	+\langle xq,\widetilde\Xi\rangle=0.
\end{aligned}
\]
Thus the coefficients of $k^2$ and $\bar k^2$
in $J_1+\cdots+J_4$ are
$-\tfrac12 M_{2,0}$ and $-\tfrac12 M_{0,2}$,
respectively.
	The coefficient of $\abs{k}^2$ is
	$-M_{1,1}+\langle\bar xq,\widetilde\Xi\rangle=-\langle\bar xq,\psi_1\rangle=2\pi b$.
	Since $M_{0,2}=\overline{M_{2,0}}$ and $1+2\tilde\varepsilon-\varepsilon_1\ge2+\varepsilon$,
	we obtain \eqref{eq:B.27} with $R_2\in\mathcal S_N^{2+\varepsilon}$.
\end{proof}

\begin{remark}
	\label{rem:B.12}
	\begin{enumerate}[label=(\alph*),leftmargin=2em]
		\item \emph{Multipole expansions.} Let $q$ be as in
		Proposition~\ref{prop:B.11} and, for simplicity, compactly supported.
		Expanding $\log\abs{x-y}=\log\abs{x}-\Rea\sum_{n\ge1}n^{-1}(y/x)^n$ in
		$\psi_0-1=S_0\psi_0$ and using $M_{0,0}=0$, one finds, for $\abs{x}$ large,
		\[
		\psi_0(x)=1-\frac2\pi\Rea\frac{M_{1,0}}{x}-\frac1\pi\Rea\frac{M_{2,0}}{x^2}
		+O(\abs{x}^{-3}).
		\]
		Thus $M_{1,0}=0$ if and only if $\psi_0-1=O(\abs{x}^{-2})$, and
		$M_{1,0}=M_{2,0}=0$ if and only if $\psi_0-1=O(\abs{x}^{-3})$. In the same way,
		if $M_{1,0}=0$,
		\[
		\psi_1(x)=x-\frac1\pi\left(\int_{\R^2}y\,q\psi_1\dm(y)\right)\frac1x
		+\frac{2b}{\bar x}+O(\abs{x}^{-2}),
		\]
		so $2b$ is the coefficient of $\bar x^{-1}$.
		For radial $q$, uniqueness in Theorem~\ref{thm:2.4}(i) and
		Proposition~\ref{prop:B.11}(ii) gives first a radial $\psi_0$
		and hence $M_{1,0}=0$, then
		$\psi_1(\mathrm{e}^{\mathrm{i}\theta}x)=\mathrm{e}^{\mathrm{i}\theta}\psi_1(x)$.
		Writing $\psi_1(x)=f(r)x/r$, $r=\abs{x}>0$, we obtain
		\[
		f''+r^{-1}f'-r^{-2}f=4qf,\qquad \lim\limits_{r\to\infty}(f(r)-r)=0.
		\]
		For the condition at zero, choose $R>0$ with
		$2\int_0^R t\abs{q(t)}\,\rd t<1$, possible since $q\in L^p_{\mathrm{loc}}$.
		The integral equation
		\[
		y(r)=1+2\int_0^r t(1-t^2/r^2)q(t)y(t)\,\rd t,\qquad y(0)=1,
		\]
		is contractive on $C[0,R]$. Since $(r^3y')'=4r^3qy$,
		$f_*(r)=ry(r)\sim r$ solves the radial equation. On annuli its
		coefficients are locally integrable, so after decreasing $R$,
		reduction of order gives the independent solution
		$f_*(r)\int_r^R(t f_*(t)^2)^{-1}\rd t\sim(2r)^{-1}$.
		Continuity of $\psi_1$ excludes this branch, giving $f(r)=O(r)$
		at zero. Beyond the support of $q$, $f(r)=r+2b/r$ by comparison with the expansion above.
		\item \emph{The dipole moment.} The condition $M_{1,0}=0$ is not automatic.
		Let $c\in\C\setminus\{0\}$ be small and let $\psi_0\in C^\infty(\R^2)$ be
		positive with $\psi_0(x)=1+\Rea(c/x)$ for $\abs{x}\ge1$. Then
		$q=\dbar\partial\psi_0/\psi_0\in C_0^\infty(\R^2)$, and $L_q\ge0$ by the
		ground state representation in the proof of
		Lemma~\ref{lem:2.10}(i), which holds for every smooth positive solution.
		Hence $q$ satisfies \Hyp, and it is critical
		by Theorem~\ref{thm:2.4}(i), since $\psi_0$ is a bounded positive solution
		of $L_q\psi_0=0$. By (a), $M_{1,0}=-\frac\pi2c\neq0$. For such potentials
		\eqref{eq:B.25} shows that
		$\bs(k)=\bt(k)/(\pi\bar k)
		=\frac{\mathrm{i}}{\pi}\left(M_{1,0}k/\bar k+\overline{M_{1,0}}\right)+O(\abs{k}^{1-\varepsilon})$
		is bounded near zero but has no limit there. The dipole moment is
		translation invariant since $M_{0,0}=0$ (cf.\ Remark~\ref{rem:B.10}(b)).
		The same construction with $\psi_0(x)=1+\Rea(c/x^2)$ for $\abs{x}\ge1$
		gives a compactly supported critical potential with $M_{1,0}=0$ and $M_{2,0}=-\pi c\ne0$,
		by (a). It satisfies Corollary~\ref{cor:5.10} and lies outside $\Kcl$
		by Corollary~\ref{cor:B.13}.
		\item \emph{The coefficient $b$ and the Born approximation.}
		Under the hypotheses of Proposition~\ref{prop:B.11}(ii),
		\eqref{eq:B.29} and Lemma~\ref{lem:B.7}(v) give
		$\langle\bar xq,\widetilde\Xi\rangle=\langle q\overline{\psi_1},\Xi\rangle$,
		whence
		\begin{equation}
			\label{eq:B.32}
			2\pi b=-M_{1,1}+\int_{\R^2}q\,\overline{\psi_1}\,\Xi\dm .
		\end{equation}
		For $q=q_{h\varphi}\in\Kcl$, $\varphi\in C_0^\infty(\R^2;\R)$,
		integration by parts gives $M_{1,1}=\int(\mathrm{e}^{h\varphi}-1)\dm$.
		On the fixed support, $q,\Xi=O(h)$ and $\psi_1=O(1)$, since
		$\norm{S_0(q)}_{\mathcal B(L^\infty_{-2})}=O(\abs{h})$ by Lemma~\ref{lem:B.5}(i)
		and $\psi_1=(I-S_0(q))^{-1}x$. Thus
		$b=-\frac{h}{2\pi}\int\varphi\dm+O(h^2)$, in agreement with \eqref{eq:2.12}.
		The estimates are uniform along $\varphi_s=(1-s)\varphi_++s\varphi_-$,
		$0\le s\le1$, for fixed $\varphi_\pm$ with disjoint supports and
		integrals of opposite signs. For small $h>0$, continuity of the inverse
		in $s$ gives an intermediate $s$ with $b=0$. Then
		$M_{1,0}=M_{2,0}=0$ by Corollary~\ref{cor:B.13}, and $q_{h\varphi_s}\ne0$
		since $\mathrm{e}^{h\varphi_s}$ is bounded and nonconstant, hence cannot be harmonic.
		
		\item \emph{The CGO solutions at $k=0$.}
		Under the hypotheses of Proposition~\ref{prop:B.11}(ii),
		\eqref{eq:B.29} and \eqref{eq:B.31} give, locally uniformly in $x$,
		\[
		\psi(x,k)=\mathrm{e}^{\mathrm{i}kx}\mu(x,k)
		=\psi_0(x)+\mathrm{i}k\,\psi_1(x)+O(\abs{k}^{1+\varepsilon}).
		\]
		In particular $\dbar_k\psi(x,0)=0$. For $k\ne0$, we claim that
		$\dbar_k\psi=\bs\overline{\psi}$. Since $\rho\ge5$,
		Lemma~\ref{lem:A.1} gives $(\mathrm R_{0,1})$. Lemmas~\ref{lem:A.3}
		and~\ref{lem:A.4} allow differentiation of $(I-S_k)\mu=1$ in
		$L^\infty_{-1}$. The difference quotients have continuous representatives
		by the proof of Lemma~\ref{lem:A.3}(iii), so convergence is locally
		uniform in $x$. By \eqref{eq:B.5}--\eqref{eq:B.6}, for $z\ne0$,
		\[
		\dbar_k g_k(z)=\frac{e_{-k}(z)}{\pi\bar k},
		\qquad g_k(z)=e_{-k}(z)\overline{g_k(z)}.
		\]
		The first identity and \eqref{eq:2.4}--\eqref{eq:2.5} give
		$(I-S_k)\dbar_k\mu=e_{-k}\bs(k)$. The second and the reality of $q$
		give $(I-S_k)(e_{-k}\overline\mu)=e_{-k}$ by conjugation.
		Inverting and multiplying by $\mathrm{e}^{\mathrm{i}kx}$ proves the claim.
		For fixed $x$, \eqref{eq:B.27} now yields
		\[
		\dbar_k\psi(x,k)=\psi_0(x)\left(
		2bk-\frac{\overline{M_{2,0}}}{2\pi}\bar k
		-\frac{M_{2,0}}{2\pi}\frac{k^2}{\bar k}\right)+o(\abs{k}).
		\]
		If $M_{2,0}\ne0$, positivity of $\psi_0$ gives a nonzero third
		angular harmonic at order $\abs{k}$. Since a real-linear map on
		$\C$ has the form $Ak+B\bar k$, $\dbar_k\psi(x,\cdotarg)$
		then fails to be differentiable over $\R$ at zero.
	\end{enumerate}
\end{remark}

\begin{corollary}
	\label{cor:B.13}
	Let $q=q_\varphi\in\Kcl$. Then $M_{m,0}=0$ for all $m\ge0$, so
	Proposition~\ref{prop:B.11}(ii) applies for every $N$, and the coefficient
	$b$ in \eqref{eq:2.30} satisfies \eqref{eq:B.26}. In particular,
	\[
	\tfrac14\,\dbar_k\mathbf{r}(0)=\tfrac12\,\partial_k\bs(0)
	=-\frac{1}{2\pi}\int_{\R^2}\bar x\,q\,\psi_1\dm .
	\]
\end{corollary}

\begin{proof}
	By Lemma~\ref{lem:2.10}(i), $q\in C_0^\infty(\R^2)$ is critical with
	$\psi_0=\mathrm{e}^{\varphi}$, so $q$ satisfies \Hyp{} with every $\rho>2/p$. Since
	$q\psi_0=\dbar\partial(\mathrm{e}^{\varphi}-1)$ and $\mathrm{e}^{\varphi}-1$ has compact
	support, $M_{m,0}=\int(\mathrm{e}^{\varphi}-1)\,\dbar\partial(x^m)\dm=0$ for every
	$m\ge0$. Comparing \eqref{eq:2.30} with \eqref{eq:B.27} gives the claim.
\end{proof}

\begin{corollary}
	\label{cor:B.14}
	Fix $0<\varepsilon<1$. The following expansions of $\bs$ hold for $0<\abs{k}<k_0$,
	with $k_0>0$ sufficiently small in each case.
	\begin{enumerate}[label=(\roman*),leftmargin=2em]
		\item Under the hypotheses of Proposition~\ref{prop:B.9},
		\[
		\bs(k)=\frac{1}{2\bar k}\,\frac{1}{\log(1/\abs{k})+\lambda}+\frac{R(k)}{\pi\bar k},
		\qquad
		\abs{\nabla^j\left(\frac{R(k)}{\pi\bar k}\right)}\le C_\varepsilon\,\frac{\abs{k}^{\varepsilon-1-j}}{\log(1/\abs{k})},
		\quad j\le N .
		\]
		\item Under the hypotheses of Proposition~\ref{prop:B.11}(ii),
		\[
		\bs(k)=2b\,k-\frac{M_{2,0}k^2+M_{0,2}\,\bar k^2}{2\pi\bar k}
		+\frac{R_2(k)}{\pi\bar k},
		\qquad \frac{R_2}{\pi\bar k}\in\mathcal S^{1+\varepsilon}_N .
		\]
	\end{enumerate}
\end{corollary}

\begin{proof}
	This follows from Propositions~\ref{prop:B.9} and~\ref{prop:B.11},
	Lemma~\ref{lem:B.3}(ii),(iii) and the Leibniz rule, since
	$\bar k^{-1}\in\mathcal S^{-1}_N$.
\end{proof}

\section{Equivalence of the IST and Miura solutions}
\label{app:C}

\begin{proof}[Proof of Proposition~\ref{prop:2.16}]
	\emph{Scattering conventions.}
	In Perry's normalization \cite{Perry2014,Perry2016}, put
	\begin{equation}
		\label{eq:C.1}
		v(t)=\Rmap^{-1}\left[\mathrm{e}^{t((\overline{\cdotarg})^3-(\cdotarg)^3)}\,\Rmap u_0\right].
	\end{equation}
	The DS~II maps preserve $\Sch(\C)$ \cite{BC1985,Sung1994,Perry2016},
	as does the cubic multiplier. Hence $v(t)\in\Sch(\C)$.
	The multiplier is that of \cite[(5-2)]{Perry2014}. The corrected
	derivation in \cite[(2.12), (4.19)]{Perry2025} gives a classical
	solution of the mNV equation \cite[(1.2)--(1.3)]{NPT2025} with data $u_0$.
	
	Let $\mathcal S$ denote the transform of \cite[(4.1)--(4.2)]{NPT2025}.
	For $f\in\Sch(\C)$, solve \eqref{eq:2.27} with $u=f$ at
	spectral parameter $\mathrm{i}k$. Since $E_{\mathrm{i}k}=e_{-k}$, the functions
	$m_\pm=\mu_1\pm\mu_2$ satisfy
	\[
	\dbar_zm_\pm=\pm e_{-k}\,(f/2)\,\overline{m_\pm},\qquad
	\mathcal S(f/2)(k)=\frac{1}{2\pi\mathrm{i}}\int_\C
	e_k(z)\frac{\overline{f(z)}}{2}(m_++m_-)\dm(z)
	=-\frac{\mathrm{i}}2\,\overline{(\Rmap f)(\mathrm{i}k)} .
	\]
	Write $P(k)=k^3+\bar k^3$. Since
	$(\overline{\mathrm{i}k})^3-(\mathrm{i}k)^3=\mathrm{i}P(k)$,
	\eqref{eq:C.1} and the involution property
	\cite[Theorem~1.2]{NPT2025} give
	\[
	\mathcal S(v(t)/2)=\mathrm{e}^{-\mathrm{i}tP}\mathcal S(u_0/2),
	\qquad
	v(t)=2\mathcal S\big(\mathrm{e}^{-\mathrm{i}tP}\mathcal S(u_0/2)\big).
	\]
	The factors of two arise from the coefficient $\tfrac12$ in
	\eqref{eq:2.27}. With these conventions,
	$\mathcal S(\mathrm{e}^{-\mathrm{i}tP}\mathcal S(u_0))$ in (5.1)
	of the first arXiv version of \cite{NPT2025} gives half the solution
	of \eqref{eq:C.1} with initial datum $2u_0$.
	
	\emph{The uniqueness class.}
	The comparison of $\Rmap$ with $\mathcal S$ and \cite[Theorem~1.2]{NPT2025}
	give smooth extensions of $\Rmap$ and $\Rmap^{-1}$ on the real Banach
	space $L^2$. Translation in \eqref{eq:2.27}--\eqref{eq:2.28} gives
	\begin{equation}
		\label{eq:C.2}
		\Rmap[f(\cdotarg+h)](k)=E_k(-h)(\Rmap f)(k).
	\end{equation}
	Indeed, $\mu_1$ translates and $\mu_2$ acquires the additional factor
	$E_k(-h)$. The formula extends to $L^2$ by density.
	Since $\Rmap u_0$ is Schwartz,
	$(h,t)\mapsto E_k(-h)\,\mathrm{e}^{t(\bar k^3-k^3)}(\Rmap u_0)(k)$
	is smooth into $L^2$. Applying $\Rmap^{-1}$ gives the same regularity
	for $(h,t)\mapsto v(t)(\cdotarg+h)$. The $h$-derivatives at zero are
	weak spatial derivatives, so $v\in C^1_{\mathrm{loc}}(\R;H^3)$.
	
	Let $S_{\mathrm{NV}}(t)$ be the free group generated by
	$A=-(\partial^3+\dbar^{\,3})$. Then $A\colon H^3\to L^2$ is bounded.
	Fix a compact time interval $J$ and take $\eta\in C_0^\infty(\R)$
	equal to one on $J$. Set
	$F(t)=\eta(t)S_{\mathrm{NV}}(-t)v(t)$. Then
	\[
	F'(t)=S_{\mathrm{NV}}(-t)
	\big[\eta'(t)v(t)+\eta(t)(v'(t)-Av(t))\big]\in L^1_t L^2_x
	\]
	by compact support and continuity. Let $P_j$ be the spatial
	Littlewood--Paley projections. For $G\in C_0^\infty(\R;\Sch(\C))$,
	$DU^2$--$V^2$ duality \cite[Theorem~2.1]{NPT2025} and
	$V^2\hookrightarrow L^\infty_tL^2_x$ give
	$\norm{P_jG}_{U^2}\lesssim\norm{P_jG'}_{L^1_tL^2_x}$,
	since $G$ vanishes near $-\infty$. Hence by Minkowski's inequality
	and Littlewood--Paley theory,
	\[
	\norm{S_{\mathrm{NV}}(\cdotarg)G}_{\dot X}
	=\left(\sum_j\norm{P_jG}_{U^2}^2\right)^{1/2}
	\lesssim\norm{G'}_{L^1_tL^2_x}.
	\]
	Approximate $F$ in $W^{1,1}(\R;L^2)$ by such $G$. Then
	$S_{\mathrm{NV}}(t)G(t)$ is Schwartz in space and time, and the estimate
	applied to differences gives convergence in the closure defining $\dot X$
	\cite[\S2, following (2.15)]{NPT2025}. The limit is $\eta v$ by
	convergence in $L^\infty_tL^2_x$. Thus $v|_J\in\dot X(J)$.
	Integrating $(S_{\mathrm{NV}}(-t)v(t))'$ gives the Duhamel formula.
	
	For $s<0$ let $w_s$ be the global solution with $w_s(s)=v(s)$ from
	\cite[Theorem~1.4]{NPT2025}. By the continuation argument in
	\cite[\S5]{NPT2025}, $w_s$ belongs locally to the uniqueness class
	of \cite[Theorem~3.2]{NPT2025}.
	Local uniqueness gives $w_s=v$ to the right of $s$ and, by $L^2$
	continuity and continuation at any finite endpoint, on $[s,\infty)$.
	Since $w_s(0)=u_0$, global uniqueness gives $w_s=u$.
	Letting $s\to-\infty$ yields $v=u$ on $\R$.
	
	\emph{Reconstruction.}
	The flow preserves the constraint $\partial u=\overline{\partial u}$
	\cite[\S6, following (6.4)]{NPT2025}.
	
	Write $\mathbf r(k,t)=(\Rmap u(t))(k)=\mathrm{e}^{t(\bar k^3-k^3)}(\Rmap u_0)(k)$.
	Testing the constraint $\partial_1\operatorname{Im}u=\partial_2\Rea u$ against $x_1$ and $x_2$
	gives $\int_{\C}\operatorname{Im}u\dm=\int_{\C}\Rea u\dm=0$ by integration by parts, since $u(t)\in\Sch(\C)$.
	At $\mathrm{i}k$ the conjugate DS~II time multiplier is $\exp[-\mathrm{i}t(k^3+\bar k^3)]$.
	Lemma~\ref{lem:2.10}(iii) and \eqref{eq:2.9} therefore give
	\begin{equation}
		\label{eq:C.3}
		\bt(k,-t)=\exp\left(-\mathrm{i}t(k^3+\bar k^3)\right)\bt_0(k)
		=-\frac{\pi\mathrm{i}}{2}\,\bar k\,\overline{\mathbf{r}(\mathrm{i}k,t)} .
	\end{equation}
	Let $\Qmap_{\mathrm P}$ be Perry's inverse NV scattering
	map in the normalization $-\Delta+Q$ \cite{Perry2014}. For a datum $g$,
	the $\dbar$-equation reads
	$\dbar_km=(4\pi\bar k)^{-1}g(k)e_{-x}(k)\overline{m}$ and
	$Q=\frac{\mathrm{i}}{\pi^2}\dbar_x\int\bar k^{-1}g(k)e_{-x}(k)\overline{m}\dm(k)$
	(see also \cite{Nachman1996,LMS2007}). Comparing with \eqref{eq:2.6}
	and \eqref{eq:2.7} shows that $\Qmap_{\mathrm P}[4g]=4\,\Qmap[g]$. Since
	$u(t)\in\Sch(\C)$ satisfies the constraint and has mean zero,
	\cite[Lemma~7.3]{Perry2014} applies to $u(t)$ and gives
	$\Qmap_{\mathrm P}[-2\pi\mathrm{i}\,\bar k\,\overline{\mathbf{r}(\mathrm{i}k,t)}]
	=\Mmap(u(t))$. By \eqref{eq:C.3} and \eqref{eq:1.2},
	\[
	4\,q(\cdotarg,-t)=4\,\Qmap\left[\bt(\cdotarg,-t)\right]
	=\Qmap_{\mathrm P}\left[-2\pi\mathrm{i}\,\bar k\,\overline{\mathbf{r}(\mathrm{i}k,t)}\right]
	=\Mmap(u(t)),
	\]
	which proves \eqref{eq:2.37}. The last assertion follows from
	\cite[Theorem~1.5]{NPT2025}.
\end{proof}

\noindent
In \cite{Perry2014} formula (1-8) and the statement of Theorem~1.7
display the NV exponent $+\mathrm{i}tP(k)$. Its proof
uses $-\mathrm{i}tP(k)$, as in \eqref{eq:C.3}.

\begin{proof}[Proof of Corollary~\ref{cor:2.18}]
	\emph{Approximation in physical space.}
	Put $\varphi=\log\psi_0$.
	Since $q_0\in W^{6,p}_{\mathrm{loc}}\hookrightarrow C^4_{\mathrm{loc}}$,
	interior elliptic regularity for $\Delta\psi_0=4q_0\psi_0$ and the positivity
	of $\psi_0$ give $\psi_0,\varphi\in C^4_{\mathrm{loc}}(\R^2)$.
	The identities for $u_0$ follow from
	$\Delta\varphi=4q_0-\abs{\nabla\varphi}^2$.
	For large $R$ put
	$c_R=\log(a\log R+c_\infty)$. On $1\le\abs{y}\le2$ we have
	\[
	\norm{\varphi(R\,\cdotarg)-c_R}_{C^3}=o(1).
	\]
	Indeed, set
	\[
	w_R(y)=\mathrm{e}^{-c_R}\psi_0(Ry),
	\qquad
	V_R(y)=4R^2q_0(Ry).
	\]
	On $1/2<\abs{y}<4$, \eqref{eq:2.20} gives
	$w_R\to1$ uniformly. Weighted Sobolev embedding gives
	$\abs{\nabla^jq_0(x)}\lesssim\jap{x}^{-\rho}$
	for $0\le j\le2$, and hence
	$\norm{V_R}_{C^2}=O(R^{4-\rho})=o(1)$.
	
	Interior $W^{2,4}$ estimates for
	$\Delta_y(w_R-1)=V_Rw_R$ and Sobolev embedding give
	$w_R\to1$ in $C^{1,1/4}$ on $3/4\le\abs{y}\le3$.
	Thus $V_Rw_R\to0$ in $C^{1,1/4}$ there.
	Interior Schauder estimates \cite[Theorems 9.11, 6.2]{GT2001} applied to
	$\Delta_y\nabla_yw_R=\nabla_y(V_Rw_R)$ yield
	\[
	w_R\to1
	\quad\text{in } C^{3,1/4}(1\le\abs{y}\le2).
	\]
	Taking logarithms and rescaling, we obtain
	\[
	\sup_{R\le\abs{x}\le2R}\abs{\nabla^j\phi(x)}
	=o(R^{-j}),\qquad j=1,2,3.\]
	
	In particular $\abs{\int_{\partial B_R}\partial_\nu\varphi\,\rd S}
	\le2\pi R\sup_{\partial B_R}\abs{\nabla\varphi}=o(1)$.
	The divergence theorem gives
	\[
	\int_{B_R}\abs{\nabla\varphi}^2\dm
	=4\int_{B_R}q_0\dm-\int_{\partial B_R}\partial_\nu\varphi\,\rd S
\to 4\int_{\R^2}q_0\dm .
	\]
	Thus $\nabla\varphi\in L^2$ by monotone convergence. For $j=2,3$,
	$\norm{\nabla^j\varphi}_{L^2(B_{2R}\setminus B_R)}=o(R^{1-j})$.
	Summing the squares over dyadic annuli gives $u_0\in H^2$.
	
	Choose a real cutoff $\chi\in C_0^\infty(B_2)$ equal to one on $B_1$ and put
	$\varphi_R=\chi(\cdotarg/R)(\varphi-c_R)$. The annular estimates give
	$2\dbar\varphi_R\to u_0$ in $H^2$. By \eqref{eq:2.23}, $q_{\varphi_R}=q_0$
	on $B_R$ and $q_{\varphi_R}=o(R^{-2})$ uniformly on $B_{2R}\setminus B_R$.
	This gives convergence in $L^1\cap L^p$.
	For fixed $R$, mollification approximates $\varphi_R$ in $C^3$
	with support in $B_{3R}$. A diagonal choice thus yields
	real $\varphi_j\in C_0^\infty$ with
	\[
	u_j^0=2\dbar\varphi_j\to u_0\quad\text{in }H^2,\qquad
	q_j^0=q_{\varphi_j}\to q_0\quad\text{in }L^1\cap L^p .
	\]
	
	\emph{Convergence of the scattering data.}
	Write $\bs_j$ for the initial scattering data of $q_j^0$. For fixed $k\ne0$,
	the operators $S_k(q_j^0)$ in \eqref{eq:A.1} converge to $S_k(q_0)$ on
	$L^\infty$ in operator norm by \eqref{eq:A.2}, using $L^p$ locally in the
	kernel variable and $L^1$ on the tail. For $N=1$ the inverse in
	Lemma~\ref{lem:A.4} restricts to a bounded inverse on $L^\infty$. Indeed,
	if $h=f+S_k(q_0)h$ with $f\in L^\infty$ and $h\in L^\infty_{-1}$, then
	$S_k(q_0)h\in L^\infty$ by Lemma~\ref{lem:A.3}(i).
	Hence the direct CGO solutions converge in $L^\infty$ and \eqref{eq:2.4} gives
	$\bs_j(k)\to\bs_0(k)$.
	
	For weighted $L^2$ convergence, set
	$\mathbf r_j=\Rmap u_j^0\in\Sch(\C)$. Since
	$\Delta_h E_k(-h)=-4\abs{k}^2 E_k(-h)$, \eqref{eq:C.2} gives in $L^2$
	\[
	\left.(1-\tfrac14\Delta_h)\Rmap[u_j^0(\cdotarg+h)]\right|_{h=0}
	=\jap{k}^2\mathbf r_j(k).
	\]
	The left-hand side converges in $L^2$ by the chain rule, since
	$u_j^0\to u_0$ in $H^2$ and $\Rmap$ is smooth on $L^2$.
	By \eqref{eq:2.29} and rotation invariance of $\jap{k}$, the sequence
	$\jap{k}^2\bs_j$ also converges in $L^2$. The pointwise limit above
	identifies its $L^2$ limit as $\jap{k}^2\bs_0$ via a subsequence converging
	almost everywhere. H\"older's inequality with $\jap{k}^{-2}\in L^2\cap L^4$
	now gives $\bs_j\to\bs_0$ in $L^1\cap L^{4/3}$.
	
	\emph{Passage to the inverse problem.}
	Let $T_j$ and $T$ be the operators in \eqref{eq:2.8} for the evolutions
	of $\bs_j$ and $\bs_0$ under \eqref{eq:2.9}. Since the multiplier has
	modulus one, the Hardy--Littlewood--Sobolev inequality gives, uniformly in $x,\tau$,
	\[
	\norm{T_j-T}_{\mathcal{B}(L^4)}\lesssim\norm{\bs_j-\bs_0}_2,\qquad
	\norm{(T_j-T)1}_4\lesssim\norm{\bs_j-\bs_0}_{4/3}.
	\]
	Let $\mu_j$ solve $\mu_j=1+T_j\mu_j$ with $\mu_j-1\in L^4$. Put
	$M=\sup_{x,\tau}\norm{(I-T)^{-1}}_{\mathcal{B}(L^4)}<\infty$
	by \eqref{eq:2.34}. Then $\mu-1=(I-T)^{-1}T1$ gives
	$\sup_{x,\tau}\norm{\mu-1}_4\lesssim M\norm{\bs_0}_{4/3}$.
	For large $j$ a Neumann series gives
	$\sup_{x,\tau}\norm{(I-T_j)^{-1}}_{\mathcal{B}(L^4)}\le2M$. Subtracting the integral
	equations yields
	\[
	\norm{\mu_j-\mu}_4
	\le 2M\bigl(\norm{(T_j-T)1}_4+
	\norm{T_j-T}_{\mathcal{B}(L^4)}\norm{\mu-1}_4\bigr)
	\]
	uniformly in $x,\tau$.
	Thus the integrals in \eqref{eq:2.35} converge uniformly, by the $L^1$ and
	$L^{4/3}$ bounds. Their distributional derivatives converge for each time.
	Let $u_j$ be the mNV solution with initial value $u_j^0$.
	By \cite[Theorem~1.4]{NPT2025}, $u_j(t)\to u(t)$ in $L^2$, so
	$\abs{u_j(t)}^2\to\abs{u(t)}^2$ in $L^1$. Passing to the limit in
	\eqref{eq:2.37} proves the assertion.
\end{proof}

\section*{Statements and Declarations}

\subsection*{Funding}

This work was supported by the National Natural
Science Foundation of China
(Grant Nos.~12371256, 11971475  and 12501336).

\subsection*{Competing interests}

The authors have no relevant financial or
non-financial interests to disclose.

\subsection*{Data availability}

No datasets were generated or analysed
during the current study.

\subsection*{Declaration of AI Use}

AI tools were used solely for language editing to improve the clarity and readability of the manuscript. The authors take full responsibility for its content.

\renewcommand{\bibfont}{\linespread{1.27}\small\interlinepenalty=10000\relax}
\setlength{\bibsep}{0pt plus 0.8pt}


\begin{thebibliography}{99}
	
	\bibitem{Manakov1976} S. V. Manakov, The method of the inverse scattering problem, and two-dimensional evolution equations, Uspekhi Mat. Nauk 31, no.~5 (1976) 245--246 (in Russian).
	
	\bibitem{VN1984} A. P. Veselov, S. P. Novikov, Finite-gap two-dimensional potential Schr\"odinger operators. Explicit formulas and evolution equations, Dokl. Akad. Nauk SSSR 279, no.~1 (1984) 20--24 (English transl.: Soviet Math. Dokl. 30 (1984) 588--591).
	
	\bibitem{Murata1986} M. Murata, Structure of positive solutions to $(-\Delta+V)u=0$ in $\mathbb{R}^n$, Duke Math. J. 53 (1986) 869--943.
	
	\bibitem{BLMP1986} M. Boiti, J. J. P. Leon, M. Manna, F. Pempinelli, On the spectral transform of a Korteweg--de Vries equation in two spatial dimensions, Inverse Problems 2 (1986) 271--279.
	
	\bibitem{BLMP1987} M. Boiti, J. J. P. Leon, M. Manna, F. Pempinelli, On a spectral transform of a KdV-like equation related to the Schr\"odinger operator in the plane, Inverse Problems 3 (1987) 25--36.
	
	\bibitem{Nachman1996} A. I. Nachman, Global uniqueness for a two-dimensional inverse boundary value problem, Ann. of Math. (2) 143 (1996) 71--96.
	
	\bibitem{LMSS2012} M. Lassas, J. L. Mueller, S. Siltanen, A. Stahel, The Novikov--Veselov equation and the inverse scattering method, Part I: Analysis, Phys. D 241 (2012) 1322--1335.
	
	\bibitem{LMSS2012II} M. Lassas, J. L. Mueller, S. Siltanen, A. Stahel, The Novikov--Veselov equation and the inverse scattering method: II. Computation, Nonlinearity 25 (2012) 1799--1818.
	
	\bibitem{Music2014} M. Music, The nonlinear Fourier transform for two-dimensional subcritical potentials, Inverse Probl. Imaging 8 (2014) 1151--1167.
	
	\bibitem{CMMPSS2015} R. Croke, J. L. Mueller, M. Music, P. A. Perry, S. Siltanen, A. Stahel, The Novikov--Veselov equation: theory and computation, in: Nonlinear Wave Equations: Analytic and Computational Techniques, Contemp. Math. 635, Amer. Math. Soc., Providence, RI (2015) 25--70.
	
	\bibitem{ABF1983} M. J. Ablowitz, D. Bar Yaacov, A. S. Fokas, On the inverse scattering transform for the Kadomtsev--Petviashvili equation, Stud. Appl. Math. 69 (1983) 135--143.
	
	\bibitem{FA1984} A. S. Fokas, M. J. Ablowitz, On the inverse scattering transform of multidimensional nonlinear equations related to first-order systems in the plane, J. Math. Phys. 25 (1984) 2494--2505.
	
	\bibitem{BC1985} R. Beals, R. R. Coifman, Multidimensional inverse scattering and nonlinear partial differential equations, in: Pseudodifferential Operators and Applications (Notre Dame, Ind., 1984), Proc. Sympos. Pure Math. 43, Amer. Math. Soc., Providence, RI (1985) 45--70.
	
	\bibitem{GM1986} P. G. Grinevich, S. V. Manakov, Inverse scattering problem for the two-dimensional Schr\"odinger operator, the $\dbar$-method and nonlinear equations, Funktsional. Anal. i Prilozhen. 20, no.~2 (1986) 14--24 (English transl.: Funct. Anal. Appl. 20 (1986) 94--103).
	
	\bibitem{VN1986} S. P. Novikov, A. P. Veselov, Two-dimensional Schr\"odinger operator: inverse scattering transform and evolutional equations, Phys. D 18 (1986) 267--273.
	
	\bibitem{Novikov1992} R. G. Novikov, The inverse scattering problem on a fixed energy level for the two-dimensional Schr\"odinger operator, J. Funct. Anal. 103 (1992) 409--463.
	
	\bibitem{Grinevich2000} P. G. Grinevich, Scattering transformation at fixed non-zero energy for the two-dimensional Schr\"odinger operator with potential decaying at infinity, Uspekhi Mat. Nauk 55, no.~6 (2000) 3--70 (English transl.: Russian Math. Surveys 55 (2000) 1015--1083).
	
	\bibitem{Tsai1993} T. Y. Tsai, The Schr\"odinger operator in the plane, Inverse Problems 9 (1993) 763--787.
	
	\bibitem{MP2018} M. Music, P. A. Perry, Global solutions for the zero-energy Novikov--Veselov equation by inverse scattering, Nonlinearity 31 (2018) 3413--3440.
	
	\bibitem{Perry2014} P. A. Perry, Miura maps and inverse scattering for the Novikov--Veselov equation, Anal. PDE 7 (2014) 311--343.
	
	\bibitem{NPT2025} A. I. Nachman, P. A. Perry, D. Tataru, Large data global well-posedness for the modified Novikov--Veselov system, \href{https://arxiv.org/abs/2511.21564v1}{arXiv:2511.21564v1} (2025).
	
	\bibitem{NRT2020} A. I. Nachman, I. Regev, D. Tataru, A nonlinear Plancherel theorem with applications to global well-posedness for the defocusing Davey--Stewartson equation and to the inverse boundary value problem of Calder\'on, Invent. Math. 220 (2020) 395--451.
	
	\bibitem{AG2023} J. Adams, A. Gr\"unrock, Low regularity local well-posedness for the zero energy Novikov--Veselov equation, SIAM J. Math. Anal. 55 (2023) 19--35.
	
	\bibitem{CCR2026} A. Chapouto, S. Correia, J. P. Ramos, Local well-posedness for the Novikov--Veselov equation at subcritical regularity, \href{https://arxiv.org/abs/2611.18046}{arXiv:2611.18046} (2026).
	
	\bibitem{MPS2013} M. Music, P. A. Perry, S. Siltanen, Exceptional circles of radial potentials, Inverse Problems 29 (2013) 045004.
	
	\bibitem{TT2008} I. A. Taimanov, S. P. Tsarev, Two-dimensional rational solitons and their blow-up via the Moutard transformation, Teoret. Mat. Fiz. 157, no.~2 (2008) 188--207 (English transl.: Theor. Math. Phys. 157 (2008) 1525--1541).
	
	\bibitem{KM2016} A. V. Kazeykina, C. Mu\~noz, Dispersive estimates for rational symbols and local well-posedness of the nonzero energy NV equation, J. Funct. Anal. 270 (2016) 1744--1791.
	
	\bibitem{KM2018} A. V. Kazeykina, C. Mu\~noz, Dispersive estimates for rational symbols and local well-posedness of the nonzero energy NV equation. II, J. Differential Equations 264 (2018) 4822--4888.
	
	\bibitem{KK2011} A. V. Kazeykina, R. G. Novikov, A large time asymptotics for transparent potentials for the Novikov--Veselov equation at positive energy, J. Nonlinear Math. Phys. 18 (2011) 377--400.
	
	\bibitem{KaNegative2012} A. V. Kazeykina, A large time asymptotics for the solution of the Cauchy problem for the Novikov--Veselov equation at negative energy with non-singular scattering data, Inverse Problems 28 (2012) 055017.
	
	\bibitem{Angelopoulos2016} Y. Angelopoulos, Well-posedness and ill-posedness results for the Novikov--Veselov equation, Commun. Pure Appl. Anal. 15 (2016) 727--760.
	
	\bibitem{DZ1993} P. Deift, X. Zhou, A steepest descent method for oscillatory Riemann--Hilbert problems. Asymptotics for the MKdV equation, Ann. of Math. (2) 137 (1993) 295--368.
	
	\bibitem{MM2008} K. D. T. R. McLaughlin, P. D. Miller, The $\dbar$ steepest descent method for orthogonal polynomials on the real line with varying weights, Int. Math. Res. Not. IMRN (2008) Art. ID rnn075, 66~pp.
	
	\bibitem{DMM2019} M. Dieng, K. D. T. R. McLaughlin, P. D. Miller, Dispersive asymptotics for linear and integrable equations by the $\dbar$ steepest descent method, in: Nonlinear Dispersive Partial Differential Equations and Inverse Scattering, Fields Inst. Commun. 83, Springer, New York (2019) 253--291.
	
	\bibitem{Fan1} Z. Y. Wang, T. Y. Xu, E. G. Fan, Painlev\'e transcendents in the defocusing mKdV equation with non-zero boundary conditions, Comm. Math. Phys. 406 (2025) 181.
	
	\bibitem{Liu2026} W. H. Liu, Y. F. Zhang, Z. B. Wang, Long-time asymptotics for the generalized mixed nonlinear Schr\"odinger equation with finite density type initial data, Phys. D 486 (2026) 135053.
	
	\bibitem{WDS} L. Huang, D. S. Wang, X. D. Zhu, Long-time asymptotics of the Tzitz\'eica equation on the line, Math. Ann. 395 (2026) 18.
	
	\bibitem{WZ2026} Z. B. Wang, Y. F. Zhang, Construction and analysis of inverse scattering transform for the Davey--Stewartson type equations associated with a $3\times 3$ matrix elliptic system, Nonlinearity 39 (2026) 045013.
	
	\bibitem{WangLiu} Z. B. Wang, Y. F. Zhang, W. H. Liu, Z. J. Qiao, Global well-posedness and long-time decay for the coupled modified Novikov--Veselov system, Adv. Math. 508 (2027) 111424.
	
	\bibitem{Kiselev2006} O. M. Kiselev, Asymptotics of solutions of higher-dimensional integrable equations and their perturbations, J. Math. Sci. 138 (2006) 6067--6230.
	
	\bibitem{Perry2016} P. A. Perry, Global well-posedness and long-time asymptotics for the defocussing Davey--Stewartson II equation in $H^{1,1}(\mathbb{C})$, J. Spectr. Theory 6 (2016) 429--481.
	
	\bibitem{DLMF} F. W. J. Olver, D. W. Lozier, R. F. Boisvert, C. W. Clark (Eds.), NIST Handbook of Mathematical Functions, Cambridge University Press, Cambridge (2010); online version: NIST Digital Library of Mathematical Functions.
	
	\bibitem{BNW1979} M. V. Berry, J. F. Nye, F. J. Wright, The elliptic umbilic diffraction catastrophe, Philos. Trans. R. Soc. Lond. A 291 (1979) 453--484.
	
	\bibitem{LMS2007} M. Lassas, J. L. Mueller, S. Siltanen, Mapping properties of the nonlinear Fourier transform in dimension two, Comm. Partial Differential Equations 32 (2007) 591--610.
	
	\bibitem{Sung1994} L. Y. Sung, An inverse scattering transform for the Davey--Stewartson II equations. I, II, III, J. Math. Anal. Appl. 183 (1994) 121--154, 289--325, 477--494.
	
	\bibitem{Perry2025} P. A. Perry, The modified Novikov--Veselov equation and the inverse scattering transform, \href{https://arxiv.org/abs/2511.20579v1}{arXiv:2511.20579v1} (2025).
	
	\bibitem{Hormander1990} L. H\"ormander, The Analysis of Linear Partial Differential Operators I, 2nd ed., Grundlehren der Mathematischen Wissenschaften 256, Springer-Verlag, Berlin (1990).
	
	\bibitem{SW1958} E. M. Stein, G. Weiss, Fractional integrals on $n$-dimensional Euclidean space, J. Math. Mech. 7 (1958) 503--514.
	
	\bibitem{Faddeev1965} L. D. Faddeev, Increasing solutions of the Schr\"odinger equation, Dokl. Akad. Nauk SSSR 165, no.~3 (1965) 514--517 (English transl.: Sov. Phys. Dokl. 10 (1966) 1033--1035).
	
	\bibitem{Siltanen1999} S. Siltanen, Electrical impedance tomography and Faddeev Green's functions, Ann. Acad. Sci. Fenn. Math. Diss. 121 (1999).
	
	\bibitem{GT2001} D. Gilbarg, N. S. Trudinger, Elliptic Partial Differential Equations of Second Order, Classics in Mathematics, Springer-Verlag, Berlin (2001).
	
\end{thebibliography}
\end{document}